\documentclass{article}
\usepackage{amssymb,amsfonts,amsmath}
\usepackage{mathrsfs}
\numberwithin{equation}{section}
\usepackage{cite,enumerate,float}
\usepackage{xcolor}
\usepackage{color}
\usepackage{tcolorbox}
\usepackage{tikz}
\usepackage{rotating}
\usepackage{ytableau}
\usepackage{bbm}
\usepackage{graphicx}
\definecolor{melon}{HTML}{FFAB85}
\definecolor{ash}{HTML}{C6C3B5}
\definecolor{ashgrey}{rgb}{0.7, 0.75, 0.71}
\definecolor{LightGrey}{HTML}{D3D3D3}
\usetikzlibrary{arrows,snakes,backgrounds}
\usetikzlibrary{arrows.meta,calc,positioning,fit,decorations.pathreplacing}
\usepackage{scalerel}
\colorlet{UFill}{blue!8}
\colorlet{UdFill}{violet!13}
\colorlet{AFill}{orange!18}
\colorlet{BFill}{green!16}
\colorlet{LineColor}{black}
\colorlet{LabelColor}{black}
\colorlet{ArrowColor}{red!70!black}

\newcommand{\Tr}{\text{Tr}}
\newcommand{\dd}{\,\text d}

\DeclareGraphicsExtensions{.pdf,.png,.jpg}
\usepackage{multirow}
\usepackage{pgfplots}
\pgfplotsset{compat=1.9}
\usepackage{amsmath, amsfonts, amssymb, amsthm, mathtools}
\usepackage{rotating}
\usepackage{ytableau}
 \ytableausetup{mathmode, boxsize=0.4 em}
\usepackage{braket}
\usepackage{float}
\usepackage{amsmath}
\usepackage{tikz}
\usetikzlibrary{calc,matrix}
\usepackage{wrapfig}
\usepackage{graphicx}
\graphicspath{{pictures/}}
\usepackage{hyperref}
\DeclareGraphicsExtensions{.pdf,.png,.jpg}
\usepackage{array}
\usepackage[T2A]{fontenc}
\usepackage[utf8]{inputenc}
\def\be{\begin{eqnarray}}
\def\ee{\end{eqnarray}}

\def\tr{{\rm tr}\,}
\def\Tr{{\rm Tr}\,}

\definecolor{red}{rgb}{1,0,0}
\definecolor{orange}{rgb}{1,0.5,0}
\definecolor{violet}{rgb}{0.7,0,1}

\usepackage{xcolor}
\hypersetup{
    colorlinks=true,
    linkcolor=magenta,
    citecolor=blue,
    urlcolor=magenta
}

\tikzset{
  Uv/.style={circle,draw=LineColor,thick,minimum size=6.2mm,inner sep=0pt,fill=UFill},
  Udv/.style={circle,draw=LineColor,thick,minimum size=6.2mm,inner sep=0pt,fill=UdFill},
  Abox/.style={rectangle,draw=LineColor,thick,rounded corners=1.5pt,minimum width=8.2mm,minimum height=5.4mm,inner sep=1pt,fill=AFill},
  Bbox/.style={rectangle,draw=LineColor,thick,rounded corners=1.5pt,minimum width=8.2mm,minimum height=5.4mm,inner sep=1pt,fill=BFill},
  leg/.style={thick,draw=LineColor},
  ilab/.style={font=\scriptsize,text=LabelColor,inner sep=1pt},
  expl/.style={font=\small,inner sep=1pt},
  hitarrow/.style={-{Latex[length=2.4mm]}, very thick, draw=ArrowColor},
  hittext/.style={font=\scriptsize\itshape, text=ArrowColor, inner sep=1pt, align=center}
  
}
\tikzset{smallnote/.style={font=\footnotesize, draw=none, fill=none, inner sep=0pt}}
\newcommand{\Afund}[2]{
\begin{tikzpicture}[baseline=-.55ex,scale=.82]
  \node[Abox] (A) at (0,0) {$X$};
  \draw[leg] (-.70,0) node[ilab,left] {$#1$} -- (A.west);
  \draw[leg] (A.east) -- (.70,0) node[ilab,right] {$#2$};
\end{tikzpicture}
}
\newcommand{\Bfund}[2]{
\begin{tikzpicture}[baseline=-.55ex,scale=.82]
  \node[Bbox] (B) at (0,0) {$Y$};
  \draw[leg] (-.70,0) node[ilab,left] {$#1$} -- (B.west);
  \draw[leg] (B.east) -- (.70,0) node[ilab,right] {$#2$};
\end{tikzpicture}
}
\newcommand{\BGWpairUUd}[2]{
\begin{tikzpicture}[baseline=-.55ex,scale=.78,transform shape]
  \node[Uv]  (U)  at (0,0) {$U$};
  \node[Udv] (Ud) at (1.85,0) {$U^\dagger$};
  \draw[leg] (-.70,0) node[ilab,left] {$#1$} -- (U.west);
  \draw[leg] (U.east) -- node[ilab,above] {} (Ud.west);
  \draw[leg] (Ud.east) -- (2.65,0) node[ilab,right] {$#2$};
  \node[smallnote] at (.95,-.35) {$\sum_a$};
\end{tikzpicture}
}

\newcommand{\DeltaLine}[2]{
\begin{tikzpicture}[baseline=-.55ex,scale=.78,transform shape]
  \draw[leg] (-.75,0) node[ilab,left] {$#1$} -- (.75,0) node[ilab,right] {$#2$};
  \node[smallnote] at (0,.35) {$\delta$};
\end{tikzpicture}
}
\newcommand{\Uopen}[2]{
\begin{tikzpicture}[baseline=-.55ex,scale=.82,transform shape]
  \node[Uv] (U) at (0,0) {$U$};
  \draw[leg] (-.72,0) node[ilab,left] {$#1$} -- (U.west);
  \draw[leg] (U.east) -- (.72,0) node[ilab,right] {$#2$};
\end{tikzpicture}
}
\newcommand{\Udopen}[2]{
\begin{tikzpicture}[baseline=-.55ex,scale=.82,transform shape]
  \node[Udv] (Ud) at (0,0) {$U^\dagger$};
  \draw[leg] (-.80,0) node[ilab,left] {$#1$} -- (Ud.west);
  \draw[leg] (Ud.east) -- (.80,0) node[ilab,right] {$#2$};
\end{tikzpicture}
}

\newcommand{\ZIZ}{Z_{\text{IZ}}}
\newcommand{\UYUrow}[2]{
\begin{tikzpicture}[baseline=-.55ex,scale=.72,transform shape]
  \node[Uv]   (U)  at (0,0) {$U$};
  \node[Bbox] (Y)  at (1.25,0) {$Y$};
  \node[Udv]  (Ud) at (2.58,0) {$U^\dagger$};
  \draw[leg] (-.67,0) node[ilab,left] {$#1$} -- (U.west);
  \draw[leg] (U.east) -- (.83,0);
  \draw[leg] (1.67,0) -- (2.25,0);
  \draw[leg] (Ud.east) -- (3.23,0) node[ilab,right] {$#2$};
\end{tikzpicture}
}
\newcommand{\UXUrow}[2]{
\begin{tikzpicture}[baseline=-.55ex,scale=.72,transform shape]
  \node[Uv]   (U)  at (0,0) {$U$};
  \node[Abox] (X)  at (1.25,0) {$X$};
  \node[Udv]  (Ud) at (2.58,0) {$U^\dagger$};
  \draw[leg] (-.67,0) node[ilab,left] {$#1$} -- (U.west);
  \draw[leg] (U.east) -- (.83,0);
  \draw[leg] (1.67,0) -- (2.25,0);
  \draw[leg] (Ud.east) -- (3.23,0) node[ilab,right] {$#2$};
\end{tikzpicture}
}
\newcommand{\IZXrow}[2]{
\begin{tikzpicture}[baseline=-.55ex,scale=.72,transform shape]
  \node[Udv]  (Ud) at (0,0) {$U^\dagger$};
  \node[Abox] (X)  at (1.25,0) {$X$};
  \node[Uv]   (U)  at (2.58,0) {$U$};
  \draw[leg] (-.67,0) node[ilab,left] {$#1$} -- (Ud.west);
  \draw[leg] (Ud.east) -- (X.west);
  \draw[leg] (X.east) -- (U.west);
  \draw[leg] (U.east) -- (3.23,0) node[ilab,right] {$#2$};
\end{tikzpicture}
}
\usepackage{tikz}
\newcommand{\MarkedYoungSize}{1.5ex}
\newcommand{\MarkedYoungCrossHalf}{0.20}
\newcommand{\MarkedYoung}[3][\MarkedYoungSize]{
  \begin{tikzpicture}[
    x=#1,
    y=#1,
    baseline={([yshift=-0.5ex]current bounding box.center)},
    line width=0.35pt,
    line cap=round
  ]
    \foreach \rowlength [count=\r from 1] in {#2} {
      \foreach \c in {1,...,\rowlength} {
        \draw ({\c-1},{1-\r}) rectangle (\c,{-\r});
      }
    }
    \if\relax\detokenize{#3}\relax
    \else
      \foreach \r/\c in {#3} {
        \begin{scope}[shift={({\c-0.5},{0.5-\r})}]
          \draw
            (-\MarkedYoungCrossHalf,-\MarkedYoungCrossHalf)
            --
            (\MarkedYoungCrossHalf,\MarkedYoungCrossHalf);
          \draw
            (-\MarkedYoungCrossHalf,\MarkedYoungCrossHalf)
            --
            (\MarkedYoungCrossHalf,-\MarkedYoungCrossHalf);
        \end{scope}
      }
    \fi
  \end{tikzpicture}
}
\usepackage{amsthm}
\theoremstyle{plain}

\theoremstyle{plain}
\newtheorem{proposition}{Proposition}[section]
\theoremstyle{plain}

\hoffset= - 1.0in

\begin{document}

\hfill MIPT/TH-34/26

\hfill ITEP/TH-44/26

\hfill IITP/TH-37/26

\bigskip

\bigskip

\centerline{\Large{\fontfamily{cmss} \textbf{Tensor diagrams and Ward identities in unitary matrix models
}}}

\bigskip
\bigskip

\renewcommand{\thefootnote}{\fnsymbol{footnote}}
\centerline{ \textbf{Alexei Morozov$^{1,3,4,5}$\footnote[3]{morozov@itep.ru} \ and\ \   Hasib Sifat$^{1,2}$\footnote[4]{hasib.sifat@math.msu.ru}}}

\bigskip

\centerline{\it $^1$Moscow Institute of Physics and Technology, 141700, Dolgoprudny, Russia}
\centerline{\it $^2$Institute for Theoretical and Mathematical Physics,}
\centerline{ \it Lomonosov Moscow State University, 119991 Moscow, Russia}
\centerline{\it $^3$NRC “Kurchatov Institute”, 123182, Moscow, Russia}
\centerline{\it $^4$Institute for Theoretical and Experimental Physics, 117218, Moscow, Russia}
\centerline{\it $^5$Institute for Information Transmission Problems, 127051, Moscow, Russia}

\bigskip

\centerline{ABSTRACT} 
\bigskip
 
{\footnotesize
We present a detailed study of correlation functions in unitary matrix models with Itzykson-Zuber (IZ) and Brezin-Gross-Witten (BGW) measures. We explore several approaches, ranging from explicit and Monte Carlo integration to character expansions. Particular attention is paid to Ward identities in the IZ model, with a brief discussion of their relation to Virasoro constraints. We relate IZ and BGW correlators through Gaussian integration.  We also investigate the role of Cherednik operators in the character expansion of IZ correlators. We emphasize the importance of non-symmetric polynomials in both the intermediate character-expansion formulas and the final expressions for individual correlators. Finally, we clarify the connections between various results obtained on this long-standing problem over the past 30 years.

}

\bigskip
\tableofcontents
\bigskip

\section{Introduction}
Matrix models \cite{Wigner1,Dyson1,Dyson2,Dyson3,Itzykson1,Itzykson2,Mehta1,Mehta2}  arise in a wide range of settings, from statistical mechanics and quantum field theory to string theory and quantum gravity. Their applications range from concrete models of particular physical phenomena to the study of exact and non-perturbative quantities and mathematical structures such as integrability and  superintegrability. Of particular interest to us are unitary matrix models, which involve integration over $U(N)$ matrices with the Haar measure. Such models  arise naturally in lattice gauge theory, where unitary matrices are assigned to links between neighboring sites. A particularly important  example is the Brezin--Gross--Witten (BGW) model \cite{BGW1,BGW2}, which arises upon  integrating over a single unitary link variable while keeping the surrounding links fixed. These surrounding links define an external matrix source $J$, giving the partition function
\begin{equation}
    Z_{\text{BGW}}[J,J^\dagger]
    = \int_{U(N)} [dU] \  e^{\text{Tr}(J^\dagger U+JU^\dagger)}
\end{equation}
The well-known Gross--Witten--Wadia (GWW) model corresponds to a particular case of the BGW model in which the external matrix source is proportional to the identity matrix \cite{Wadia1979}. Another important example is the Kazakov--Migdal model \cite{Kazakov1,WeissStatus1995,Migdal1,KM1}, in which 
Hermitian matrix fields at neighboring sites interact through unitary  link variables. After diagonalizing the Hermitian matrices, integration  over each link variable reduces to the Itzykson--Zuber (IZ) integral  \cite{Harish1,Harish2,Itzykson3,Zuber1},
\begin{equation}
    Z_{\text{IZ}}[X,Y] = \int_{U(N)} [dU] \ e^{\text{Tr}(XUYU^\dagger)}
\end{equation}
Throughout this paper, we consider unnormalized correlators of unitary matrix elements. In particular, we define the general $2n$-point correlators in the IZ and BGW models, respectively, as
\begin{equation}
    \left\langle
    \prod_{\alpha=1}^{n} U_{i_\alpha j_\alpha} U^\dagger_{k_\alpha \ell_\alpha} \right\rangle_{\text{BGW}} = \int_{U(N)} [dU] \ \prod_{\alpha=1}^{n} U_{i_\alpha j_\alpha} U^\dagger_{k_\alpha \ell_\alpha}  e^{\text{tr}(J^\dagger U+JU^\dagger)}.
    \label{BGWcorrelator}
\end{equation}
and
\begin{equation}
    \left\langle \prod_{\alpha=1}^{n} U_{i_\alpha j_\alpha} U^\dagger_{k_\alpha \ell_\alpha} \right\rangle_{\text{IZ}} = \int_{U(N)} [dU] \ \prod_{\alpha=1}^{n} U_{i_\alpha j_\alpha} U^\dagger_{k_\alpha \ell_\alpha} e^{\text{tr}(XUYU^\dagger)}
    \label{IZcorrelator}
\end{equation}
The derivation of relations between these correlators and the investigation of different methods for their explicit calculation constitute the main subject of this paper. Although these integrals originally appeared in specific physical models, they have since been extensively studied in their own right as examples of zero-dimensional quantum field theories. One can therefore address the usual questions of quantum field theory within these models: the construction of generating functions, calculation of correlation functions, derivation of Schwinger--Dyson equations, identification of symmetries, and study of perturbative and non-perturbative effects. Related questions also arise in $(0+1)$-dimensional matrix models, which describe matrix quantum mechanics and have attracted considerable attention in recent years \cite{Han2020,Cho2025,LinZheng2026}.\\

An important aspect of studying matrix models is to understand the constraints imposed on their observables by the symmetries of the integration measure. In unitary matrix models, the invariance of the Haar measure gives rise to Ward identities, which relate correlators of different orders. Deriving such identities, understanding their structure, and investigating the extent to which they constrain the correlators are interesting problems in their own right. They can also provide a starting point for the development of systematic methods for calculating correlators. In this respect, the BGW model has a considerably simpler structure than the IZ model. In the BGW model, the external sources couple linearly to the unitary matrix elements, so that successive differentiation with respect to these sources directly generates higher-order correlators. In the IZ model, however, the interaction is bilinear in the external matrices and quadratic in the unitary matrix elements. Consequently, mixed derivatives with respect to $X$ and $Y$ generate combinations of correlators of different orders. As the order of differentiation increases, these expressions become
increasingly complicated. This motivates the introduction
of a diagrammatic language that allows us to organize such
expressions and the relations between them systematically.\\

Alongside the study of these constraints, another important problem is to obtain explicit expressions for the correlators. Although several approaches to the calculation of IZ correlators have been developed over time
\cite{9209074,Sha,Eynard2004,EyFe,0906.3518}, finding compact expressions and developing efficient methods that can be extended to higher-order correlators remain important questions. Of particular interest to us is the character expansion approach, which provides a natural algebraic framework for studying these quantities. While the character expansion of the IZ partition function in terms of Schur polynomials is well known, its extension to individual correlators is considerably more involved.\\

In this paper, we bring together several approaches that we have explored in the study of the BGW and IZ models. Our main objectives are to understand the structure of their correlators, derive constraints on them, and investigate different methods for obtaining their explicit expressions. We begin by developing a diagrammatic representation of higher-order derivatives of the IZ integral. We then derive a hierarchy of Ward identities and show how, by combining these identities with the unitarity of $U$, one can obtain closed systems of differential equations at each correlator order. The remaining part of the paper is devoted to different analytical, algebraic, and numerical approaches to the study of BGW and IZ correlators.\\
\newline
While some of these approaches lead to exact relations and explicit expressions, others reveal difficulties that remain to be resolved. Nevertheless, they provide complementary ways of understanding the structure of unitary matrix models and may serve as a starting point for further developments. We therefore find it useful to present these approaches together, discuss their applications and limitations, and illustrate them through explicit examples.\\
\newline
The paper is organized as follows:
\begin{itemize}
    \item We introduce a diagrammatic representation of unitary matrix elements and their contractions \cite{DolMor}. We establish diagrammatic differentiation rules and show that mixed derivatives of the IZ integral of arbitrary order can be expressed in terms of three basic diagrammatic
    generators. Using the combinatorial structure of partial matchings, we obtain a nonrecursive formula that generates all contributions at a given order of differentiation.
    \item Using the left invariance of the Haar measure, we derive a hierarchy of Ward identities for the IZ model. We discuss their relation to Virasoro constraints by considering arbitrary infinitesimal changes of the integration variables. The intermediate Ward identities relate $2n$-point correlators to weighted sums of $(2n+2)$-point correlators.
    \item Combining the intermediate Ward identities with the unitarity of $U$, we show how the weighted higher-order contributions can be eliminated in favor of eigenvalue derivatives and correlators of the original order. This leads to closed systems of differential equations at each correlator order. We demonstrate this reduction explicitly for lower-order correlators and then generalize it to arbitrary order.
    \item We verify the consistency of the Ward identities analytically for $N=2$, using the known expressions for the correlators. For higher values of $N$, we perform numerical checks using the Monte Carlo method.
    \item By performing Gaussian integration over the external sources of the BGW correlators, we establish their relation to the IZ correlators.
    \item We present the character expansion for higher-ordercorrelators in the BGW model.
    \item We consider the Eynard--Prats Ferrer formula as
    another approach to calculating IZ correlators and
    illustrate its practical application through an explicit calculation of a four-point correlator.
    \item Finally, starting from our earlier ansatz for the character expansion of the IZ pair correlator \cite{MS1}, we describe the steps leading to the compact formula in terms of Schur polynomial derivatives and Cherednik projectors recently proposed in \cite{MS2}.
\end{itemize}

\section{Tensor diagrams for unitary matrix models}

As discussed in the introduction, unlike in the BGW model, mixed derivatives of the IZ integral with respect to the external matrices $X$ and $Y$ generate combinations of correlators of different orders. As the order of differentiation increases, both the number of terms and the number of tensor indices grow, making the resulting expressions increasingly difficult to handle.
Following the diagrammatic approach of \cite{DolMor}, we
introduce a representation of unitary matrix elements and
their contractions. We then establish a set of diagrammatic differentiation rules and show how the contributions at any order of differentiation can be generated from three basic diagrammatic generators. Finally, using the combinatorial structure of partial matchings, we obtain a nonrecursive formula for mixed derivatives of the IZ integral.

\subsection{Diagrammatic representation of correlators}
In the diagrammatic representation of tensors, each tensor
is represented by a node with one leg for each of its indices.
Thus, a tensor $T_{i_1i_2\cdots i_r}$ is represented by a node
with $r$ legs, each carrying the corresponding index.
A contraction of two tensor indices is represented by
connecting the corresponding legs, while uncontracted legs
represent free indices. Since matrices are tensors with
two indices, their diagrammatic representation consists
of nodes with two legs. In particular, we represent the matrix elements of $U\in U(N)$ and its Hermitian conjugate by circular nodes
with two legs:
\begin{equation}
    U_{ij}\longleftrightarrow \Uopen{i}{j}, \qquad U^\dagger_{kl}\longleftrightarrow \Udopen{k}{l}
\end{equation}
The left and right legs of each node carry its first and second matrix indices, respectively. The elements of the external Hermitian matrices $X$ and $Y$ are represented by rectangular nodes:
\begin{equation}
    X_{pq}\longleftrightarrow \Afund{p}{q},
    \qquad
    Y_{mn}\longleftrightarrow \Bfund{m}{n}
\end{equation}
Products of matrix elements are represented by collections of nodes. For instance, a two-point correlator is represented as
\begin{equation}
    \left\langle U_{ik}U^\dagger_{lj}\right\rangle_{\text{IZ}}
    \longleftrightarrow
    \left\langle \Uopen{i}{k}\,\Udopen{l}{j}\right\rangle_{\text{IZ}}
\end{equation}
More generally, a $2n$-point correlator can be represented by stacking $n$ such pairs:
\begin{equation}
    \left\langle\prod_{a=1}^{n}U_{i_a j_a}U^\dagger_{k_a l_a}
    \right\rangle_{\text{IZ}}
    \longleftrightarrow
    \left\langle
    \begin{array}{c@{\qquad}c}
        \Uopen{i_1}{j_1} & \Udopen{k_1}{l_1}\\[1mm]
        \vdots & \vdots\\[1mm]
        \Uopen{i_n}{j_n} & \Udopen{k_n}{l_n}
    \end{array}
    \right\rangle_{\text{IZ}}
\end{equation}
The diagram represents a single correlator of all the displayed matrix elements, rather than a product of separate correlators. The same notation applies to the BGW model and to averages with respect to the Haar measure alone, with the corresponding subscript on the brackets.\\
\newline
A contraction is represented by joining two legs and summing over their common index. In particular, the unitarity relations
$UU^\dagger=U^\dagger U=I$ imply
\begin{equation}
    \sum_a U_{ia}U^\dagger_{aj}=\delta_{ij},
    \qquad
    \sum_a U^\dagger_{ia}U_{aj}=\delta_{ij}
\end{equation}
For the first contraction, the diagrammatic rule reads
\begin{equation}
    \BGWpairUUd{i}{j}\quad\longrightarrow\quad\DeltaLine{i}{j}
\end{equation}
This is an identity at the level of the integrand and can therefore be applied inside any correlator. For example, with the Haar measure
normalized to unity,
\begin{equation}
    \sum_a\left\langle U_{ia}U^\dagger_{aj}\right\rangle_{\text{Haar}}
    =\delta_{ij},
    \qquad
    \sum_a\left\langle U_{ia}U^\dagger_{aj}\right\rangle_{\text{IZ}}
    =\delta_{ij}I_{\text{IZ}}[X,Y]
\end{equation}
The factor of the partition function in the second equality is due to our use of unnormalized IZ correlators. An external matrix can be inserted between two unitary nodes. For example,
\begin{equation}
    (UXU^\dagger)_{ij}
    =\sum_{m,n}U_{im}X_{mn}U^\dagger_{nj}
    \quad\longleftrightarrow\quad \UXUrow{i}{j}
\end{equation}
Two weighted insertions that will occur repeatedly in the IZ model are
\begin{align}
    (UYU^\dagger)_{ij}
    &=\sum_{m,n}U_{im}Y_{mn}U^\dagger_{nj}
    \quad\longleftrightarrow\quad \UYUrow{i}{j},
    \\
    (U^\dagger XU)_{kl}
    &=\sum_{m,n}U^\dagger_{km}X_{mn}U_{nl}
    \quad\longleftrightarrow\quad \IZXrow{k}{l}
\end{align}
In the last diagram, the adjacent unlabeled legs are understood to be contracted. The order of the unitary nodes is important: the second insertion contains $U^\dagger XU$, rather than $UXU^\dagger$.

\subsection{Diagrammatic differentiation rules for the IZ integral}

Unlike in the BGW model, differentiation of the IZ integral with respect to the external matrices does not directly generate individual correlators \cite{MS1,MS2}. The action is bilinear in $X$ and $Y$, so mixed derivatives produce contributions involving different numbers of unitary matrix elements. We now show how these contributions can be generated using three basic diagrams.\\
\newline
For the purpose of matrix differentiation, we treat the entries of $X$ and $Y$ as independent variables in the complexified matrix space. The Hermitian or diagonal specialization may be imposed afterwards. We use
$\partial/\partial X_{j_a i_a}$ and $\partial/\partial Y_{k_b l_b}$ to keep the external indices of the $Y$-weighted insertion and of the unweighted pair in the order explained above. In particular, for $S_{\text{IZ}}=\Tr(XUYU^\dagger)$,
\begin{align}
    \frac{\partial S_{\text{IZ}}}{\partial X_{j_a i_a}} =(UYU^\dagger)_{i_a j_a},\qquad 
    \frac{\partial S_{\text{IZ}}}{\partial Y_{k_b l_b}} =(U^\dagger XU)_{l_b k_b}, \qquad
    \frac{\partial^2 S_{\text{IZ}}}
    {\partial X_{j_a i_a}\partial Y_{k_b l_b}} =U_{i_a k_b}U^\dagger_{l_b j_a}
\end{align}
Consequently, the three basic diagrammatic generators are
\begin{align}
    \mathcal{C}_{ab}
    &:=U_{i_a k_b}U^\dagger_{l_b j_a}
    \quad\longleftrightarrow\quad
    \Uopen{i_a}{k_b}\,\Udopen{l_b}{j_a},\\[1mm]
    \mathcal{X}_{b} &:=(U^\dagger XU)_{l_b k_b}
    \quad\longleftrightarrow\quad \IZXrow{l_b}{k_b},\\[1mm] \mathcal{Y}_{a} &:=(UYU^\dagger)_{i_a j_a}
    \quad\longleftrightarrow\quad \UYUrow{i_a}{j_a}
\end{align}
Here $a$ labels an $X$-derivative and $b$ labels a $Y$-derivative. The generator $\mathcal{Y}_a$ contains a $Y$-box, whereas $\mathcal{X}_b$ contains an $X$-box. The generator $\mathcal{C}_{ab}$ contains neither external matrix. Let us first differentiate the IZ integral with respect to $X$:
\begin{equation}
    \frac{\partial I_{\text{IZ}}[X,Y]}{\partial X_{j_1 i_1}}
    =\left\langle (UYU^\dagger)_{i_1 j_1}\right\rangle_{\text{IZ}}
    =\sum_{m,n}Y_{mn}
      \left\langle U_{i_1m}U^\dagger_{nj_1}\right\rangle_{\text{IZ}}
    \quad\longleftrightarrow\quad
    \left\langle \UYUrow{i_1}{j_1}\right\rangle_{\text{IZ}}
\end{equation}
A subsequent derivative with respect to $Y_{k_1 l_1}$ can act either on the explicit $Y$-box or on the exponential in the integral. The former contribution removes the $Y$-box and produces an unweighted pair of unitary matrix elements, the latter introduces another weighted pair. Thus,
\begin{equation}
    \begin{aligned}
    \frac{\partial^2 I_{\text{IZ}}[X,Y]}
    {\partial Y_{k_1 l_1}\partial X_{j_1 i_1}}
    =\left\langle\mathcal C_{11}\right\rangle_{\text{IZ}}
      +\left\langle\mathcal Y_1\mathcal X_1\right\rangle_{\text{IZ}} \longleftrightarrow
    \left\langle\Uopen{i_1}{k_1}\,\Udopen{l_1}{j_1}\right\rangle_{\text{IZ}}
    +\left\langle\begin{array}{c}
        \UYUrow{i_1}{j_1}\\[2mm]
        \IZXrow{l_1}{k_1}
    \end{array}\right\rangle_{\text{IZ}}
    \end{aligned}
    \label{39}
\end{equation}
The first term is a two-point correlator, whereas the second is a weighted sum of four-point correlators. This illustrates the difference between the mixed source derivatives in the IZ model and the linear source derivatives in the BGW model.

\paragraph{Differentiation of the basic diagrams.}
The same two types of contributions occur at every subsequent step. For any insertion $\mathcal O(U,U^\dagger;X,Y)$, the unnormalized correlator satisfies
\begin{align}
    \frac{\partial}{\partial X_{j_a i_a}}
    \left\langle\mathcal O\right\rangle_{\text{IZ}}
    &=\left\langle\frac{\partial\mathcal O}{\partial X_{j_a i_a}}
      \right\rangle_{\text{IZ}}
      +\left\langle\mathcal O\mathcal Y_a\right\rangle_{\text{IZ}},\\
    \frac{\partial}{\partial Y_{k_b l_b}}
    \left\langle\mathcal O\right\rangle_{\text{IZ}}
    &=\left\langle\frac{\partial\mathcal O}{\partial Y_{k_b l_b}}
      \right\rangle_{\text{IZ}}
      +\left\langle\mathcal O\mathcal X_b\right\rangle_{\text{IZ}}
\end{align}
For a product of generators, the first term is evaluated using the ordinary product rule. The only nonzero explicit derivatives of the generators are
\begin{equation}
    \frac{\partial\mathcal X_b}{\partial X_{j_a i_a}}
    =\mathcal C_{ab},
    \qquad
    \frac{\partial\mathcal Y_a}{\partial Y_{k_b l_b}}
    =\mathcal C_{ab}
\end{equation}
All explicit derivatives of $\mathcal C_{ab}$ vanish. In particular, a $Y$-derivative cannot remove an $X$-box, and an $X$-derivative cannot remove a $Y$-box. We illustrate these rules for a derivative with respect to $Y_{k_b l_b}$. If the insertion contains no $Y$-box, the original diagram remains unchanged and an $\mathcal X_b$ diagram is appended:
\begin{align}
    \frac{\partial}{\partial Y_{k_b l_b}}
    \left\langle\mathcal C_{ad}\right\rangle_{\text{IZ}}
    &=\left\langle\mathcal C_{ad}\mathcal X_b\right\rangle_{\text{IZ}}
    \quad\longleftrightarrow\quad
    \left\langle\begin{array}{c}
      \Uopen{i_a}{k_d}\,\Udopen{l_d}{j_a}\\[2mm]
      \IZXrow{l_b}{k_b}
    \end{array}\right\rangle_{\text{IZ}},\\[2mm]
    \frac{\partial}{\partial Y_{k_b l_b}}
    \left\langle\mathcal X_d\right\rangle_{\text{IZ}}
    &=\left\langle\mathcal X_d\mathcal X_b\right\rangle_{\text{IZ}}
    \quad\longleftrightarrow\quad
    \left\langle\begin{array}{c}
      \IZXrow{l_d}{k_d}\\[2mm]
      \IZXrow{l_b}{k_b}
    \end{array}\right\rangle_{\text{IZ}}
\end{align}
If the insertion contains a $Y$-box, differentiating it gives an additional contribution:
\begin{equation}
    \begin{aligned}
    \frac{\partial}{\partial Y_{k_b l_b}}
    \left\langle\mathcal Y_a\right\rangle_{\text{IZ}}
    =\left\langle\mathcal C_{ab}\right\rangle_{\text{IZ}}
      +\left\langle\mathcal Y_a\mathcal X_b\right\rangle_{\text{IZ}} \longleftrightarrow
    \left\langle\Uopen{i_a}{k_b}\,\Udopen{l_b}{j_a}\right\rangle_{\text{IZ}}
    +\left\langle\begin{array}{c}
      \UYUrow{i_a}{j_a}\\[2mm]
      \IZXrow{l_b}{k_b}
    \end{array}\right\rangle_{\text{IZ}}
    \end{aligned}
\end{equation}
The rule extends directly to a collection of diagrams. For example,
\begin{equation}
    \begin{aligned}
    \frac{\partial}{\partial Y_{k_b l_b}}
    \left\langle\mathcal Y_a\mathcal X_d\right\rangle_{\text{IZ}}
    &=\left\langle\mathcal C_{ab}\mathcal X_d\right\rangle_{\text{IZ}}
      +\left\langle\mathcal Y_a\mathcal X_d\mathcal X_b\right\rangle_{\text{IZ}}\\[2mm]
    &\longleftrightarrow
    \left\langle\begin{array}{c}
      \Uopen{i_a}{k_b}\,\Udopen{l_b}{j_a}\\[2mm]
      \IZXrow{l_d}{k_d}
    \end{array}\right\rangle_{\text{IZ}}
    +\left\langle\begin{array}{c}
      \UYUrow{i_a}{j_a}\\[2mm]
      \IZXrow{l_d}{k_d}\\[2mm]
      \IZXrow{l_b}{k_b}
    \end{array}\right\rangle_{\text{IZ}}
    \end{aligned}
\end{equation}
The rules for $X$-derivatives are analogous: an $X$-derivative either removes one of the existing $X$-boxes, producing a $\mathcal C$ diagram, or introduces a new $\mathcal Y$ diagram by acting on the exponential. Each eligible box gives a separate contribution. 

\paragraph{Examples of higher-order derivatives:}
Applying an additional $X$-derivative to \eqref{39}, we obtain three
contributions:
\begin{equation}
    \begin{aligned}
    &\frac{\partial^3 I_{\text{IZ}}[X,Y]}
    {\partial X_{j_2 i_2}\partial Y_{k_1 l_1}\partial X_{j_1 i_1}} =\left\langle\mathcal C_{11}\mathcal Y_2\right\rangle_{\text{IZ}}
      +\left\langle\mathcal C_{21}\mathcal Y_1\right\rangle_{\text{IZ}}
      +\left\langle\mathcal Y_1\mathcal Y_2\mathcal X_1\right\rangle_{\text{IZ}}
    \\[2mm]
    &\quad\longleftrightarrow
    \left\langle\begin{array}{c}
      \Uopen{i_1}{k_1}\,\Udopen{l_1}{j_1}\\[2mm]
      \UYUrow{i_2}{j_2}
    \end{array}\right\rangle_{\text{IZ}}
    +\left\langle\begin{array}{c}
      \Uopen{i_2}{k_1}\,\Udopen{l_1}{j_2}\\[2mm]
      \UYUrow{i_1}{j_1}
    \end{array}\right\rangle_{\text{IZ}}
    +\left\langle\begin{array}{c}
      \UYUrow{i_1}{j_1}\\[2mm]
      \UYUrow{i_2}{j_2}\\[2mm]
      \IZXrow{l_1}{k_1}
    \end{array}\right\rangle_{\text{IZ}}
    \end{aligned}
    \label{40}
\end{equation}
Differentiating once more with respect to $Y_{k_2 l_2}$ produces seven contributions. In terms of the generators, the result reads
\begin{equation}
    \begin{aligned}
    \frac{\partial^4 I_{\text{IZ}}[X,Y]}
    {\partial Y_{k_2 l_2}\partial X_{j_2 i_2}
     \partial Y_{k_1 l_1}\partial X_{j_1 i_1}} &=\left\langle\mathcal C_{11}\mathcal C_{22}\right\rangle_{\text{IZ}}
      +\left\langle\mathcal C_{12}\mathcal C_{21}\right\rangle_{\text{IZ}} +\left\langle\mathcal C_{11}\mathcal Y_2\mathcal X_2\right\rangle_{\text{IZ}}
      +\left\langle\mathcal C_{12}\mathcal Y_2\mathcal X_1\right\rangle_{\text{IZ}}\\
    &\qquad+\left\langle\mathcal C_{21}\mathcal Y_1\mathcal X_2\right\rangle_{\text{IZ}}
      +\left\langle\mathcal C_{22}\mathcal Y_1\mathcal X_1\right\rangle_{\text{IZ}}+\left\langle\mathcal Y_1\mathcal Y_2\mathcal X_1\mathcal X_2
      \right\rangle_{\text{IZ}}
    \end{aligned}
\end{equation}
The first two terms are four-point correlators, the next four are weighted six-point correlators, and the last is a weighted eight-pointcorrelator. Their diagrammatic   follow immediately from the three generators. For example, the first two terms correspond to:
\begin{equation}
    \left\langle\begin{array}{c}
      \Uopen{i_1}{k_1}\,\Udopen{l_1}{j_1}\\[2mm]
      \Uopen{i_2}{k_2}\,\Udopen{l_2}{j_2}
    \end{array}\right\rangle_{\text{IZ}}
    +\left\langle\begin{array}{c}
      \Uopen{i_1}{k_2}\,\Udopen{l_2}{j_1}\\[2mm]
      \Uopen{i_2}{k_1}\,\Udopen{l_1}{j_2}
    \end{array}\right\rangle_{\text{IZ}}
\end{equation}

\subsection{A nonrecursive formula for mixed derivatives} 

The differentiation rules provide a recursive procedure for generating all the diagrams. At higher orders, however, it is inconvenient to construct every intermediate derivative. We can instead generate the terms directly by keeping track of the possible pairings between $X$- and $Y$-derivatives. Let $r,s$ be nonnegative integers. We label the $X$-derivatives by $\{1,\ldots,r\}$ and the $Y$-derivatives by $\{1,\ldots,s\}$. A partial matching is a set
\begin{equation}
    P\subset\{1,\ldots,r\}\times\{1,\ldots,s\}
\end{equation}
such that each label on either side occurs at most once. Denote the set
of all such matchings, including the empty matching, by $\mathscr P_{r,s}$.
For each matching define
\begin{align}
    A(P)&=\{a\mid (a,b)\in P\text{ for some }b\},\\
    B(P)&=\{b\mid (a,b)\in P\text{ for some }a\}
\end{align}
A matched pair $(a,b)$ produces the generator $\mathcal C_{ab}$. An unmatched $X$-derivative produces $\mathcal Y_a$, while an unmatched $Y$-derivative produces $\mathcal X_b$.

\begin{proposition}
The mixed derivatives of the IZ integral admit the expansion
\begin{equation}
    \begin{aligned}
    &\left(\prod_{a=1}^{r}\frac{\partial}{\partial X_{j_a i_a}}\right)
     \left(\prod_{b=1}^{s}\frac{\partial}{\partial Y_{k_b l_b}}\right)
     I_{\text{IZ}}[X,Y] =\sum_{P\in\mathscr P_{r,s}}
    \left\langle
      \left(\prod_{(a,b)\in P}\mathcal C_{ab}\right)
      \left(\prod_{a\notin A(P)}\mathcal Y_a\right)
      \left(\prod_{b\notin B(P)}\mathcal X_b\right)
    \right\rangle_{\text{IZ}}
    \end{aligned}
    \label{rr1}
\end{equation}
Empty products are understood to be equal to unity.
\end{proposition}

\noindent\textit{Proof:}
Since the derivatives commute, we may first apply all $r$ derivatives with respect to $X$. This gives the insertion $\prod_{a=1}^{r}\mathcal Y_a$. Each subsequent $Y$-derivative either acts on one of the remaining $\mathcal Y$ generators and converts it into a $\mathcal C$ generator, or acts on the exponential and produces
an $\mathcal X$ generator. Once a $Y$-box has been removed it cannot be differentiated again, and an $\mathcal X$ generator is independent of $Y$. Thus every derivative produces exactly one of the two types of
contributions, and the labels of the derivatives that remove boxes form a partial matching. Conversely, every partial matching specifies one term in the product-rule expansion. This proves \eqref{rr1}. If some derivative indices coincide, their labels are still distinguished; identical terms then combine with the appropriate multiplicities.\hfill$\square$\\
\newline
For a matching of size $m$, one chooses $m$ labels from the $r$ $X$-derivatives, $m$ labels from the $s$ $Y$-derivatives, and a bijection between the selected sets. The number of labeled terms is therefore
\begin{equation}
    \mathcal N_{r,s}
    =\sum_{m=0}^{\min(r,s)}\binom{r}{m}\binom{s}{m}m!
\end{equation}
Each matching of size $m$ contains $m$ unweighted pairs and $r+s-2m$ weighted pairs, giving a correlator of order $2(r+s-m)$. As an illustration, consider $r=3$ and $s=2$. There is one empty matching, six matchings of size one, and six matchings of size two, so that $\mathcal N_{3,2}=13$. Writing out the corresponding groups, we obtain
\begin{equation}
    \begin{aligned}
    &\left(\prod_{a=1}^{3}\frac{\partial}{\partial X_{j_a i_a}}\right)
     \left(\prod_{b=1}^{2}\frac{\partial}{\partial Y_{k_b l_b}}\right)
     I_{\text{IZ}}[X,Y] =\left\langle\mathcal Y_1\mathcal Y_2\mathcal Y_3 \mathcal X_1\mathcal X_2\right\rangle_{\text{IZ}}\\
    &\qquad+\sum_{a=1}^{3}\sum_{b=1}^{2}
    \left\langle\mathcal C_{ab} \prod_{\substack{c=1\\c\ne a}}^{3}\mathcal Y_c\, \prod_{\substack{d=1\\d\ne b}}^{2}\mathcal X_d\right\rangle_{\text{IZ}} +\sum_{1\le a<c\le3}
    \left\langle (\mathcal C_{a1}\mathcal C_{c2}+\mathcal C_{a2}\mathcal C_{c1}) \prod_{\substack{e=1\\e\notin\{a,c\}}}^{3}\mathcal Y_e \right\rangle_{\text{IZ}}
    \end{aligned}
    \label{bigarva}
\end{equation}
These three groups contain ten-, eight-, and six-point correlators, respectively. Representative diagrams from the three groups are
\begin{equation}
    \left\langle\begin{array}{c}
      \UYUrow{i_1}{j_1}\\[1mm]
      \UYUrow{i_2}{j_2}\\[1mm]
      \UYUrow{i_3}{j_3}\\[1mm]
      \IZXrow{l_1}{k_1}\\[1mm]
      \IZXrow{l_2}{k_2}
    \end{array}\right\rangle_{\text{IZ}},\qquad
    \left\langle\begin{array}{c}
      \Uopen{i_1}{k_1}\,\Udopen{l_1}{j_1}\\[1mm]
      \UYUrow{i_2}{j_2}\\[1mm]
      \UYUrow{i_3}{j_3}\\[1mm]
      \IZXrow{l_2}{k_2}
    \end{array}\right\rangle_{\text{IZ}},\qquad
    \left\langle\begin{array}{c}
      \Uopen{i_1}{k_1}\,\Udopen{l_1}{j_1}\\[1mm]
      \Uopen{i_2}{k_2}\,\Udopen{l_2}{j_2}\\[1mm]
      \UYUrow{i_3}{j_3}
    \end{array}\right\rangle_{\text{IZ}}.
\end{equation}
The partial-matching formula thus generates the entire expansion at a given order without requiring the intermediate derivatives. It does not by itself evaluate the individual correlators appearing in the expansion. In the following discussion, we shall use the same
diagrammatic notation to represent the Ward identities and investigate how their weighted higher-order contributions can be eliminated by unitarity contractions.

\section{Ward identities for the IZ model}
In this section, we derive a hierarchy of Ward identities
for the IZ model from the invariance of the Haar measure.
The normalized Haar measure on $U(N)$ is invariant under
both left and right multiplication by a fixed unitary matrix
$V\in U(N)$. Namely, for any integrable function $F(U)$,
\begin{equation}
    \int_{U(N)}dU\,F(VU) =  \int_{U(N)}dU\,F(UV) = \int_{U(N)}dU\,F(U), \qquad \int_{U(N)}dU=1
\end{equation}
We first use the left invariance of the Haar measure to
derive a differential constraint on the generating function
of IZ correlators. Differentiating this constraint with
respect to auxiliary matrix sources, we obtain relations
between correlators of different orders. The corresponding
identities arising from right invariance can be obtained
by an analogous procedure and are related to those derived
from left invariance by the interchange of $X$ and $Y$
and of $U$ and $U^\dagger$.
\subsection{Ward identity for the generating function}
To generate IZ correlators, we introduce two independent auxiliary matrix sources, $J$ and  $K$, and define
\begin{equation}
    \ZIZ[J,K] = \int_{U(N)} \dd U\,
    \exp\!\left[ \Tr(XUYU^\dagger) + \sum_{a,b} J_{ab}U_{ab} + \sum_{a,b} K_{ab}U^\dagger_{ab}
    \right]
    \label{ss1}
\end{equation}
At vanishing sources, this reduces to the original IZ partition function:
\begin{equation}
    \left.\ZIZ[J,K]\right|_{J=K=0}
    = I_{IZ}[X,Y]
\end{equation}
The Haar measure is invariant under left multiplication,
$U\mapsto e^{\varepsilon A}U$, where $A^\dagger=-A$.
Differentiating at $\varepsilon=0$, we obtain an identity that is complex-linear in the generator $A$, with variations $\delta U=AU$ and $\delta U^\dagger=-U^\dagger A$. Since the anti-Hermitian matrices span the space of complex matrices over $\mathbb C$, this infinitesimal identity extends to any complex matrix $A$. In particular, we may choose $A=E_{pq}$, where $E_{pq}$ is the elementary matrix
\begin{equation}
    (E_{pq})_{ij}=\delta_{ip}\delta_{jq}
\end{equation}
The corresponding infinitesimal variations are
\begin{equation}
    \delta U=E_{pq}U, \qquad \delta U^\dagger=-U^\dagger E_{pq}
    \label{dod2}
\end{equation}
In component notation, these become
\begin{align}
    \delta U_{ij}
    &=(E_{pq}U)_{ij}
    =\sum_a \delta_{ip}\delta_{aq}U_{aj}
    =\delta_{ip}U_{qj},\label{533} \\
    \delta U^\dagger_{kl} &=-(U^\dagger E_{pq})_{kl}
    =-\sum_a U^\dagger_{ka}\delta_{ap}\delta_{ql}
    =-\delta_{ql}U^\dagger_{kp}
    \label{544}
\end{align}
Let us first calculate the variation of the IZ action,
\begin{equation}
    S_{\text{IZ}}(U)=\Tr(XUYU^\dagger)
\end{equation}
Using \eqref{dod2} and the cyclicity of the trace, we find
\begin{equation}
    \delta S_{\text{IZ}} = \Tr(X\,\delta U\,Y U^\dagger) +\Tr(X U Y\,\delta U^\dagger)  = \Tr(X E_{pq}U Y U^\dagger) -\Tr(X U Y U^\dagger E_{pq}) \notag = \Tr([X,E_{pq}]U Y U^\dagger)
\end{equation}
We take the external matrices to be diagonal,
\begin{equation}
    X=\text{diag}(x_1,\ldots,x_N),
    \qquad Y=\text{diag}(y_1,\ldots,y_N)
\end{equation}
Since
\begin{equation}
    [X,E_{pq}]=(x_p-x_q)E_{pq},
\end{equation}
and $\Tr(E_{pq}A)=A_{qp}$, the variation of the action reduces to
\begin{align}
    \delta S_{\text{IZ}}=(x_p-x_q)(UYU^\dagger)_{qp} =(x_p-x_q)\sum_c y_c U_{qc}U^\dagger_{cp}
    \label{611}
\end{align}
The variations of the two source terms follow directly from \eqref{533} and \eqref{544}:
\begin{align}
    \delta\left(\sum_{a,b}J_{ab}U_{ab}\right)
    &= \sum_{a,b}J_{ab}\delta_{ap}U_{qb}
    =\sum_b J_{pb}U_{qb},\\
    \delta\left(\sum_{a,b}K_{ab}U^\dagger_{ab}\right) &= -\sum_{a,b}K_{ab}\delta_{bq}U^\dagger_{ap} =-\sum_a K_{aq}U^\dagger_{ap}
\end{align}
Denoting the full exponent in \eqref{ss1} by $S_{\text{tot}}$, we obtain
\begin{equation}
    \delta S_{\text{tot}} = \sum_b J_{pb}U_{qb} -\sum_a K_{aq}U^\dagger_{ap} +(x_p-x_q)\sum_c y_c U_{qc}U^\dagger_{cp}
    \label{ss2}
\end{equation}
By the left invariance of the Haar measure, the integral of the infinitesimal variation vanishes:
\begin{equation}
    0=\int_{U(N)}\dd U\,\delta(e^{S_{\text{tot}}}) =\int_{U(N)}\dd U\, \delta S_{\text{tot}}\,e^{S_{\text{tot}}}
    \label{ss3}
\end{equation}
Inside the generating function, insertions of matrix elements can be generated by differentiation with respect to the sources:
\begin{equation}
    U_{ab}\longrightarrow\frac{\partial}{\partial J_{ab}}, \qquad U^\dagger_{ab}\longrightarrow\frac{\partial}{\partial K_{ab}}
\end{equation}
Substituting \eqref{ss2} into \eqref{ss3}, we obtain the Ward differential operator
\begin{equation}
    \widehat{W}_{pq} = \sum_b J_{pb}\frac{\partial}{\partial J_{qb}} -\sum_a K_{aq}\frac{\partial}{\partial K_{ap}} +(x_p-x_q)\sum_c y_c \frac{\partial^2}{\partial J_{qc}\,\partial K_{cp}}
    \label{ss4}
\end{equation}
The generating function therefore satisfies
\begin{equation}
    \boxed{\widehat{W}_{pq}\ZIZ[J,K]=0}
    \label{dd2}
\end{equation}
Ward identities in matrix models have traditionally been studied in the form of Virasoro and $\mathcal{W}$-constraints
\cite{MirMor1990,GMMMO1991,KMMOZ1991}, including their
formulation for unitary matrix models
\cite{BowickMorozovShevitz1991,MMS1994}.
To establish their relation to the Ward identities obtained
above, let us consider a more general infinitesimal
transformation
\begin{equation}
    \delta U=A(U,U^\dagger)U,\qquad
    \delta U^\dagger=-U^\dagger A(U,U^\dagger),
    \qquad A^\dagger=-A
\end{equation}
This transformation preserves the unitarity condition,
since $\delta(UU^\dagger)=AUU^\dagger-UU^\dagger A=0$.
Unlike the elementary transformations considered above,
the generator $A$ now depends on the integration variables.
Expanding it in the basis of elementary matrices, we write
\begin{equation}
    A(U,U^\dagger)=\sum_{p,q}A_{pq}(U,U^\dagger)E_{pq},
    \qquad \delta_A=\sum_{p,q}A_{pq}\delta^{(pq)}
\end{equation}
Since the elementary transformations preserve the Haar
measure in the infinitesimal sense, the integral of a
total variation vanishes. We therefore obtain the
general change-of-variables identity
\begin{equation}
    0=\sum_{p,q}\int_{U(N)}dU \ \delta^{(pq)} \left(A_{pq}e^{S_{\mathrm{tot}}}\right)
\end{equation}
Expanding the variation gives
\begin{equation}
    0=\int_{U(N)}dU\,e^{S_{\mathrm{tot}}} \sum_{p,q} \left[ \delta^{(pq)}A_{pq} +A_{pq}\delta^{(pq)}S_{\mathrm{tot}} \right]
\end{equation}
The first term accounts for the variation of the measure
under a matrix-dependent transformation. After
complexification, the coefficients $A_{pq}$ can be chosen
as arbitrary polynomials in the matrix elements of $U$
and $U^\dagger$. The corresponding identity can then be
expressed in terms of the Ward operators
\eqref{ss4} as
\begin{equation}
\sum_{p,q} A_{pq}\left( \frac{\partial}{\partial J}, \frac{\partial}{\partial K} \right)  \widehat W_{pq}\ZIZ[J,K]=0
\end{equation}
Thus, the Ward operators together with their source
derivatives generate the Ward identities associated with
arbitrary polynomial variations. To obtain the Virasoro constraints, we consider the particular choice $A=U^n$. Although $U^n$ is not generally anti-Hermitian, it can be expressed as a complex linear combination of two anti-Hermitian matrices:
\begin{equation}
    U^n= \underbrace{\frac{U^n-U^{-n}}{2}}_{A_n^{(1)}}  -i\underbrace{\frac{i(U^n+U^{-n})}{2}}_{A_n^{(2)}}
\end{equation}
As in the case of the elementary matrices $E_{pq}$,
the corresponding infinitesimal identity is understood
through complexification. We therefore obtain
\begin{equation}
    \delta_n U=U^{n+1}, \qquad \delta_n U^\dagger=-U^{n-1}
    \label{virvar}
\end{equation}
Expanding $U^n$ in the basis of elementary matrices,
we can express these variations through the elementary
transformations
\begin{equation}
    \delta_n=\sum_{p,q}(U^n)_{pq}\delta^{(pq)}
\end{equation}
These transformations satisfy the centerless Virasoro
algebra (the Witt algebra),
\begin{equation}
    [\delta_m,\delta_n]=(n-m)\delta_{m+n}
\end{equation}
Substituting $A_{pq}=(U^n)_{pq}$ into the general change-of-variables identity, we obtain
\begin{equation}
    0=\sum_{p,q}\int_{U(N)}dU \ \delta^{(pq)} \left((U^n)_{pq}e^{S_{\mathrm{tot}}}\right)
\end{equation}
Expanding the variation gives
\begin{equation}
    0=\int_{U(N)}dU\,e^{S_{\mathrm{tot}}} \left[ \sum_{p,q}\delta^{(pq)}(U^n)_{pq} +\delta_n S_{\mathrm{tot}} \right]
    \label{vir45}
\end{equation}
The corresponding Virasoro constraints can therefore be
obtained directly from the identities \eqref{ss4}:
\begin{equation}
    \widehat{\mathcal L}_n\ZIZ[J,K]=0,  \qquad \widehat{\mathcal L}_n =\sum_{p,q} \left[ \left(\frac{\partial}{\partial J}\right)^n \right]_{pq}\widehat W_{pq}, \qquad n\geq 0
    \label{viravira}
\end{equation}
Here the additional source derivatives act on the entire
expression $\widehat W_{pq}\ZIZ[J,K]$, including the
source coefficients of $\widehat W_{pq}$. The
differentiation of these coefficients accounts for the
first term in \eqref{vir45}. Using the Leibniz rule,
for $n\geq 1$ we find
\begin{equation}
\begin{aligned}
    \sum_{p,q}\delta^{(pq)}(U^n)_{pq} =\sum_{r=0}^{n-1}\sum_{p,q} (U^r)_{pp}(U^{n-r})_{qq} =N\Tr U^n+ \sum_{r=1}^{n-1}\Tr U^r\,\Tr U^{n-r}
\end{aligned}
\end{equation}
On the other hand, the variation of the IZ action under
\eqref{virvar} gives
\begin{equation}
    \delta_n S_{\mathrm{IZ}} =\Tr\left(  XU^{n+1}YU^\dagger-XUYU^{n-1}
    \right)
\end{equation}
Expressing these contributions, together with the variations
of the source terms, in terms of source derivatives and
using the unitarity of $U$, we obtain the following
expressions for the first two positive-mode generators
acting on $Z_{\mathrm{IZ}}[J,K]$:
\begin{equation}
\begin{aligned}
\widehat{\mathcal L}_1= N\sum_i\frac{\partial}{\partial J_{ii}} +\sum_{i,j,a}x_i y_j \frac{\partial^3} {\partial J_{ia}\partial J_{aj}\partial K_{ji}} -\sum_i x_i y_i\frac{\partial}{\partial J_{ii}} +\sum_{i,j,a}J_{ij} \frac{\partial^2} {\partial J_{ia}\partial J_{aj}} -\sum_i K_{ii}
\end{aligned}
\end{equation}
\begin{equation}
\begin{aligned}
    \widehat{\mathcal L}_2={}& N\sum_{i,j} \frac{\partial^2}{\partial J_{ij}\partial J_{ji}} +\sum_{i,j}
    \frac{\partial^2}{\partial J_{ii}\partial J_{jj}}
    +\sum_{i,j,a,b}x_i y_j \frac{\partial^4} {\partial J_{ia}\partial J_{ab} \partial J_{bj}\partial K_{ji}}
    -\sum_{i,j}x_i y_j \frac{\partial^2}{\partial J_{ij}\partial J_{ji}}
    \\[2mm]
    &+\sum_{i,j,a,b}J_{ij} \frac{\partial^3} {\partial J_{ia}\partial J_{ab}\partial J_{bj}}
    -\sum_{i,j}K_{ij} \frac{\partial}{\partial J_{ij}}
\end{aligned}
\end{equation}
In particular, the first two terms of $\widehat{\mathcal L}_2$
originate from the measure contribution $N\Tr U^2+(\Tr U)^2$, exhibiting the characteristic double-trace structure of the Virasoro constraints. Thus, the Virasoro constraints arise as particular combinations of the Ward identities, corresponding
to the choice $A=U^n$ in the general change-of-variables
identity. Since our interest is in individual matrix-element
correlators, in the following subsection we work directly
with the operators $\widehat W_{pq}$.

\subsection{Relation between two-point and four-point correlators}

Equation \eqref{dd2} encodes a hierarchy of constraints on IZ correlators. Differentiating it with respect to the auxiliary sources and subsequently setting $J=K=0$, we extract identities relating correlators of different orders. We first consider the identity obtained by applying one \(J\)-derivative and one $K$-derivative:
\begin{equation}
    \left. \frac{\partial^2}{\partial J_{ij}\,\partial K_{kl}} \left(\widehat{W}_{pq}\ZIZ[J,K]\right) \right|_{J=K=0}=0
\end{equation}
Extending the unnormalized correlator notation introduced in Section 1 to an arbitrary insertion $\mathcal O(U,U^\dagger)$, we write
\begin{equation}
    \left\langle\mathcal O(U,U^\dagger)\right\rangle_{\text{IZ}} := \int_{U(N)}\dd U\,\mathcal O(U,U^\dagger) e^{\Tr(XUYU^\dagger)}
\end{equation}
Let us evaluate the contributions of the three terms of the Ward operator \eqref{ss4} separately. The first term is linear in $J$. Applying the product rule, we find
\begin{align}
    \frac{\partial^2}{\partial J_{ij}\,\partial K_{kl}} \left(\sum_b J_{pb}\frac{\partial\ZIZ}{\partial J_{qb}}\right) =& \sum_b \frac{\partial J_{pb}}{\partial J_{ij}} \frac{\partial^2\ZIZ}{\partial J_{qb}\,\partial K_{kl}} +\sum_b J_{pb} \frac{\partial^3\ZIZ} {\partial J_{ij}\,\partial J_{qb}\,\partial K_{kl}} \\ =&
    \delta_{ip}\frac{\partial^2\ZIZ} {\partial J_{qj}\,\partial K_{kl}}
    +\sum_b J_{pb} \frac{\partial^3\ZIZ} {\partial J_{ij}\,\partial J_{qb}\,\partial K_{kl}}
\end{align}
Here we used $\partial J_{pb}/\partial J_{ij}=\delta_{ip}\delta_{bj}$. The term proportional to $J_{pb}$ vanishes when the sources are set to zero. Thus,
\begin{align}
    \left. \frac{\partial^2}{\partial J_{ij}\,\partial K_{kl}} \left(\sum_b J_{pb}\frac{\partial\ZIZ}{\partial J_{qb}}\right) \right|_{J=K=0} = \left.\delta_{ip}\frac{\partial^2\ZIZ} {\partial J_{qj}\,\partial K_{kl}}\right|_{J=K=0} =\delta_{ip}\left\langle U_{qj}U^\dagger_{kl} \right\rangle_{\text{IZ}}
    \label{ss5}
\end{align}
Similarly, the second term is linear in $K$. Using $\partial K_{aq}/\partial K_{kl}=\delta_{ak}\delta_{ql}$,
we obtain
\begin{align}
    \frac{\partial^2}{\partial J_{ij}\,\partial K_{kl}} \left(-\sum_a K_{aq}\frac{\partial\ZIZ}{\partial K_{ap}}\right) = -\delta_{ql}\frac{\partial^2\ZIZ}
        {\partial J_{ij}\,\partial K_{kp}} -\sum_a K_{aq}\frac{\partial^3\ZIZ} {\partial J_{ij}\,\partial K_{kl}\,\partial K_{ap}}
\end{align}
Setting the sources to zero gives
\begin{align}
    \left.
    \frac{\partial^2}{\partial J_{ij}\,\partial K_{kl}}
    \left(-\sum_a K_{aq}\frac{\partial\ZIZ}{\partial K_{ap}}\right) \right|_{J=K=0} = \left.\delta_{ql}\frac{\partial^2\ZIZ} {\partial J_{ij}\,\partial K_{kp}}\right|_{J=K=0}
    =-\delta_{ql}\left\langle U_{ij}U^\dagger_{kp} \right\rangle_{\text{IZ}}
    \label{ss7}
\end{align}
Unlike the first two terms, the third term contains no explicit dependence on the sources. Its differentiation therefore generates four insertions of unitary matrix elements:
\begin{equation}
\begin{aligned}
    \left.
    \frac{\partial^2}{\partial J_{ij}\,\partial K_{kl}}
    \left[(x_p-x_q)\sum_c y_c \frac{\partial^2\ZIZ}{\partial J_{qc}\,\partial K_{cp}}\right] \right|_{J=K=0} =& (x_p-x_q)\sum_c y_c
    \left.\frac{\partial^4\ZIZ} {\partial J_{ij}\,\partial J_{qc}\,\partial K_{cp}\,\partial K_{kl}} \right|_{J=K=0} =\\=& (x_p-x_q)\sum_c y_c \left\langle U_{ij}U_{qc}U^\dagger_{cp}U^\dagger_{kl} \right\rangle_{\text{IZ}}
    \label{ss6}
    \end{aligned}
\end{equation}
Combining \eqref{ss5}, \eqref{ss7}, and \eqref{ss6}, we obtain the Ward identity
\begin{equation}
\boxed{ \begin{aligned} \delta_{ip}\left\langle U_{qj}U^\dagger_{kl}\right\rangle_{\text{IZ}} -\delta_{ql}\left\langle U_{ij}U^\dagger_{kp}\right\rangle_{\text{IZ}} +(x_p-x_q)\sum_c y_c \left\langle U_{ij}U_{qc}U^\dagger_{cp}U^\dagger_{kl} \right\rangle_{\text{IZ}}=0
\end{aligned}}
\label{811}
\end{equation}
This identity relates two-point correlators to a weighted sum of four-point correlators. In particular, for $p\ne q$ and $x_p\ne x_q$, it determines this weighted sum in terms of two-point correlators. It does not, in general, determine the individual four-point correlators appearing in the sum. Equivalently, we can express \eqref{811} as a differential constraint on the generating function at vanishing sources. Defining
\begin{equation}
    \begin{aligned}
    \mathcal W_{pq} =\delta_{ip}\frac{\partial^2}{\partial J_{qj}\,\partial K_{kl}} -\delta_{ql}\frac{\partial^2}{\partial J_{ij}\,\partial K_{kp}} +(x_p-x_q)\sum_c y_c \frac{\partial^4} {\partial J_{ij}\,\partial J_{qc}\,\partial K_{cp}\,\partial K_{kl}}
    \end{aligned}
    \label{822}
\end{equation}
we have
\begin{equation}
    \left.\mathcal W_{pq}\ZIZ[J,K]\right|_{J=K=0}=0
\end{equation}
The insertion indices $i,j,k,l$ in $\mathcal W_{pq}$ are kept implicit.

\subsection{Ward identities for higher-order correlators}

The preceding calculation can be extended to correlators
containing an arbitrary number of matrix elements. Rather than repeating the differentiation of the generating function, it is convenient to derive the higher-order identities directly from the invariance of the Haar measure. For an arbitrary polynomial insertion $\mathcal O(U,U^\dagger)$, left invariance implies
\begin{equation}
    0=\int_{U(N)}\dd U\, \delta\left[\mathcal O(U,U^\dagger)e^{S_{\text{IZ}}}\right]
\end{equation}
Applying the product rule and using \eqref{611}, we obtain
\begin{equation}
    \left\langle\delta\mathcal O\right\rangle_{\text{IZ}}
    +(x_p-x_q)\sum_c y_c
    \left\langle\mathcal O\,U_{qc}U^\dagger_{cp}
    \right\rangle_{\text{IZ}}=0
    \label{dd1}
\end{equation}
This is a general form of the Ward identity, from which the relations for correlators of different orders can be obtained by choosing the insertion $\mathcal O$. Consider the insertion associated with a $2n$-point correlator,
\begin{equation}
    \mathcal O(U,U^\dagger) =\prod_{\alpha=1}^{n} U_{i_\alpha j_\alpha} \prod_{\beta=1}^{n} U^\dagger_{k_\beta l_\beta}
\end{equation}
Using \eqref{533}, the variation of the product of $U$'s is
\begin{equation}
    \delta\left(\prod_{\alpha=1}^n U_{i_\alpha j_\alpha}\right) = \sum_{\alpha=1}^n
    (\delta U_{i_\alpha j_\alpha})
    \prod_{\substack{\gamma=1\\\gamma\ne\alpha}}^n
        U_{i_\gamma j_\gamma} = \sum_{\alpha=1}^n
    \delta_{i_\alpha p} U_{qj_\alpha} \prod_{\substack{\gamma=1\\\gamma\ne\alpha}}^n
        U_{i_\gamma j_\gamma}
\end{equation}
Similarly, using \eqref{544}, the variation of the product of $U^\dagger$'s is
\begin{align}
    \delta\left(\prod_{\beta=1}^n U^\dagger_{k_\beta l_\beta}\right) = \sum_{\beta=1}^n (\delta U^\dagger_{k_\beta l_\beta}) \prod_{\substack{\gamma=1\\\gamma\ne\beta}}^n
        U^\dagger_{k_\gamma l_\gamma} = -\sum_{\beta=1}^n \delta_{l_\beta q}U^\dagger_{k_\beta p} \prod_{\substack{\gamma=1\\\gamma\ne\beta}}^n
        U^\dagger_{k_\gamma l_\gamma}
\end{align}
The variation of the complete insertion follows by applying the product rule once more:
\begin{equation}
    \begin{aligned}
        \delta\mathcal O = \sum_{\alpha=1}^n \delta_{i_\alpha p} U_{qj_\alpha}
        \prod_{\substack{\gamma=1\\\gamma\ne\alpha}}^n
            U_{i_\gamma j_\gamma} \prod_{\beta=1}^n U^\dagger_{k_\beta l_\beta} -\sum_{\beta=1}^n\delta_{l_\beta q}U^\dagger_{k_\beta p} \prod_{\alpha=1}^n U_{i_\alpha j_\alpha}\prod_{\substack{\gamma=1\\\gamma\ne\beta}}^n U^\dagger_{k_\gamma l_\gamma}
    \end{aligned}
\end{equation}
Substituting this expression into \eqref{dd1}, we obtain the general higher-order Ward identity
\begin{equation}
\boxed{
    \begin{aligned}
        &\sum_{\alpha=1}^n \delta_{i_\alpha p}
        \left\langle
        U_{qj_\alpha} \prod_{\substack{\gamma=1\\\gamma\ne\alpha}}^n U_{i_\gamma j_\gamma}
        \prod_{\beta=1}^n U^\dagger_{k_\beta l_\beta}
        \right\rangle_{\text{IZ}} -\sum_{\beta=1}^n \delta_{l_\beta q}
        \left\langle U^\dagger_{k_\beta p}
        \prod_{\alpha=1}^n U_{i_\alpha j_\alpha}
        \prod_{\substack{\gamma=1\\\gamma\ne\beta}}^n U^\dagger_{k_\gamma l_\gamma}
        \right\rangle_{\text{IZ}}
        \\ &+(x_p-x_q)\sum_{c=1}^{N} y_c
        \left\langle \prod_{\alpha=1}^n U_{i_\alpha j_\alpha} \prod_{\beta=1}^n U^\dagger_{k_\beta l_\beta}U_{qc}U^\dagger_{cp} \right\rangle_{\text{IZ}}=0
    \end{aligned}}
    \label{finalid}
\end{equation}
The first two sums arise from the $n$ possible variations of the $U$'s and the $n$ possible variations of the $U^\dagger$'s, respectively. The final term arises from the variation of the action and contains two additional matrix elements. Thus, at each order, the Ward identity relates a linear combination of $2n-$point correlators to a weighted sum of $(2n+2)$-point correlators. For$ n=1$, this reduces to \eqref{811}. As in \eqref{822}, we can express \eqref{finalid} in terms of source derivatives. Define the differential operator
\begin{equation}
    \begin{aligned}
    \mathcal W^{(n)}_{pq} =&\sum_{\alpha=1}^{n}\delta_{i_\alpha p} \frac{\partial}{\partial J_{qj_\alpha}} \prod_{\substack{\gamma=1\\\gamma\ne\alpha}}^n \frac{\partial}{\partial J_{i_\gamma j_\gamma}} \prod_{\beta=1}^n \frac{\partial}{\partial K_{k_\beta l_\beta}} -\sum_{\beta=1}^{n}\delta_{l_\beta q} \frac{\partial}{\partial K_{k_\beta p}} \prod_{\alpha=1}^n \frac{\partial}{\partial J_{i_\alpha j_\alpha}} \prod_{\substack{\gamma=1\\\gamma\ne\beta}}^n \frac{\partial}{\partial K_{k_\gamma l_\gamma}}+ \\
    &+(x_p-x_q)\sum_{c=1}^N y_c \frac{\partial^2}{\partial J_{qc}\,\partial K_{cp}} \prod_{\alpha=1}^n \frac{\partial}{\partial J_{i_\alpha j_\alpha}} \prod_{\beta=1}^n \frac{\partial}{\partial K_{k_\beta l_\beta}}
    \end{aligned}
\end{equation}
The corresponding differential constraint is
\begin{equation}
    \left.\mathcal W^{(n)}_{pq}\ZIZ[J,K]\right|_{J=K=0}=0
\end{equation}
This is the same identity as \eqref{finalid}, obtained equivalently by applying $n$ derivatives with respect to $J$ and $n$ derivatives with respect to $K$ to \eqref{dd2} before setting the sources to zero.

\paragraph{Examples:}
To illustrate the structure of the hierarchy, let us write
\eqref{finalid} explicitly for $n=2$ and $n=3$. For $n=2$, the variation of the insertion contains four terms,
two arising from $U$ and two from $U^\dagger$. The resulting identity relates four-point and six-point correlators:
\begin{equation}
    \begin{aligned}
        &\delta_{i_1p}
        \left\langle U_{qj_1}U_{i_2j_2} U^\dagger_{k_1l_1}U^\dagger_{k_2l_2}\right\rangle_{\text{IZ}}+\delta_{i_2p}
        \left\langle U_{i_1j_1}U_{qj_2} U^\dagger_{k_1l_1}U^\dagger_{k_2l_2}\right\rangle_{\text{IZ}} -\delta_{l_1q}
        \left\langle U_{i_1j_1}U_{i_2j_2} U^\dagger_{k_1p}U^\dagger_{k_2l_2}\right\rangle_{\text{IZ}}
        \\
        &-\delta_{l_2q}
        \left\langle U_{i_1j_1}U_{i_2j_2} U^\dagger_{k_1l_1}U^\dagger_{k_2p}\right\rangle_{\text{IZ}}+(x_p-x_q)\sum_c y_c
        \left\langle U_{i_1j_1}U_{i_2j_2}
        U^\dagger_{k_1l_1}U^\dagger_{k_2l_2} U_{qc}U^\dagger_{cp}\right\rangle_{\text{IZ}}=0
    \end{aligned}
    \label{9111}
\end{equation}

For $n=3$, there are six terms arising from the variation of the insertion. The variation of the action produces a weighted eight-point correlator, and the identity takes the form
\begin{equation}
    \begin{aligned}
        &\delta_{i_1p}
        \left\langle U_{qj_1}U_{i_2j_2}U_{i_3j_3} U^\dagger_{k_1l_1}U^\dagger_{k_2l_2}U^\dagger_{k_3l_3} \right\rangle_{\text{IZ}} +\delta_{i_2p}
        \left\langle U_{i_1j_1}U_{qj_2}U_{i_3j_3} U^\dagger_{k_1l_1}U^\dagger_{k_2l_2}U^\dagger_{k_3l_3}
        \right\rangle_{\text{IZ}} + \\ &+ \delta_{i_3p}
        \left\langle U_{i_1j_1}U_{i_2j_2}U_{qj_3} U^\dagger_{k_1l_1}U^\dagger_{k_2l_2}U^\dagger_{k_3l_3}
        \right\rangle_{\text{IZ}} -\delta_{l_1q}
        \left\langle U_{i_1j_1}U_{i_2j_2}U_{i_3j_3} U^\dagger_{k_1p}U^\dagger_{k_2l_2}U^\dagger_{k_3l_3}
        \right\rangle_{\text{IZ}} - \\
        &- \delta_{l_2q}
        \left\langle U_{i_1j_1}U_{i_2j_2}U_{i_3j_3} U^\dagger_{k_1l_1}U^\dagger_{k_2p}U^\dagger_{k_3l_3}
        \right\rangle_{\text{IZ}} -\delta_{l_3q}
        \left\langle U_{i_1j_1}U_{i_2j_2}U_{i_3j_3} U^\dagger_{k_1l_1}U^\dagger_{k_2l_2}U^\dagger_{k_3p}
        \right\rangle_{\text{IZ}}+
        \\
        &+(x_p-x_q)\sum_{c=1}^{N}y_c
        \left\langle U_{i_1j_1}U_{i_2j_2}U_{i_3j_3}U^\dagger_{k_1l_1}U^\dagger_{k_2l_2}U^\dagger_{k_3l_3} U_{qc}U^\dagger_{cp}
        \right\rangle_{\text{IZ}}=0
    \end{aligned}
    \label{9222}
\end{equation}
These examples illustrate how the number of tensor indices and terms grows with the order of the correlators, even though the underlying variation rules remain the same. A more important difficulty, however, is that the resulting hierarchy of Ward identities is not closed: each identity relates $2n$-point correlators to a weighted sum of $(2n+2)$-point correlators. It is therefore natural to ask whether these higher-order contributions can be eliminated to obtain differential
equations involving correlators of the same order.
As we shall see in the following section, this can be achieved by combining the Ward identities with the unitarity of $U$.

\section{Towards closed Ward hierarchy}

The Ward identities derived in the previous section relate $2n$-point correlators to weighted sums of $(2n+2)$-point correlators. In their original form, these identities therefore constitute an open hierarchy.
We now show that the weighted higher-order contributions can be eliminated by combining the Ward identities with the unitarity of $U$. The resulting differential equations involve only correlators of the same order. We first demonstrate this procedure for two-point correlators and then extend it to higher orders. Throughout this section, the correlators are unnormalized, and the external matrices $X$ and $Y$ are diagonal. We initially assume that the eigenvalues of $X$ are pairwise distinct.

\subsection{Two-point correlators}
Let us return to the Ward identity \eqref{811},
\begin{equation}
\begin{aligned}
0={}&\delta_{ip}\left\langle U_{qj}U^\dagger_{kl}\right\rangle_{\text{IZ}}
-\delta_{lq}\left\langle U_{ij}U^\dagger_{kp}\right\rangle_{\text{IZ}} +(x_p-x_q)\sum_{c=1}^N y_c \left\langle U_{ij}U_{qc}U^\dagger_{cp}U^\dagger_{kl}\right\rangle_{\text{IZ}}
\end{aligned}
\end{equation}
The unitarity condition $U^\dagger U=I$ implies
\begin{equation}
    UYU^\dagger U=UY,
    \qquad
    \sum_{a,c=1}^N y_c U_{ic}U^\dagger_{ca}U_{aj}=y_jU_{ij}
    \label{dd3}
\end{equation}
Multiplying the second equality by $U^\dagger_{ji}$ and integrating with the IZ weight, we obtain
\begin{equation}
    \sum_{a,c=1}^N y_c
    \left\langle U_{ic}U^\dagger_{ca}U_{aj}U^\dagger_{ji}\right\rangle_{\text{IZ}} =y_j \left\langle U_{ij}U^\dagger_{ji}\right\rangle_{\text{IZ}}
\end{equation}
Let us separate the term with $a=i$ from the remaining terms:
\begin{equation}
\begin{aligned}
\sum_{c=1}^N y_c
\left\langle U_{ic}U^\dagger_{ci}U_{ij}U^\dagger_{ji}\right\rangle_{\text{IZ}} +\sum_{a\ne i}\sum_{c=1}^N y_c
\left\langle U_{ic}U^\dagger_{ca}U_{aj}U^\dagger_{ji}\right\rangle_{\text{IZ}} =y_j\left\langle U_{ij}U^\dagger_{ji}\right\rangle_{\text{IZ}}
\end{aligned}
\label{dod5}
\end{equation}
The first term can be expressed as a derivative with respect to $x_i$. Indeed, differentiating the exponential weight gives
\begin{equation}
    \frac{\partial}{\partial x_i}e^{\Tr(XUYU^\dagger)}
    =\left(\sum_{c=1}^N y_c U_{ic}U^\dagger_{ci}\right)
    e^{\Tr(XUYU^\dagger)}
\end{equation}
Consequently,
\begin{equation}
    \sum_{c=1}^N y_c
    \left\langle U_{ic}U^\dagger_{ci}U_{ij}U^\dagger_{ji}\right\rangle_{\text{IZ}}
    =\frac{\partial}{\partial x_i}
    \left\langle U_{ij}U^\dagger_{ji}\right\rangle_{\text{IZ}}
    \label{koko1}
\end{equation}
For the remaining terms, we use \eqref{811} with the simultaneous substitution
\begin{equation}
    (i,j,k,l,p,q)\mapsto(a,j,j,i,a,i).
\end{equation}
For $a\ne i$, this gives
\begin{equation}
\begin{aligned}
0=\left\langle U_{ij}U^\dagger_{ji}\right\rangle_{\text{IZ}}
-\left\langle U_{aj}U^\dagger_{ja}\right\rangle_{\text{IZ}} +(x_a-x_i)\sum_{c=1}^N y_c \left\langle U_{aj}U_{ic}U^\dagger_{ca}U^\dagger_{ji}\right\rangle_{\text{IZ}}
\end{aligned}
\end{equation}
We may therefore replace the weighted four-point correlator by
\begin{equation}
    \sum_{c=1}^N y_c
    \left\langle U_{aj}U_{ic}U^\dagger_{ca}U^\dagger_{ji}\right\rangle_{\text{IZ}} =\frac{\left\langle U_{ij}U^\dagger_{ji}\right\rangle_{\text{IZ}}
    -\left\langle U_{aj}U^\dagger_{ja}\right\rangle_{\text{IZ}}}{x_i-x_a}
    \label{koko2}
\end{equation}
Substituting \eqref{koko1} and
\eqref{koko2} into \eqref{dod5}, we obtain
\begin{equation}
\boxed{
\begin{aligned}
\frac{\partial}{\partial x_i}\left\langle U_{ij}U^\dagger_{ji}\right\rangle_{\text{IZ}} - y_j\left\langle U_{ij}U^\dagger_{ji}\right\rangle_{\text{IZ}}
+\sum_{a\ne i}\frac{\left\langle U_{ij}U^\dagger_{ji}\right\rangle_{\text{IZ}}
-\left\langle U_{aj}U^\dagger_{ja}\right\rangle_{\text{IZ}}}{x_i-x_a} = 0 
\end{aligned}}
\label{dod3}
\end{equation}
The weighted four-point correlators have thus been eliminated entirely. For a fixed $j$, the resulting equations couple only the two-point correlators $\langle U_{ij}U^\dagger_{ji}\rangle_{\text{IZ}}$, with
$i=1,\ldots,N$. The absence of a derivative of the partition functionin \eqref{dod3} is a consequence of using unnormalized correlators.

\subsection{Four-point correlators}

The same procedure can be applied to the Ward identity \eqref{9111}, which relates four-point and six-point correlators. We consider the correlator
\begin{equation}
    \left\langle U_{i_1j_1}U_{i_2j_2} U^\dagger_{k_1l_1}U^\dagger_{k_2l_2}\right\rangle_{\text{IZ}}
\end{equation}
and apply \eqref{dd3} to the first matrix element $U_{i_1j_1}$. Multiplying the resulting identity by the remaining
three matrix elements and integrating, we find
\begin{equation}
\begin{aligned}
\sum_{a,c=1}^N y_c\left\langle
U_{i_1c}U^\dagger_{ca}U_{aj_1}U_{i_2j_2}
U^\dagger_{k_1l_1}U^\dagger_{k_2l_2}\right\rangle_{\text{IZ}} =y_{j_1}\left\langle U_{i_1j_1}U_{i_2j_2}
U^\dagger_{k_1l_1}U^\dagger_{k_2l_2}\right\rangle_{\text{IZ}}
\end{aligned}
\label{dod4}
\end{equation}
As before, the term with $a=i_1$ is given by the derivative of the original correlator:
\begin{equation}
\begin{aligned}
&\sum_{c=1}^N y_c\left\langle U_{i_1c}U^\dagger_{ci_1}
U_{i_1j_1}U_{i_2j_2}U^\dagger_{k_1l_1}U^\dagger_{k_2l_2}\right\rangle_{\text{IZ}} =\frac{\partial}{\partial x_{i_1}}\left\langle U_{i_1j_1}U_{i_2j_2}U^\dagger_{k_1l_1}U^\dagger_{k_2l_2}\right\rangle_{\text{IZ}}
\end{aligned}
\end{equation}
To eliminate the terms with $a\ne i_1$, we use \eqref{9111} with
$p=a$, $q=i_1$, and replace the first row index of the insertion
by $a$, leaving all the other indices unchanged. Rearranging that
identity gives
\begin{equation}
\begin{aligned}
&\sum_{c=1}^N y_c\left\langle U_{aj_1}U_{i_2j_2}
U^\dagger_{k_1l_1}U^\dagger_{k_2l_2}U_{i_1c}U^\dagger_{ca}\right\rangle_{\text{IZ}} =\frac{1}{x_{i_1}-x_a}\Big[\left\langle U_{i_1j_1}U_{i_2j_2}
U^\dagger_{k_1l_1}U^\dagger_{k_2l_2}\right\rangle_{\text{IZ}}+\delta_{i_2a}\left\langle U_{aj_1}U_{i_1j_2}
U^\dagger_{k_1l_1}U^\dagger_{k_2l_2}\right\rangle_{\text{IZ}}-\\ &\qquad-\delta_{l_1i_1}\left\langle U_{aj_1}U_{i_2j_2}
U^\dagger_{k_1a}U^\dagger_{k_2l_2}\right\rangle_{\text{IZ}}-\delta_{l_2i_1}\left\langle U_{aj_1}U_{i_2j_2}
U^\dagger_{k_1l_1}U^\dagger_{k_2a}\right\rangle_{\text{IZ}}\Big]
\end{aligned}
\end{equation}
Substituting these expressions into \eqref{dod4} yields the closed four-point equation
\begin{equation}
\boxed{\begin{aligned}
&\frac{\partial}{\partial x_{i_1}}\left\langle U_{i_1j_1}U_{i_2j_2}
U^\dagger_{k_1l_1}U^\dagger_{k_2l_2}\right\rangle_{\text{IZ}} - y_{j_1}\left\langle U_{i_1j_1}U_{i_2j_2}
U^\dagger_{k_1l_1}U^\dagger_{k_2l_2}\right\rangle_{\text{IZ}} \\ &+\sum_{a\ne i_1}\frac{1}{x_{i_1}-x_a}\Big[\left\langle U_{i_1j_1}U_{i_2j_2} U^\dagger_{k_1l_1}U^\dagger_{k_2l_2}\right\rangle_{\text{IZ}} +\delta_{i_2a}\left\langle U_{aj_1}U_{i_1j_2}
U^\dagger_{k_1l_1}U^\dagger_{k_2l_2}\right\rangle_{\text{IZ}}\\
&\qquad-\delta_{l_1i_1}\left\langle U_{aj_1}U_{i_2j_2}
U^\dagger_{k_1a}U^\dagger_{k_2l_2}\right\rangle_{\text{IZ}} -\delta_{l_2i_1}\left\langle U_{aj_1}U_{i_2j_2}
U^\dagger_{k_1l_1}U^\dagger_{k_2a}\right\rangle_{\text{IZ}}\Big] = 0 
\end{aligned}}
\label{dod6}
\end{equation}
The Kronecker deltas specify which contributions survive for a given choice of external indices. They do not introduce correlators of a higher order. To see the structure of the resulting equations more explicitly, let us consider several choices of indices.\\
\newline
For the correlator $\langle |U_{ij}|^2|U_{kl}|^2\rangle_{\text{IZ}}$
with $i\ne k$, the two conjugate factors are $U^\dagger_{ji}$ and $U^\dagger_{lk}$. The three deltas in \eqref{dod6} then reduce to $\delta_{ka}$, $1$, and $0$, respectively. We obtain
\begin{equation}
\boxed{\begin{aligned}
&\frac{\partial}{\partial x_i}\left\langle |U_{ij}|^2|U_{kl}|^2\right\rangle_{\text{IZ}} - y_j\left\langle |U_{ij}|^2|U_{kl}|^2\right\rangle_{\text{IZ}}+\\& + \sum_{a\ne i}\frac{\left\langle |U_{ij}|^2|U_{kl}|^2\right\rangle_{\text{IZ}}
-\left\langle |U_{aj}|^2|U_{kl}|^2\right\rangle_{\text{IZ}}}{x_i-x_a} +\frac{\left\langle U_{kj}U_{il}U^\dagger_{ji}U^\dagger_{lk}\right\rangle_{\text{IZ}}}{x_i-x_k}
= 0 
\end{aligned}}
\end{equation}
These equations illustrate the closure at the four-point level: the weighted six-point terms have been replaced by derivatives and linear combinations of four-point correlators, including those with exchanged or coinciding indices.

\subsection{Generalization to arbitrary order}

The reduction does not depend on the number of matrix elements in the insertion. To see this, consider
\begin{equation}
    \mathcal O=\prod_{\alpha=2}^n U_{i_\alpha j_\alpha}
    \prod_{\beta=1}^n U^\dagger_{k_\beta l_\beta},
\end{equation}
so that $\langle U_{i_1j_1}\mathcal O\rangle_{\text{IZ}}$ is a $2n$-point correlator. Multiplying \eqref{dd3} by $\mathcal O$ and integrating gives
\begin{equation}
    \sum_{a,c=1}^N y_c\left\langle U_{i_1c}U^\dagger_{ca}
    U_{aj_1}\mathcal O\right\rangle_{\text{IZ}}
    =y_{j_1}\left\langle U_{i_1j_1}\mathcal O\right\rangle_{\text{IZ}}
    \label{dd4}
\end{equation}
The term with $a=i_1$ again gives the derivative with respect to $x_{i_1}$. For each $a\ne i_1$, apply the general Ward identity \eqref{finalid} to the insertion $U_{aj_1}\mathcal O$, with $p=a$ and $q=i_1$. The variation of $U_{aj_1}$ produces $U_{i_1j_1}$, while the variations of the remaining factors in $\mathcal O$ are given by the component variation rules derived in the previous section. Denoting this variation by $\delta^{(a i_1)}$, we obtain
\begin{equation}
\begin{aligned}
(x_{i_1}-x_a)\sum_{c=1}^N y_c
\left\langle U_{aj_1}\mathcal O U_{i_1c}U^\dagger_{ca}\right\rangle_{\text{IZ}} =\left\langle U_{i_1j_1}\mathcal O\right\rangle_{\text{IZ}}
+\left\langle U_{aj_1}\delta^{(a i_1)}\mathcal O\right\rangle_{\text{IZ}}
\end{aligned}
\end{equation}
Substituting into \eqref{dd4} gives
\begin{equation}
\begin{aligned}
&\frac{\partial}{\partial x_{i_1}}\left\langle U_{i_1j_1}\mathcal O\right\rangle_{\text{IZ}} - y_{j_1}\left\langle U_{i_1j_1}\mathcal O\right\rangle_{\text{IZ}} +\sum_{a\ne i_1}\frac{\left\langle U_{i_1j_1}\mathcal O\right\rangle_{\text{IZ}}
+\left\langle U_{aj_1}\delta^{(a i_1)}\mathcal O\right\rangle_{\text{IZ}}}{x_{i_1}-x_a} = 0 
\end{aligned}
\label{dd7}
\end{equation}
Since the variation of a matrix element replaces one of its indices without changing the number of factors, all terms in \eqref{dd7} contain exactly $2n$ unitary matrix elements. Writing the variations explicitly, and using the Kronecker deltas to restrict the summations, we arrive at
\begin{equation}
\boxed{\begin{aligned}
&\frac{\partial}{\partial x_{i_1}}\left\langle
\prod_{\alpha=1}^n U_{i_\alpha j_\alpha}
\prod_{\beta=1}^n U^\dagger_{k_\beta l_\beta}\right\rangle_{\text{IZ}} - y_{j_1}\left\langle\prod_{\alpha=1}^n U_{i_\alpha j_\alpha} \prod_{\beta=1}^n U^\dagger_{k_\beta l_\beta}\right\rangle_{\text{IZ}} +\sum_{a\ne i_1}\frac{1}{x_{i_1}-x_a}\Bigg[
\left\langle \prod_{\alpha=1}^n U_{i_\alpha j_\alpha}
\prod_{\beta=1}^n U^\dagger_{k_\beta l_\beta}\right\rangle_{\text{IZ}}\\
&\quad+\sum_{\substack{2\le\alpha\le n\\i_\alpha=a}}
\left\langle U_{aj_1}U_{i_1j_\alpha}
\prod_{\substack{2\le\gamma\le n\\\gamma\ne\alpha}} U_{i_\gamma j_\gamma}
\prod_{\beta=1}^n U^\dagger_{k_\beta l_\beta}\right\rangle_{\text{IZ}} -\sum_{\substack{1\le\beta\le n\\l_\beta=i_1}}
\left\langle U_{aj_1}\prod_{\alpha=2}^n U_{i_\alpha j_\alpha}
U^\dagger_{k_\beta a}
\prod_{\substack{1\le\gamma\le n\\\gamma\ne\beta}} U^\dagger_{k_\gamma l_\gamma}\right\rangle_{\text{IZ}}\Bigg] = 0 
\end{aligned}}
\label{dod7}
\end{equation}
Here the second term inside the brackets accounts for the variation of all remaining $U$ factors whose row index is $a$, while the last term accounts for the variation of all $U^\dagger$ factors whose second index is $i_1$. In particular, the restricted sums retain the correct multiplicities when some indices coincide. Th first factor $U_{i_1j_1}$ was chosen only for convenience; the same procedure can be applied to any of the $n$ factors of $U$. \\
\newline
As an example at the next order, let $i_1,i_2,i_3$ be pairwise distinct. Applying \eqref{dod7} to the six-point correlator $\langle |U_{i_1j_1}|^2|U_{i_2j_2}|^2|U_{i_3j_3}|^2\rangle_{\text{IZ}}$
gives
\begin{equation}
\begin{aligned}
&\frac{\partial}{\partial x_{i_1}}\left\langle
|U_{i_1j_1}|^2|U_{i_2j_2}|^2|U_{i_3j_3}|^2\right\rangle_{\text{IZ}} - y_{j_1}\left\langle |U_{i_1j_1}|^2|U_{i_2j_2}|^2|U_{i_3j_3}|^2\right\rangle_{\text{IZ}} + \\& \sum_{a\ne i_1}\frac{1}{x_{i_1}-x_a}\Big[
\left\langle |U_{i_1j_1}|^2|U_{i_2j_2}|^2|U_{i_3j_3}|^2\right\rangle_{\text{IZ}} -\left\langle |U_{aj_1}|^2|U_{i_2j_2}|^2|U_{i_3j_3}|^2\right\rangle_{\text{IZ}}\Big] + \\&\frac{\left\langle U_{i_2j_1}U_{i_1j_2}U^\dagger_{j_1i_1}U^\dagger_{j_2i_2}
|U_{i_3j_3}|^2\right\rangle_{\text{IZ}}}{x_{i_1}-x_{i_2}} +\frac{\left\langle U_{i_3j_1}U_{i_1j_3}U^\dagger_{j_1i_1}U^\dagger_{j_3i_3}
|U_{i_2j_2}|^2\right\rangle_{\text{IZ}}}{x_{i_1}-x_{i_3}} = 0 
\end{aligned}
\label{sixpointvia}
\end{equation}
The two exchange terms arise from the variations of the second and third $U$ factors, respectively. No eight-point correlators appear. \\
\newline
We have thus obtained differential equations that are closed at every correlator order. The essential step is to use unitarity to combine the weighted higher-order terms, and then to express their diagonal and
off-diagonal contributions through eigenvalue derivatives and the Ward identities, respectively. Closure here refers to the order of the correlators appearing in the equations; it does not imply that the
resulting differential system has been solved. Determining the correlators explicitly requires solving these equations together with appropriate additional conditions. The same contractions may also be represented diagrammatically. In the following section, however, we use tensor diagrams for a different purpose: to organize mixed derivatives of the IZ integral with respect to the external matrices.

\section{Analytical and numerical consistency checks}
So far we derived a hierarchy of Ward identities
for the IZ model and showed how it can be reduced to a system of differential equations at fixed correlator order. These identities can be tested in two ways: by increasing the order of the correlators at fixed matrix size, or by increasing the matrix size at fixed correlator order. We first perform analytical checks for $N=2$, where the relevant correlators can be evaluated explicitly. We then consider numerical checks based on Monte Carlo integration over the unitary group for higher values of $N$.

\subsection{Analytical consistency checks for $N=2$}

For $N=2$, we perform the consistency checks using the known expressions for the IZ correlators from \cite{MS1}. Throughout this subsection, we use the notation
\begin{equation}
    X_{12}=x_1-x_2, \qquad Y_{12}=y_1-y_2
\end{equation}
For simplicity, we suppress the subscript $\text{IZ}$ in the correlators. All correlators are understood to be unnormalized.

\subsubsection{Two-point correlators}
Let us first consider the closed differential identity for the two-point correlator,
\begin{equation}
    \frac{\partial}{\partial x_i}
    \left\langle U_{ij}U^\dagger_{ji}\right\rangle
    + \sum_{a\neq i} \frac{\left\langle U_{ij}U^\dagger_{ji}\right\rangle-\left\langle U_{aj}U^\dagger_{ja}\right\rangle}{x_i-x_a}-y_j\left\langle U_{ij}U^\dagger_{ji}\right\rangle
    =0
\end{equation}
For $N=2$, taking $i=j=1$, the identity becomes
\begin{equation}
    \left(\frac{\partial}{\partial x_1}-y_1\right)
    \left\langle U_{11}U^\dagger_{11}\right\rangle+\frac{1}{X_{12}} \left[\left\langle U_{11}U^\dagger_{11}\right\rangle -\left\langle U_{21}U^\dagger_{12}\right\rangle
    \right]=0
    \label{ds1}
\end{equation}
The explicit expressions for the two-point correlators appearing in this identity are
\begin{equation}
    \begin{aligned}
        \left\langle U_{11}U^\dagger_{11}\right\rangle=\left\langle U_{22}U^\dagger_{22}\right\rangle=\frac{e^{x_1y_1+x_2y_2}\left(X_{12}Y_{12}+e^{-X_{12}Y_{12}}-1\right)}{X_{12}^2Y_{12}^2}
    \end{aligned}
    \label{rojo1}
\end{equation}
and
\begin{equation}
\begin{aligned}
\left\langle U_{12}U^\dagger_{21}\right\rangle= \left\langle U_{21}U^\dagger_{12}\right\rangle = \frac{ e^{x_2y_1+x_1y_2}\left(-X_{12}Y_{12}+e^{X_{12}Y_{12}}-1 \right) }{X_{12}^2Y_{12}^2}
    \end{aligned}
    \label{rojo2}
\end{equation}
We evaluate the two contributions to
\eqref{ds1} separately. Differentiating \eqref{rojo1} with respect to $x_1$ and using
\begin{equation}
    \frac{\partial X_{12}}{\partial x_1}=1,
    \qquad \frac{\partial Y_{12}}{\partial x_1}=0,
\end{equation}
we obtain
\begin{equation}
\begin{aligned}
\left(\frac{\partial}{\partial x_1}-y_1\right) \left\langle U_{11}U^\dagger_{11}\right\rangle= -\frac{e^{x_2y_1+x_1y_2}}{X_{12}^3Y_{12}^2} \left[ X_{12}Y_{12}\left(e^{X_{12}Y_{12}}+1\right) -2e^{X_{12}Y_{12}}+2 \right]
    \end{aligned}
    \label{ds3}
\end{equation}
On the other hand, substituting \eqref{rojo1} and \eqref{rojo2} into the remaining term gives
\begin{equation}
\begin{aligned}
\frac{1}{X_{12}} \left[\left\langle U_{11}U^\dagger_{11}\right\rangle-\left\langle U_{21}U^\dagger_{12}\right\rangle\right] = \frac{e^{x_2y_1+x_1y_2}}{X_{12}^3Y_{12}^2} \left[ X_{12}Y_{12}\left(e^{X_{12}Y_{12}}+1\right) -2e^{X_{12}Y_{12}}+2\right]
    \end{aligned}
    \label{ds2}
\end{equation}
The two contributions
\eqref{ds3} and
\eqref{ds2} cancel exactly, thus verifying
the closed two-point identity \eqref{ds1}. The remaining choices of $i$ and $j$ follow by exchanging the corresponding eigenvalues and matrix indices.

\subsubsection{Four-point correlators}
We now consider the closed differential identity for four-point correlators. For distinct row indices $i\neq k$, the identity reads
\begin{equation}
\begin{aligned}
\left(\frac{\partial}{\partial x_i}-y_j\right) \left\langle U_{ij}U_{kl}U^\dagger_{ji}U^\dagger_{lk} \right\rangle + \sum_{a\neq i} \frac{ \left\langle U_{ij}U_{kl}U^\dagger_{ji}U^\dagger_{lk} \right\rangle-\left\langle U_{aj}U_{kl}U^\dagger_{ja}U^\dagger_{lk} \right\rangle}{x_i-x_a}+ \frac{\left\langle U_{kj}U_{il}U^\dagger_{ji}U^\dagger_{lk}\right\rangle }{x_i-x_k}=0
    \end{aligned}
\end{equation}
Taking $N=2$ and choosing $i=j=1, \qquad k=l=2,$ we obtain
\begin{equation}
\begin{aligned}
\left(\frac{\partial}{\partial x_1}-y_1\right) \left\langle U_{11}U_{22}U^\dagger_{11}U^\dagger_{22} \right\rangle + \frac{1}{X_{12}} \Big[ \left\langle U_{11}U_{22}U^\dagger_{11}U^\dagger_{22} \right\rangle -\left\langle U_{21}U_{22}U^\dagger_{12}U^\dagger_{22} \right\rangle + \left\langle U_{21}U_{12}U^\dagger_{11}U^\dagger_{22} \right\rangle \Big]=0
    \end{aligned}
    \label{dod1}
\end{equation}
To verify this identity, we use the known four-point correlator
\begin{equation}
\begin{aligned}
\left\langle U_{11}U_{12}U^\dagger_{11}U^\dagger_{21} \right\rangle = \frac{e^{x_2y_1+x_1y_2}}{X_{12}^3Y_{12}^3} \left[ X_{12}Y_{12}\left(e^{X_{12}Y_{12}}+1\right)-2e^{X_{12}Y_{12}}+2 \right]
    \end{aligned}
    \label{rojo3}
\end{equation}
\begin{equation}
\begin{aligned}
\left\langle U_{11}U_{22}U^\dagger_{11}U^\dagger_{22} \right\rangle = \frac{e^{x_2y_1+x_1y_2}}{X_{12}^3Y_{12}^3} \left[\left( X_{12}^2Y_{12}^2-2X_{12}Y_{12}+2 \right)e^{X_{12}Y_{12}}-2 \right]
\end{aligned}
\label{rojo4}
\end{equation}
Here we have the following relations
\begin{equation}
    \left\langle U_{21}U_{22}U^\dagger_{12}U^\dagger_{22} \right\rangle = \left\langle U_{11}U_{12}U^\dagger_{11}U^\dagger_{21} \right\rangle
    \label{koko4}
\end{equation}
\begin{equation}
\left\langle U_{21}U_{12}U^\dagger_{11}U^\dagger_{22} \right\rangle = -\left\langle U_{11}U_{12}U^\dagger_{11}U^\dagger_{21} \right\rangle
\label{kkoko4}
\end{equation}
Now using \eqref{koko4} and
\eqref{kkoko4}, we can simplify the
consistency condition to
\begin{equation}
\begin{aligned}
\left(\frac{\partial}{\partial x_1}-y_1\right) \left\langle U_{11}U_{22}U^\dagger_{11}U^\dagger_{22} \right\rangle + \frac{1}{X_{12}} \Big[ \left\langle U_{11}U_{22}U^\dagger_{11}U^\dagger_{22} \right\rangle - 2\left\langle U_{11}U_{12}U^\dagger_{11}U^\dagger_{21} \right\rangle \Big]=0
    \end{aligned}
\end{equation}
As in the two-point case, we evaluate the two contributions separately. Differentiating \eqref{rojo4} with respect to $x_1$, we obtain
\begin{equation}
\begin{aligned}
\left(\frac{\partial}{\partial x_1}-y_1\right) \left\langle U_{11}U_{22}U^\dagger_{11}U^\dagger_{22} \right\rangle = -\frac{e^{x_2y_1+x_1y_2}}{X_{12}^4Y_{12}^3} \left[ \left( X_{12}^2Y_{12}^2-4X_{12}Y_{12}+6 \right)e^{X_{12}Y_{12}} -2X_{12}Y_{12}-6 \right]
    \end{aligned}
    \label{rojo5}
\end{equation}
Substituting \eqref{rojo3} and \eqref{rojo4} into the remaining term yields
\begin{equation}
\begin{aligned}
& \frac{1}{X_{12}} \Big[ \left\langle U_{11}U_{22}U^\dagger_{11}U^\dagger_{22} \right\rangle - 2\left\langle U_{11}U_{12}U^\dagger_{11}U^\dagger_{21} \right\rangle \Big] =\\&=  \frac{e^{x_2y_1+x_1y_2}}{X_{12}^4Y_{12}^3} \left[ \left( X_{12}^2Y_{12}^2-4X_{12}Y_{12}+6 \right)e^{X_{12}Y_{12}} -2X_{12}Y_{12}-6 \right]
    \end{aligned}
    \label{rojo6}
\end{equation}
Combining \eqref{rojo5} and
\eqref{rojo6}, we see that the two
contributions cancel exactly, verifying the closed four-point identity \eqref{dod1}. It is worth noting that the additional exchange term in the four-point identity is essential for this cancellation. Unlike the original Ward identity relating four-point and six-point correlators, its reduced closed form can be verified entirely in terms of four-point correlators and their derivatives.\\
\newline
We have thus verified the consistency of selected closed
differential identities for two-point and four-point correlators at $N=2$. For larger values of $N$, the analytical expressions for individual correlators become considerably more involved. It is therefore useful to complement these analytical checks with numerical integration over the unitary group, which we consider in the following subsection.

\subsubsection{Six-point correlators}

Let us now extend the analytical consistency check to the
six-point correlators. Although the identity
\eqref{sixpointvia} was presented for pairwise distinct row
indices, the same expression follows from \eqref{dod7} provided
that $i_1\neq i_2$ and $i_1\neq i_3$, while $i_2$ and $i_3$
may coincide. For $N=2$, we therefore choose
\begin{equation}
    i_1=j_1=1, \qquad
    i_2=j_2=i_3=j_3=2.
\end{equation}
With this choice, the two exchange terms in \eqref{sixpointvia} become identical, and we obtain
\begin{equation}
\begin{aligned}
\left(\frac{\partial}{\partial x_1}-y_1\right) \left\langle |U_{11}|^2|U_{22}|^4\right\rangle +\frac{1}{X_{12}}\Big[\left\langle |U_{11}|^2|U_{22}|^4\right\rangle -\left\langle |U_{21}|^2|U_{22}|^4\right\rangle +2\left\langle U_{21}U_{12}U^\dagger_{11}U^\dagger_{22} |U_{22}|^2 \right\rangle \Big]=0
\end{aligned}
\label{fatal1}
\end{equation}
As in the four-point case, the unitarity relations for a
$2\times 2$ unitary matrix allow us to express the correlators
appearing in \eqref{fatal1} in terms of only two six-point
correlators. Namely, we have
\begin{equation}
    \left\langle |U_{11}|^2|U_{22}|^4\right\rangle = \left\langle |U_{11}|^6\right\rangle
    \label{fatal2}
\end{equation}
\begin{equation}
    \left\langle |U_{21}|^2|U_{22}|^4\right\rangle = \left\langle |U_{11}|^4|U_{12}|^2\right\rangle
    \label{fatal3}
\end{equation}
and
\begin{equation}
    \left\langle U_{21}U_{12}U^\dagger_{11}U^\dagger_{22} |U_{22}|^2 \right\rangle =-\left\langle |U_{11}|^4|U_{12}|^2\right\rangle
    \label{fatal4}
\end{equation}
The last relation follows from the orthogonality of the rows
of $U$, as in the four-point example considered above. Using \eqref{fatal2}-\eqref{fatal4}, we can simplify the consistency condition \eqref{fatal1} to
\begin{equation}
\begin{aligned}
&\left(\frac{\partial}{\partial x_1}-y_1\right)
\left\langle |U_{11}|^6\right\rangle
+\frac{1}{X_{12}}\Big[
\left\langle |U_{11}|^6\right\rangle
-3\left\langle |U_{11}|^4|U_{12}|^2\right\rangle
\Big]=0.
\end{aligned}
\label{fatal5}
\end{equation}
The explicit expressions for the two six-point correlators
required to verify this identity are
\begin{equation}
\begin{aligned}
\left\langle |U_{11}|^6\right\rangle = \frac{e^{x_2y_1+x_1y_2}}{X_{12}^4Y_{12}^4} \Big[\left( X_{12}^3Y_{12}^3 -3X_{12}^2Y_{12}^2 +6X_{12}Y_{12}-6 \right) e^{X_{12}Y_{12}}+6 \Big]
\end{aligned}
\label{fatal6}
\end{equation}
and
\begin{equation}
\begin{aligned}
\left\langle |U_{11}|^4|U_{12}|^2\right\rangle = \frac{e^{x_2y_1+x_1y_2}}{X_{12}^4Y_{12}^4} \Big[\left(
X_{12}^2Y_{12}^2-4X_{12}Y_{12}+6 \right)e^{X_{12}Y_{12}} -2X_{12}Y_{12}-6 \Big]
\end{aligned}
\label{fatal7}
\end{equation}
We now evaluate the two contributions to \eqref{fatal5}
separately. Differentiating \eqref{fatal6} with respect
to $x_1$, we obtain
\begin{equation}
\begin{aligned}
\left(\frac{\partial}{\partial x_1}-y_1\right) \left\langle |U_{11}|^6\right\rangle =-\frac{e^{x_2y_1+x_1y_2}}{X_{12}^5Y_{12}^4} \Big[ \left( X_{12}^3Y_{12}^3 -6X_{12}^2Y_{12}^2 +18X_{12}Y_{12}-24 \right)e^{X_{12}Y_{12}} +6X_{12}Y_{12}+24\Big]
\end{aligned}
\label{fatal8}
\end{equation}
On the other hand, substituting \eqref{fatal6} and
\eqref{fatal7} into the remaining term yields
\begin{equation}
\begin{aligned}
&\frac{1}{X_{12}}\Big[\left\langle |U_{11}|^6\right\rangle-3\left\langle |U_{11}|^4|U_{12}|^2\right\rangle \Big]=\\& =\frac{e^{x_2y_1+x_1y_2}}{X_{12}^5Y_{12}^4}\Big[\left(X_{12}^3Y_{12}^3-6X_{12}^2Y_{12}^2+18X_{12}Y_{12}-24\right)e^{X_{12}Y_{12}}+6X_{12}Y_{12}+24 \Big]
\end{aligned}
\label{fatal9}
\end{equation}
Combining \eqref{fatal8} and \eqref{fatal9}, we see that
the two contributions cancel exactly, verifying the closed
six-point identity \eqref{fatal1}. In particular, both exchange
terms are essential for this cancellation. As in the previous
examples, the consistency of the reduced closed identity is verified entirely in terms of correlators of the same order and their derivatives, without involving any eight-point correlators.\\
\newline
Now comparing the three examples considered above, we observe a
simple pattern in the closed differential identities for $N=2$. Using the unitarity relations to express the correlators in terms
of $U_{11}$ and $U_{12}$, the identities for two-point, four-point and six-point correlators can be written, respectively, as
\begin{equation}
\begin{aligned}
&\left(\frac{\partial}{\partial x_1}-y_1\right)
\left\langle |U_{11}|^2\right\rangle
+\frac{1}{X_{12}}\left[ \left\langle |U_{11}|^2\right\rangle
-\left\langle |U_{12}|^2\right\rangle
\right]=0,
\end{aligned}
\label{fatal10}
\end{equation}
\begin{equation}
\begin{aligned}
&\left(\frac{\partial}{\partial x_1}-y_1\right)
\left\langle |U_{11}|^4\right\rangle
+\frac{1}{X_{12}}\left[ \left\langle |U_{11}|^4\right\rangle
-2\left\langle |U_{11}|^2|U_{12}|^2\right\rangle
\right]=0,
\end{aligned}
\label{fatal11}
\end{equation}
and
\begin{equation}
\begin{aligned}
&\left(\frac{\partial}{\partial x_1}-y_1\right)
\left\langle |U_{11}|^6\right\rangle
+\frac{1}{X_{12}}\left[ \left\langle |U_{11}|^6\right\rangle
-3\left\langle |U_{11}|^4|U_{12}|^2\right\rangle
\right]=0
\end{aligned}
\label{fatal12}
\end{equation}
The appearance of the coefficients $1,2,3$ in the above examples is not just a particular feature of the $N=2$ case, but follows directly from the general closed identity \eqref{dod7}. Indeed, let us consider the particular family of $2n$-point correlators obtained by choosing
\begin{equation}
    i_1=\cdots=i_n=l_1=\cdots=l_n=i, \qquad  j_1=\cdots=j_n=k_1=\cdots=k_n=j
\end{equation}
Since the summation in \eqref{dod7} runs over $a\neq i$,
all the contributions arising from the variations of the
remaining $U$ factors vanish. On the other hand, the
variations of the $n$ Hermitian conjugate factors give
$n$ identical contributions. Thus, for arbitrary $N$, we obtain
\begin{equation}
\boxed{
\begin{aligned}
\left(\frac{\partial}{\partial x_i}-y_j\right) \left\langle |U_{ij}|^{2n}\right\rangle +\sum_{a\neq i}\frac{1}{x_i-x_a} \Big[ \left\langle |U_{ij}|^{2n}\right\rangle -n\left\langle |U_{ij}|^{2n-2}|U_{aj}|^2 \right\rangle \Big]=0
\end{aligned}
}
\label{fatal13}
\end{equation}
In particular, for $N=2$ and $i=j=1$, using the
unitarity relation $|U_{21}|^2=|U_{12}|^2$, the
identity reduces to
\begin{equation}
\boxed{
\begin{aligned}
\left(\frac{\partial}{\partial x_1}-y_1\right) \left\langle |U_{11}|^{2n}\right\rangle +\frac{1}{X_{12}}\Big[ \left\langle |U_{11}|^{2n}\right\rangle -n\left\langle |U_{11}|^{2n -2}|U_{12}|^2 \right\rangle \Big]=0
\end{aligned}}
\label{fatal14}
\end{equation}
The three identities verified above are recovered by
taking $n=1,2$ and $3$, respectively.

\subsection{Monte Carlo consistency checks}
To complement the analytical checks presented above, we now
investigate the consistency of the closed Ward identities
for larger matrix sizes using the Monte Carlo method. In particular, we consider the closed identities for two-point, four-point and six-point correlators for $N=3,4,5$. In each case, we evaluate the entire left-hand side of the corresponding identity and investigate its convergence to zero as the number of Monte Carlo samples increases. For a given insertion $F(U,U^\dagger)$, the IZ correlator is defined as
\begin{equation}
    \left\langle F(U,U^\dagger)\right\rangle_{\text{IZ}} = \int dU\,F(U,U^\dagger) e^{\text{tr}(XUYU^\dagger)}
    \label{monte1}
\end{equation}
Generating $M$ independent Haar-distributed unitary matrices
$U^{(m)}$ by the QR decomposition of complex Gaussian random
matrices, with the appropriate phase correction, we approximate the correlator by
\begin{equation}
    \left\langle F(U,U^\dagger)\right\rangle_{\text{IZ}}
    \simeq \frac{1}{M}\sum_{m=1}^{M} F(U^{(m)},U^{(m)\dagger}) e^{\text{tr}(XU^{(m)}YU^{(m)\dagger})}
    \label{monte2}
\end{equation}
Since we work with unnormalized correlators, no division by
the IZ partition function is required here. The derivatives appearing in the closed identities can be evaluated directly by differentiating under the integral. For an insertion $F(U,U^\dagger)$ independent of the external eigenvalues, we have
\begin{equation}
\begin{aligned}
    \frac{\partial}{\partial x_i}
    \left\langle F(U,U^\dagger)\right\rangle_{\text{IZ}} = \int dU\,F(U,U^\dagger) (UYU^\dagger)_{ii} e^{\text{tr}(XUYU^\dagger)} = \int dU\,F(U,U^\dagger) \left(\sum_{b=1}^{N}y_b|U_{ib}|^2\right) e^{\text{tr}(XUYU^\dagger)}
\end{aligned}
\label{monte3}
\end{equation}
This allows us to evaluate the derivatives without introducing
a finite-difference approximation. For each matrix size, we choose the following external eigenvalues:
\begin{equation}
\begin{array}{c|l|l}
N & x & y \\ \hline
3 & (1,0,-1) & (0.8,0.1,-0.9) \\
4 & (1,0.35,-0.35,-1) & (0.8,0.25,-0.2,-0.85) \\
5 & (1,0.5,0,-0.5,-1) & (0.8,0.45,0.1,-0.45,-0.9)
\end{array}
\label{monte4}
\end{equation}
The eigenvalues are chosen to be distinct and of moderate
magnitude in order to avoid singular denominators in the
closed identities and large fluctuations in the IZ weight. 

\begin{figure}[H]
    \centering
    \includegraphics[width=\textwidth]{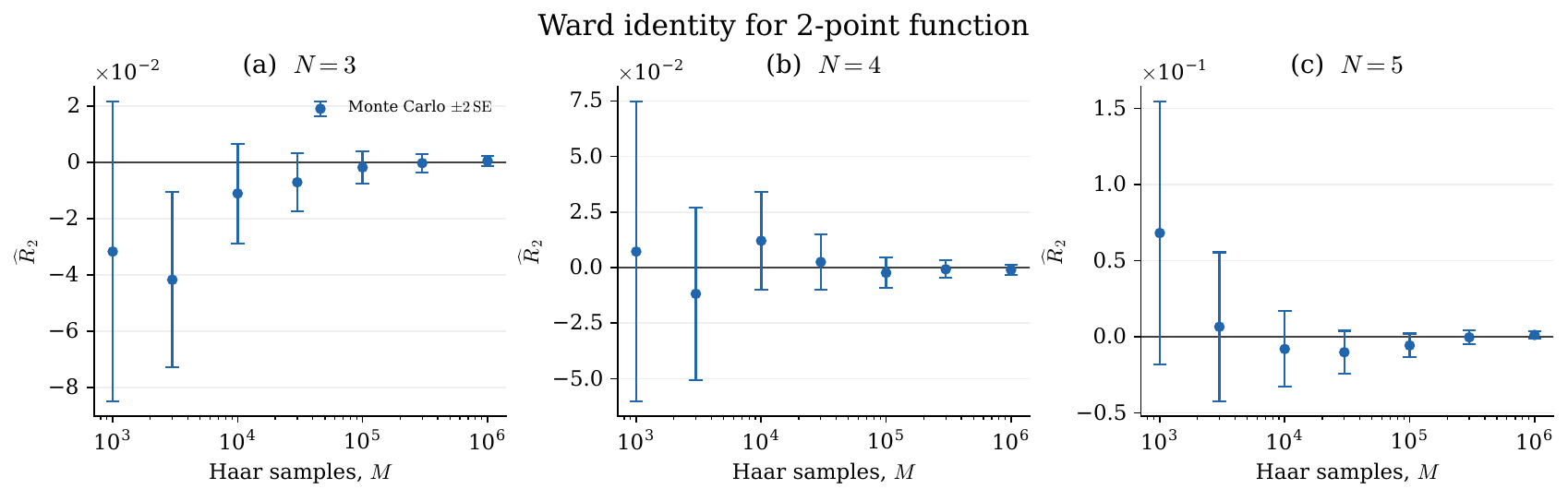}
    \caption{Monte Carlo consistency check of the closed
    two-point identity \eqref{monte5} for $N=3,4,5$.}
    \label{monteR2}
\end{figure}

\paragraph{Two-point correlators.}
Taking $i=j=1$ in the closed two-point identity, we define the residual
\begin{equation}
\begin{aligned}
R_2= \left(\frac{\partial}{\partial x_1}-y_1\right)
\left\langle |U_{11}|^2\right\rangle +\sum_{a\neq 1}\frac{1}{X_{1a}} \Big[\left\langle |U_{11}|^2\right\rangle -\left\langle |U_{a1}|^2\right\rangle \Big]
\end{aligned}
\label{monte5}
\end{equation}
The closed identity requires $R_2=0$. The Monte Carlo estimates
of $R_2$ for $N=3,4,5$ are presented in Fig.\ref{monteR2}.  The horizontal axis denotes the number of independent Haar samples $M$. The error bars represent twice the estimated standard error, and the horizontal line corresponds to the exact result $R_2=0$.

\begin{figure}[H]
    \centering
    \includegraphics[width=\textwidth]{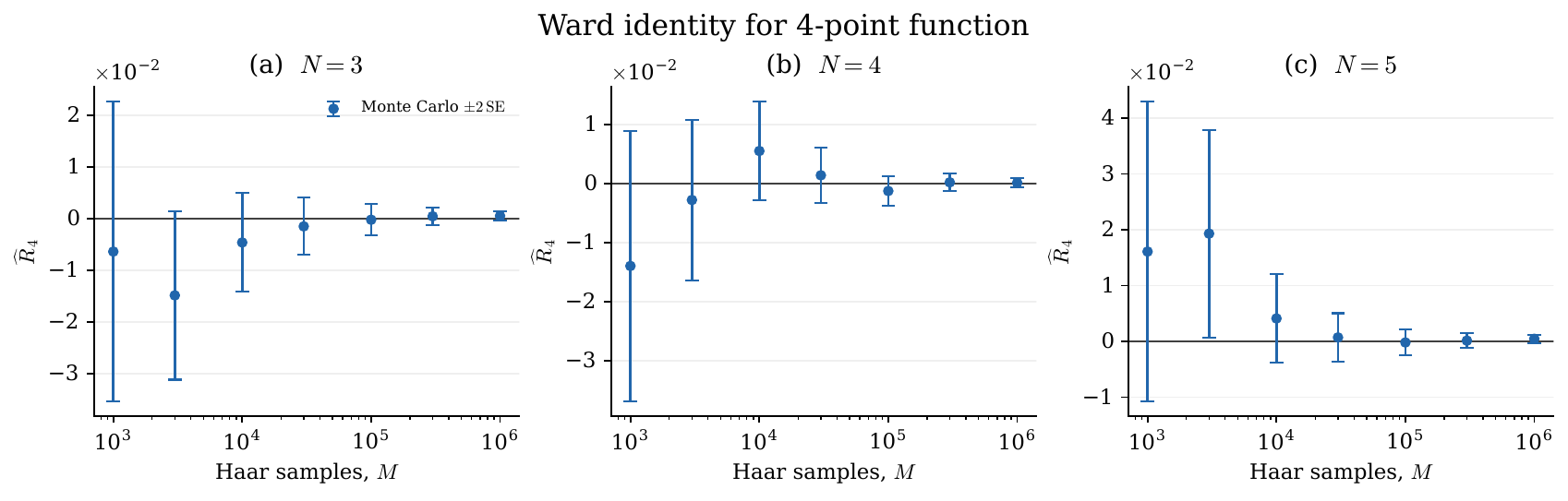}
    \caption{Monte Carlo consistency check of the closed
    four-point identity \eqref{monte6} for $N=3,4,5$.}
    \label{monteR4}
\end{figure}

\paragraph{Four-point correlators.}
For the four-point identity, we consider the correlator
$\langle |U_{11}|^2|U_{22}|^2\rangle$. The corresponding residual is
\begin{equation}
\begin{aligned}
R_4= \left(\frac{\partial}{\partial x_1}-y_1\right)
\left\langle |U_{11}|^2|U_{22}|^2\right\rangle +\sum_{a\neq 1}\frac{1}{X_{1a}} \Big[\left\langle |U_{11}|^2|U_{22}|^2\right\rangle - \left\langle |U_{a1}|^2|U_{22}|^2\right\rangle \Big] +\frac{1}{X_{12}}
\left\langle U_{21}U_{12}U^\dagger_{11}U^\dagger_{22} \right\rangle
\end{aligned}
\label{monte6}
\end{equation}
Unlike the two-point identity, this expression contains an
additional exchange term. The numerical results for $R_4$
are presented in Fig.\ref{monteR4}.

\begin{figure}[H]
    \centering
    \includegraphics[width=\textwidth]{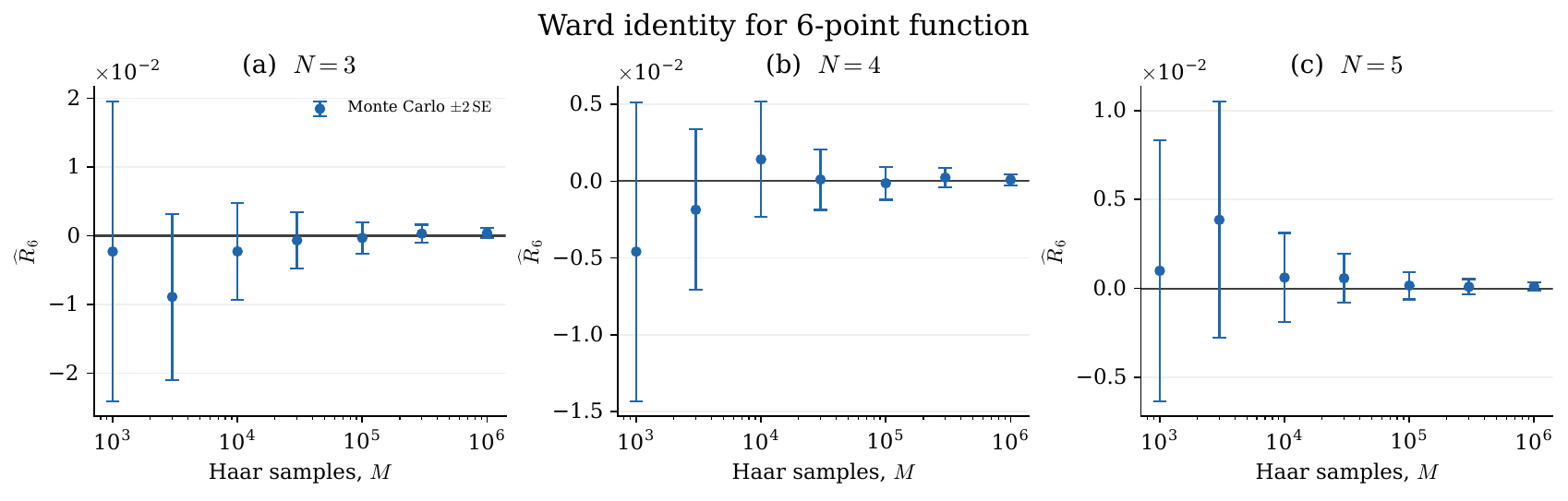}
    \caption{Monte Carlo consistency check of the closed
    six-point identity \eqref{monte7} for $N=3,4,5$.}
    \label{monteR6}
\end{figure}

\paragraph{Six-point correlators.}
Finally, we consider the six-point correlator
$\langle |U_{11}|^2|U_{22}|^2|U_{33}|^2\rangle$.
Since $N\geq 3$, we can now choose three distinct row
indices, unlike in the analytical example for $N=2$.
The corresponding residual is
\begin{equation}
\begin{aligned}
&R_6=
\left(\frac{\partial}{\partial x_1}-y_1\right)
\left\langle |U_{11}|^2|U_{22}|^2|U_{33}|^2
\right\rangle +\sum_{a\neq 1}\frac{1}{X_{1a}}
\Big[ \left\langle |U_{11}|^2|U_{22}|^2|U_{33}|^2\right\rangle
\\& - \left\langle |U_{a1}|^2|U_{22}|^2|U_{33}|^2\right\rangle
\Big] +\frac{1}{X_{12}} \left\langle U_{21}U_{12}U^\dagger_{11}U^\dagger_{22}
|U_{33}|^2 \right\rangle +\frac{1}{X_{13}} \left\langle U_{31}U_{13}U^\dagger_{11}U^\dagger_{33} |U_{22}|^2 \right\rangle
\end{aligned}
\label{monte7}
\end{equation}
This example provides a consistency check of the closed
identity in the presence of two distinct exchange terms.
The numerical results are presented in
Fig.\ref{monteR6}.

\paragraph{Numerical results:}

For each matrix size, the calculations are performed for
\begin{equation}
    M=10^3,\;3\times10^3,\;10^4,\;3\times10^4,\;
    10^5,\;3\times10^5,\;10^6
    \label{monte8}
\end{equation}
The same Haar-distributed matrices are used to evaluate all
the contributions to a given residual, so that the statistical
uncertainty takes into account the correlations between the
individual terms. The samples are accumulated as $M$ increases.\\
\newline
For real external eigenvalues, the IZ weight is invariant under
complex conjugation of $U$. Together with the corresponding
invariance of the Haar measure, this ensures that the correlators
appearing in the above identities are real. We therefore present
only the real parts of the estimated residuals. The final Monte Carlo estimates obtained for $M=10^6$ are summarized in Table \ref{montemonte}, where $\widehat R$
denotes the estimated residual and $\text{SE}$ is its
estimated standard error.

\begin{table}[htbp]
\centering
\begin{tabular}{ccccc}
\hline
$N$ & Residual & $\widehat R$ & $\text{SE}$ &
$\widehat R/\text{SE}$ \\
\hline
3 & $R_2$ & $+5.530\times10^{-4}$ & $8.932\times10^{-4}$ & $+0.619$ \\
3 & $R_4$ & $+5.754\times10^{-4}$ & $4.801\times10^{-4}$ & $+1.199$ \\
3 & $R_6$ & $+3.843\times10^{-4}$ & $3.545\times10^{-4}$ & $+1.084$ \\
\hline
4 & $R_2$ & $-1.048\times10^{-3}$ & $1.075\times10^{-3}$ & $-0.974$ \\
4 & $R_4$ & $+1.509\times10^{-4}$ & $4.010\times10^{-4}$ & $+0.376$ \\
4 & $R_6$ & $+8.785\times10^{-5}$ & $1.706\times10^{-4}$ & $+0.515$ \\
\hline
5 & $R_2$ & $+1.246\times10^{-3}$ & $1.236\times10^{-3}$ & $+1.008$ \\
5 & $R_4$ & $+4.666\times10^{-4}$ & $3.666\times10^{-4}$ & $+1.273$ \\
5 & $R_6$ & $+1.155\times10^{-4}$ & $1.153\times10^{-4}$ & $+1.001$ \\
\hline
\end{tabular}
\caption{Monte Carlo estimates for $N=3,4,5$}
\label{montemonte}
\end{table}
As can be seen from Figs. \ref{monteR2}--\ref{monteR6},
the estimated residuals fluctuate around zero, while their
statistical uncertainties decrease with increasing $M$. This is consistent with the expected $M^{-1/2}$ scaling of the Monte Carlo standard error. In particular, at $M=10^6$, all nine residuals are consistent with zero within two standard errors, with the largest deviation being approximately $1.27$ standard errors. These numerical results complement the analytical checks
performed in the previous subsection and provide further
support for the consistency of the closed differential identities at different matrix sizes and correlator orders.

\section{A Gaussian relation between BGW and IZ correlators}

So far, we have studied the structure of IZ correlators and the
relations between them. We now turn to a different question:
how are the correlators of the IZ and BGW models related? As we have mentioned before that the main difference between the two integrals is that the BGW interaction is linear in the external source, whereas the IZ interaction is bilinear in the unitary matrix elements. We show that averaging the BGW correlators over a suitable complex Gaussian distribution of the source reproduces the corresponding IZ correlators. To see how this relation arises, we first compare the expansions of the two pair correlators in terms of Haar correlators and then extend the argument to arbitrary order.

\paragraph{Expansion in Haar correlators:}
Let us begin with the unnormalized pair correlators in the IZ
and BGW models, respectively,
\begin{equation}
 \left\langle U_{ij}U^\dagger_{k\ell}\right\rangle_{\text{IZ}} = \int dU\,U_{ij}U^\dagger_{k\ell}\, e^{\text{tr}(XUYU^\dagger)}
\label{rotte1}
\end{equation}

\begin{equation}
 \left\langle U_{ij}U^\dagger_{k\ell}\right\rangle_{\text{BGW}} =\int dU\,U_{ij}U^\dagger_{k\ell} \ e^{\text{tr}(J^\dagger U+JU^\dagger)}
\label{rotte2}
\end{equation}
For diagonal external matrices $X$ and $Y$, expanding the IZ
exponential gives
\begin{equation}
\begin{aligned}
 e^{\text{tr}(XUYU^\dagger)}
 ={}&1+\sum_{a,b}x_a y_b\,U_{ab}U^\dagger_{ba} +\frac12\sum_{a_1,b_1,a_2,b_2} x_{a_1}y_{b_1}x_{a_2}y_{b_2}\, U_{a_1b_1}U^\dagger_{b_1a_1} U_{a_2b_2}U^\dagger_{b_2a_2} +\cdots
\end{aligned}
\label{rotte3}
\end{equation}
Multiplying by $U_{ij}U^\dagger_{k\ell}$ and integrating over
the unitary group, we obtain
\begin{equation}
\begin{aligned}
 \left\langle U_{ij}U^\dagger_{k\ell}\right\rangle_{\text{IZ}}
 =& \left\langle U_{ij}U^\dagger_{k\ell}\right\rangle_{\text{Haar}} +\sum_{a,b}x_a y_b \left\langle U_{ij}U^\dagger_{k\ell}U_{ab}U^\dagger_{ba} \right\rangle_{\text{Haar}}\\ &+\frac12\sum_{a_1,b_1,a_2,b_2}
 x_{a_1}y_{b_1}x_{a_2}y_{b_2} \times
 \left\langle U_{ij}U^\dagger_{k\ell}
 U_{a_1b_1}U^\dagger_{b_1a_1} U_{a_2b_2}U^\dagger_{b_2a_2}  \right\rangle_{\text{Haar}} +\cdots 
\end{aligned}
\label{rotte4}
\end{equation}
The first three terms thus involve Haar two-point, four-point
and six-point correlators. We now seek a similar expansion for the BGW pair correlator. Expanding its exponential in powers of the source gives
\begin{equation}
\begin{aligned}
 e^{\text{tr}(J^\dagger U+JU^\dagger)} =&1+\text{tr}(J^\dagger U) +\text{tr}(JU^\dagger) +\frac12 \left[\text{tr}(J^\dagger U) +\text{tr}(JU^\dagger)\right]^2 +\cdots 
\end{aligned}
\label{rotte5}
\end{equation}
After multiplication by $U_{ij}U^\dagger_{k\ell}$, only terms
containing equal numbers of $U$ and $U^\dagger$ survive Haar
integration. Indeed, the Haar measure is invariant under
$U\mapsto e^{i\phi}U$, while a product containing unequal
numbers of $U$ and $U^\dagger$ acquires a nontrivial phase.
At quadratic order in the source, the only surviving term is
the product of the two linear terms. In components,
\begin{equation}
 \text{tr}(J^\dagger U)\text{tr}(JU^\dagger)=\sum_{a,b,c,d}J^\dagger_{ba}J_{cd}\,U_{ab}U^\dagger_{dc}
\label{rotte6}
\end{equation}
Keeping the terms involving Haar correlators up to six-point
order, we obtain
\begin{equation}
\begin{aligned}
 \left\langle U_{ij}U^\dagger_{k\ell}\right\rangle_{\text{BGW}}
 = & \left\langle U_{ij}U^\dagger_{k\ell}\right\rangle_{\text{Haar}} +\sum_{a,b,c,d}J^\dagger_{ba}J_{cd} \left\langle
 U_{ij}U^\dagger_{k\ell}U_{ab}U^\dagger_{dc} \right\rangle_{\text{Haar}}\\&+\frac{1}{2!\,2!} \sum_{\substack{a_1,b_1,a_2,b_2\\c_1,d_1,c_2,d_2}} J^\dagger_{b_1a_1}J_{c_1d_1} J^\dagger_{b_2a_2}J_{c_2d_2} \times
 \left\langle U_{ij}U^\dagger_{k\ell} U_{a_1b_1}U^\dagger_{d_1c_1} U_{a_2b_2}U^\dagger_{d_2c_2}
 \right\rangle_{\text{Haar}} +\cdots 
\end{aligned}
\label{rotte7}
\end{equation}
The coefficient $1/(2!\,2!)$ arises from the quadratic term
in each of the two exponentials $e^{\text{tr}(J^\dagger U)}$
and $e^{\text{tr}(JU^\dagger)}$. Comparing \eqref{rotte4} and \eqref{rotte7}, we see that both expansions involve Haar correlators of the same orders, but with different source-dependent coefficients. We now choose a Gaussian measure for $J$ such that its contractions reproduce the factors $x_a y_b$ appearing in the IZ expansion.

\paragraph{Gaussian integration over the BGW source:}
We first recall the elementary Gaussian average for a complex
variable $z$ with variance $A>0$,
\begin{equation}
 \left\langle F(z,z^\dagger)\right\rangle_{\text G} = \frac{\displaystyle\int d^2z\,e^{-|z|^2/A}F(z,z^\dagger)}
      {\displaystyle\int d^2z\,e^{-|z|^2/A}}
      \label{rotte8}
\end{equation}
The two elementary integrals
\begin{equation}
 \int d^2z\,e^{-|z|^2/A}=\pi A, \qquad \int d^2z\,|z|^2e^{-|z|^2/A}=\pi A^2
\label{rotte9}
\end{equation}
give the contraction
\begin{equation}
 \left\langle z^\dagger z\right\rangle_{\text G}=A
\label{rotte10}
\end{equation}
For the matrix source $J$, we choose the Gaussian weight
\begin{equation}
 e^{-\text{tr}(X^{-1}JY^{-1}J^\dagger)}
\label{rotte11}
\end{equation}
where we assume real eigenvalues satisfying $x_a y_b>0$ for
all $a,b$, so that the Gaussian integral converges. The notation
$dJ^\dagger dJ$ denotes integration over the real and imaginary
parts of all entries of $J$. Since $X$ and $Y$ are diagonal,
\begin{equation}
 \text{tr}(X^{-1}JY^{-1}J^\dagger)
 = \sum_{a,b}\frac{J_{ab}J^\dagger_{ba}}{x_a y_b},
\label{rotte12}
\end{equation}
and hence the Gaussian weight factorizes over the individual
matrix entries:
\begin{equation}
 e^{-\text{tr}(X^{-1}JY^{-1}J^\dagger)} = \prod_{a,b}
 e^{-J_{ab}J^\dagger_{ba}/(x_a y_b)}
\label{rotte13}
\end{equation}
We denote the normalization of this Gaussian measure by
\begin{equation}
 Z_{\text G} = \int dJ^\dagger dJ\,
 e^{-\text{tr}(X^{-1}JY^{-1}J^\dagger)}
\label{rotte14}
\end{equation}
Each entry of $J$ is thus an independent complex Gaussian
variable with variance $x_a y_b$. Using \eqref{rotte10}, we find
\begin{equation}
\begin{aligned}
 \left\langle J^\dagger_{ba}J_{ab}\right\rangle_{\text G}
 &=
 \frac{\displaystyle
 \int dJ^\dagger dJ\,
 e^{-\text{tr}(X^{-1}JY^{-1}J^\dagger)}
 J^\dagger_{ba}J_{ab}}
 {\displaystyle
 \int dJ^\dagger dJ\,
 e^{-\text{tr}(X^{-1}JY^{-1}J^\dagger)}} =
 \frac{\displaystyle
 \int dJ^\dagger dJ\,
 \prod_{c,d}e^{-J_{cd}J^\dagger_{dc}/(x_c y_d)}
 J^\dagger_{ba}J_{ab}}
 {\displaystyle
 \int dJ^\dagger dJ\,
 \prod_{c,d}e^{-J_{cd}J^\dagger_{dc}/(x_c y_d)}}
 =x_a y_b 
\end{aligned}
\label{rotte15}
\end{equation}
Since different entries are independent and have zero mean,
the contraction of two arbitrary source entries is
\begin{equation}
 \left\langle J^\dagger_{ba}J_{cd}\right\rangle_{\text G}
 = x_a y_b\,\delta_{ac}\delta_{bd}.
\label{rotte16}
\end{equation}
For a product containing two entries of $J^\dagger$ and two
entries of $J$, Wick's theorem gives two possible pairings:
\begin{equation}
\begin{aligned}
 &\left\langle
 J^\dagger_{b_1a_1}J_{c_1d_1} J^\dagger_{b_2a_2}J_{c_2d_2}  \right\rangle_{\text G} = x_{a_1}y_{b_1}x_{a_2}y_{b_2} \left( \delta_{a_1c_1}\delta_{b_1d_1} \delta_{a_2c_2}\delta_{b_2d_2} + \delta_{a_1c_2}\delta_{b_1d_2} \delta_{a_2c_1}\delta_{b_2d_1}
 \right)
\end{aligned}
\label{rotte17}
\end{equation}
More generally, for $n$ entries of each type, Wick's theorem
gives
\begin{equation}
 \left\langle
 \prod_{r=1}^{n}J^\dagger_{b_ra_r} \prod_{s=1}^{n}J_{c_sd_s} \right\rangle_{\text G} = \sum_{\sigma\in S_n} \prod_{r=1}^{n}
 \left[ x_{a_r}y_{b_r} \ \delta_{a_r c_{\sigma(r)}}
 \delta_{b_r d_{\sigma(r)}} \right]
\label{rotte18}
\end{equation}
Each permutation specifies a pairing between the $n$ entries
of $J^\dagger$ and the $n$ entries of $J$. Moments with unequal
numbers of the two types of entries vanish.

\paragraph{Matching the two expansions:}
We now apply these Gaussian contractions to the BGW expansion
\eqref{rotte7} and compare the result with the IZ expansion
\eqref{rotte4}. The zeroth-order term is independent of $J$
and therefore remains unchanged under the normalized Gaussian
average:
\begin{equation}
\begin{aligned}
 &\frac{1}{Z_{\text G}}
 \int dJ^\dagger dJ\,
 e^{-\text{tr}(X^{-1}JY^{-1}J^\dagger)}
 \left\langle U_{ij}U^\dagger_{k\ell}\right\rangle_{\text{Haar}} =  \left\langle U_{ij}U^\dagger_{k\ell}\right\rangle_{\text{Haar}} = \frac1N\delta_{i\ell}\delta_{jk}
\end{aligned}
\label{rotte19}
\end{equation}
This is precisely the first term of \eqref{rotte4}. At the
next order, the Gaussian contraction of one $J^\dagger$ and
one $J$ identifies the indices $c=a$ and $d=b$, giving
\begin{equation}
\begin{aligned}
 &\frac{1}{Z_{\text G}}
 \int dJ^\dagger dJ\,
 e^{-\text{tr}(X^{-1}JY^{-1}J^\dagger)}
 \sum_{a,b,c,d}J^\dagger_{ba}J_{cd}
 \left\langle
 U_{ij}U^\dagger_{k\ell}U_{ab}U^\dagger_{dc}
 \right\rangle_{\text{Haar}}\\
 &\quad=
 \sum_{a,b,c,d}x_a y_b\,\delta_{ac}\delta_{bd}
 \left\langle
 U_{ij}U^\dagger_{k\ell}U_{ab}U^\dagger_{dc}
 \right\rangle_{\text{Haar}} =
 \sum_{a,b}x_a y_b
 \left\langle
 U_{ij}U^\dagger_{k\ell}U_{ab}U^\dagger_{ba}
 \right\rangle_{\text{Haar}}
\end{aligned}
\label{rotte20}
\end{equation}
The resulting expression agrees with the term linear in
$x_a y_b$ in \eqref{rotte4}. At the next order, the two
Gaussian pairings give
\begin{equation}
\begin{aligned}
 &\frac{1}{Z_{\text G}}
 \int dJ^\dagger dJ \ 
 e^{-\text{tr}(X^{-1}JY^{-1}J^\dagger)}
 \frac{1}{2!\,2!}
 \sum_{\substack{a_1,b_1,a_2,b_2\\c_1,d_1,c_2,d_2}}
 J^\dagger_{b_1a_1}J_{c_1d_1}
 J^\dagger_{b_2a_2}J_{c_2d_2}
 \left\langle
 U_{ij}U^\dagger_{k\ell}
 U_{a_1b_1}U^\dagger_{d_1c_1}
 U_{a_2b_2}U^\dagger_{d_2c_2}
 \right\rangle_{\text{Haar}}\\
 &= \frac{1}{2!\,2!}
 \sum_{\substack{a_1,b_1,a_2,b_2\\c_1,d_1,c_2,d_2}}
 x_{a_1}y_{b_1}x_{a_2}y_{b_2} \left( \delta_{a_1c_1}\delta_{b_1d_1} \delta_{a_2c_2}\delta_{b_2d_2} + \delta_{a_1c_2}\delta_{b_1d_2} \delta_{a_2c_1}\delta_{b_2d_1} \right) \left\langle U_{ij}U^\dagger_{k\ell} U_{a_1b_1}U^\dagger_{d_1c_1} U_{a_2b_2}U^\dagger_{d_2c_2}
 \right\rangle_{\text{Haar}}\\
 &= \frac12\sum_{a_1,b_1,a_2,b_2}
 x_{a_1}y_{b_1}x_{a_2}y_{b_2} \left\langle U_{ij}U^\dagger_{k\ell}
 U_{a_1b_1}U^\dagger_{b_1a_1} U_{a_2b_2}U^\dagger_{b_2a_2}
 \right\rangle_{\text{Haar}}
\end{aligned}
\label{rotte21}
\end{equation}
After summation over the contracted indices, the two pairings
give identical contributions, since the entries of $U$ and
$U^\dagger$ are ordinary scalar functions. The factor of $2$
from these pairings converts the coefficient $1/(2!\,2!)$
into $1/2!$, reproducing the corresponding term in the IZ
expansion.\\
\newline
The same argument applies at every order. A term containing
$n$ factors of $J^\dagger$ and $n$ factors of $J$ enters the
BGW expansion with coefficient $1/(n!)^2$. The $n!$ Gaussian
pairings give identical contributions after relabeling the
summation indices, and hence the resulting coefficient is
$1/n!$, as required in the IZ expansion. We therefore recover
the entire IZ pair correlator through the normalized Gaussian
average of the BGW pair correlator:
\begin{equation}
 \frac{1}{Z_{\text G}}
 \int dJ\,dJ^\dagger\, e^{-\text{tr}(X^{-1}JY^{-1}J^\dagger)} \left\langle U_{ij}U^\dagger_{k\ell}\right\rangle_{\text{BGW}} = \left\langle U_{ij}U^\dagger_{k\ell}\right\rangle_{\text{IZ}}
\label{rotte22}
\end{equation}
The argument does not depend on the particular unitary-matrix
insertion chosen at the beginning of the section. Since Gaussian
integration acts only on the external source $J$, the same
calculation applies to any product containing $n$ entries of
$U$ and $n$ entries of $U^\dagger$. Thus, for arbitrary correlator order,
\begin{equation}
\boxed{
\begin{aligned}
 &\frac{1}{Z_{\text G}} \int dJ\,dJ^\dagger \ e^{-\text{tr}(X^{-1}JY^{-1}J^\dagger)} \left\langle U_{i_1j_1}U^\dagger_{k_1\ell_1}
 \cdots U_{i_nj_n}U^\dagger_{k_n\ell_n}
 \right\rangle_{\text{BGW}}\\ &\qquad= \left\langle U_{i_1j_1}U^\dagger_{k_1\ell_1} \cdots  U_{i_nj_n}U^\dagger_{k_n\ell_n}
 \right\rangle_{\text{IZ}}
\end{aligned}}
\label{rotte23}
\end{equation}
Equation \eqref{rotte23} establishes a relation between the
unnormalized correlators of the two models. In particular, a
representation of a BGW correlator as a function of its external
source provides, after Gaussian integration, a representation
of the corresponding IZ correlator. This motivates the study
of the character expansion of BGW correlators in the next
section. The Gaussian integral representation itself holds
in the convergence domain specified above; extending it beyond
that domain requires a separate analytic continuation argument.

\section{Character expansion of higher-order BGW correlators}

The Gaussian relation established in the previous section
motivates the study of explicit representations of correlators
in the BGW model. Unlike in the IZ model, the linear dependence
of the BGW interaction on the external sources allows us to
generate individual correlators directly by differentiating
the partition function. In this section, we use the character
expansion of the BGW partition function to obtain expressions
for correlators of arbitrary order in terms of derivatives of
Schur polynomials. Recall that the BGW partition function is given by
\begin{equation}
    Z_{\text{BGW}}[J,J^\dagger] = \int_{U(N)}
    e^{\tr(J^\dagger U+JU^\dagger)}dU
    \label{BGWBGW}
\end{equation}
Writing the source terms in components,
\begin{equation}
    \tr(J^\dagger U) = \sum_{a,b}J^\dagger_{ab}U_{ba},
    \qquad \tr(JU^\dagger) = \sum_{a,b}J_{ab}U^\dagger_{ba},
\end{equation}
we see that differentiation with respect to $J^\dagger$
inserts a matrix element of $U$, while differentiation with
respect to $J$ inserts a matrix element of $U^\dagger$.
Treating the two sources as independent variables during
differentiation, we obtain
\begin{equation}
\begin{aligned}
\left\langle
        \prod_{\alpha=1}^{r}U_{i_\alpha k_\alpha}
        \prod_{\beta=1}^{s}U^\dagger_{l_\beta j_\beta}
    \right\rangle_{\text{BGW}}= \prod_{\alpha=1}^{r}
    \frac{\partial}{\partial J^\dagger_{k_\alpha i_\alpha}}
    \prod_{\beta=1}^{s} \frac{\partial}{\partial J_{j_\beta l_\beta}} Z_{\text{BGW}}[J,J^\dagger]
\end{aligned}
\end{equation}
Thus, the problem of obtaining explicit expressions for
BGW correlators reduces to differentiating the character
expansion of the partition function. Before proceeding to the character expansion, let us note that the unitarity of $U$ implies
\begin{equation}
    \sum_a
    \left\langle U_{ia}U^\dagger_{aj} \right\rangle_{\text{BGW}} = \delta_{ij}Z_{\text{BGW}}
\end{equation}
In terms of derivatives with respect to the external sources,
this gives
\begin{equation}
    \left( \sum_a \frac{\partial^2}
        {\partial J^\dagger_{ai}\partial J_{ja}} -\delta_{ij} \right)Z_{\text{BGW}}=0
\end{equation}
At vanishing sources, the BGW correlators reduce to the
corresponding Haar correlators. In particular,
\begin{equation}
    \left. \left\langle U_{ij}U^\dagger_{kl} \right\rangle_{\text{BGW}} \right|_{J=J^\dagger=0} = \frac{1}{N}\delta_{il}\delta_{jk}
\end{equation}
To obtain the character expansion of the BGW partition
function, we use the Cauchy identity in the form
\begin{equation}
    e^{\tr\mathcal{M}} = \sum_{\Delta} S_\Delta\{\delta_{k,1}\} S_\Delta\{\tr\mathcal{M}^k\}
\end{equation}
Applying this identity to the two exponentials in \eqref{BGWBGW}, we obtain
\begin{equation}
\begin{aligned}
    Z_{\text{BGW}}[J,J^\dagger] =\sum_{\Delta,\square}
    S_\Delta\{\delta_{k,1}\} S_\square\{\delta_{k,1}\} \ 
    \int_{U(N)} S_\Delta\!\left\{\tr(J^\dagger U)^k\right\} S_\square\!\left\{\tr(JU^\dagger)^k\right\} dU
\end{aligned}
\end{equation}
Using the orthogonality relation for unitary characters,
\begin{equation}
\begin{aligned}
    &\int_{U(N)} S_\Delta\!\left\{\tr(J^\dagger U)^k\right\} S_\square\!\left\{\tr(JU^\dagger)^k\right\} dU = \frac{\delta_{\Delta\square}}{S_\Delta[N]} S_\Delta\!\left\{\tr(J^\dagger J)^k\right\}
\end{aligned}
\end{equation}
we arrive at the character expansion
\begin{equation}
    Z_{\text{BGW}}[J,J^\dagger] = \sum_{\Delta:\,\ell(\Delta)\leq N}
    \frac{S_\Delta\{\delta_{k,1}\}^2}{S_\Delta[N]}
    S_\Delta\!\left\{\tr(JJ^\dagger)^k\right\}
\end{equation}
Here $S_\Delta[N]$ denotes the specialization of the
Schur polynomial at $p_k=N$, and we have used the fact
that $J^\dagger J$ and $JJ^\dagger$ have the same eigenvalues. The character expansion therefore depends on the external
sources through the composite matrix
\begin{equation}
    T:=JJ^\dagger, \qquad T_{mn}=\sum_a J_{ma}J^\dagger_{an}.
\end{equation}
For convenience, we write
\begin{equation}
    Z_{\text{BGW}}[J,J^\dagger]=Z(T),
    \qquad Z(T)= \sum_{\Delta:\,\ell(\Delta)\leq N}  c_\Delta S_\Delta\{\tr T^k\}
\end{equation}
where
\begin{equation}
    c_\Delta := \frac{S_\Delta\{\delta_{k,1}\}^2}{S_\Delta[N]}
\end{equation}
We first demonstrate the calculation for the pair
correlator. The derivatives of the composite matrix
with respect to the external sources are
\begin{equation}
\begin{aligned}
    \frac{\partial T_{mn}}{\partial J_{jl}} = \delta_{mj}J^\dagger_{ln}, \qquad
    \frac{\partial T_{mn}}{\partial J^\dagger_{ki}} =
    J_{mk}\delta_{ni}, \qquad\frac{\partial^2 T_{mn}}
    {\partial J^\dagger_{ki}\partial J_{jl}}= \delta_{mj}\delta_{lk}\delta_{ni}
\end{aligned}
\label{BGWCOMPO}
\end{equation}
All higher derivatives of $T$ vanish, as do the second
derivatives involving only $J$ or only $J^\dagger$. Applying the chain rule, we first obtain
\begin{equation}
    \frac{\partial Z}{\partial J_{jl}} = \sum_n J^\dagger_{ln}
    \frac{\partial Z}{\partial T_{jn}}
\end{equation}
Differentiating this expression with respect to
$J^\dagger_{ki}$ gives
\begin{equation}
    \frac{\partial^2 Z}
    {\partial J^\dagger_{ki}\partial J_{jl}} = \delta_{lk}\frac{\partial Z}{\partial T_{ji}} + \sum_{m,n}J_{mk}J^\dagger_{ln} \frac{\partial^2Z} {\partial T_{mi}\partial T_{jn}}
\end{equation}
Substituting the character expansion of $Z(T)$, we
obtain the following expression for the BGW pair
correlator:
\begin{equation}
\boxed{
\begin{aligned}
    &\left\langle U_{ik}U^\dagger_{lj}
    \right\rangle_{\text{BGW}} =
    \sum_{\Delta:\,\ell(\Delta)\leq N}
    \frac{S_\Delta\{\delta_{k,1}\}^2}{S_\Delta[N]} \Bigg[ \delta_{lk} \frac{\partial}{\partial T_{ji}} S_\Delta\{\tr T^k\} + \sum_{m,n}J_{mk}J^\dagger_{ln}  \frac{\partial^2} {\partial T_{mi}\partial T_{jn}}  S_\Delta\{\tr T^k\}
    \Bigg]_{T=JJ^\dagger}
\end{aligned}}
\label{BGWPAIRr}
\end{equation}
The same procedure can be extended to correlators of
arbitrary order. According to \eqref{BGWCOMPO}, a derivative with
respect to an external source can either act individually
on the composite matrix $T$, or be paired with a derivative
with respect to the other source. Since all derivatives
of $T$ beyond second order vanish, no groups of three or
more source derivatives can act on the same factor of $T$. The combinatorial structure of this calculation is therefore
the same as that of the partial matchings introduced in
Section 2. Let $\mathscr{P}_{r,s}$ denote the set of partial
matchings between the $r$ derivatives with respect to $J^\dagger$ and the $s$ derivatives with respect to $J$. For a matching $P\in\mathscr{P}_{r,s}$, we denote the sets of matched indices by
\begin{equation}
    A(P)=\{\alpha:(\alpha,\beta)\in P\},  \qquad B(P)=\{\beta:(\alpha,\beta)\in P\}
\end{equation}
Each matched pair $(\alpha,\beta)$ contributes the factor
\begin{equation}
    \delta_{l_\beta k_\alpha} \frac{\partial}{\partial T_{j_\beta i_\alpha}},
\end{equation}
while the unmatched derivatives with respect to
$J^\dagger$ and $J$ contribute, respectively,
\begin{equation}
    \sum_m J_{mk_\alpha}
    \frac{\partial}{\partial T_{mi_\alpha}}, \qquad \sum_n J^\dagger_{l_\beta n} \frac{\partial}{\partial T_{j_\beta n}}
\end{equation}
Summing over all possible partial matchings, we obtain
the character expansion of the general $(r+s)$-point
BGW correlator:
\begin{equation}
\boxed{
\begin{aligned}
&\left\langle \prod_{\alpha=1}^{r}U_{i_\alpha k_\alpha} \prod_{\beta=1}^{s}U^\dagger_{l_\beta j_\beta}  \right\rangle_{\text{BGW}} = \sum_{\Delta:\,\ell(\Delta)\leq N} \frac{S_\Delta\{\delta_{k,1}\}^2}{S_\Delta[N]} \sum_{P\in\mathscr{P}_{r,s}} \Bigg[ \prod_{(\alpha,\beta)\in P} \left( \delta_{l_\beta k_\alpha} \frac{\partial} {\partial T_{j_\beta i_\alpha}} \right)
\\ &\qquad \times
\prod_{\alpha\notin A(P)} \left( \sum_m J_{mk_\alpha}  \frac{\partial} {\partial T_{mi_\alpha}} \right) \times \prod_{\beta\notin B(P)}\left( \sum_n J^\dagger_{l_\beta n} \frac{\partial} {\partial T_{j_\beta n}} \right) S_\Delta\{\tr T^k\} \Bigg]_{T=JJ^\dagger}
\end{aligned}}
\label{BGWCHARGEN}
\end{equation}
Here all derivatives with respect to $T$ act only on the
Schur polynomial, treating the coefficients involving
$J$ and $J^\dagger$ as independent of $T$. The substitution
$T=JJ^\dagger$ is performed after differentiation. For $r=s=1$, there are only two partial matchings: the empty matching and the matching containing one pair. Their contributions reproduce the two terms in \eqref{BGWPAIRr}. More generally, a partial
matching containing $p$ pairs gives derivatives of the
Schur polynomial of order $r+s-p$. The total number of
terms generated by the chain rule is therefore
\begin{equation}
    \sum_{p=0}^{\min(r,s)}
    \binom{r}{p}\binom{s}{p}p!
\end{equation}
Equation \eqref{BGWCHARGEN} provides a nonrecursive
representation of BGW correlators of arbitrary order in
terms of derivatives of Schur polynomials. Together with
the Gaussian relation established in the preceding section,
it also provides a representation of the corresponding IZ
correlators, although the remaining Gaussian integration
may be considerably more involved.

\section{Calculation of the IZ correlator}
In the previous sections, we explored several approaches
to the study of unitary matrix correlators, including Ward
identities, Gaussian integration and character expansions
in the BGW model. We now return to the problem of obtaining
explicit expressions for IZ correlators. We first illustrate
the application of the Eynard--Prats Ferrer formula through
the calculation of a four-point correlator for $N=3$.
We then discuss the character expansion of the IZ pair
correlator and describe the steps that led from our earlier
ansatz \cite{MS1} to the compact Schur formula proposed
in \cite{MS2}.

\subsection{Eynard--Prats Ferrer formula for IZ correlators}

In this subsection, we review the celebrated formula of 
Eynard and Prats Ferrer \cite{EyFe}, which generalized 
the results of \cite{9209074} to IZ correlators of 
arbitrary order. The formula provides an exact expression 
for their generating functions in terms of auxiliary 
matrices, rather than for the individual correlators 
themselves. Extracting a particular correlator requires 
taking residues with respect to the auxiliary variables, 
a procedure which, although straightforward in principle, 
becomes increasingly tedious at higher orders. Below, 
we recall the general formula and illustrate its 
application to the calculation of a four-point correlator.\\
\newline
Let $\pi,\pi'\in S_R$, where $R$ corresponds to 
$2R$-point correlators, and let $z_a,w_a$ 
($a=1,\ldots,R$) be auxiliary variables. Denote by 
$C_1,\ldots,C_p$ the cycles of the permutation 
$(\pi')^{-1}\pi$, with respective lengths 
$R_1,\ldots,R_p$. Following \cite{EyFe}, we introduce 
the invariant functions
\begin{equation}
\mathcal{G}_{\pi,\pi'} = \prod_{k=1}^{p}
\left[ \delta_{R_k,1}
+(-1)^{R_k}\tr\left(
\prod_{a\in C_k}
\frac{1}{z_a I_N-X}
U\frac{1}{w_{\pi(a)}I_N-Y}U^\dagger
\right)
\right],
\end{equation}
where the product inside each trace is taken in the 
order specified by the corresponding cycle. The signs 
are adapted to our convention for the IZ weight. 
The IZ averages of these functions,
\begin{equation*}
\left\langle \mathcal{G}_{\pi,\pi'}\right\rangle_{\mathrm{IZ}}
= \int_{U(N)}dU\,\mathcal{G}_{\pi,\pi'}
e^{\tr(XUYU^\dagger)},
\end{equation*}
serve as the generating functions for the individual 
matrix-element correlators. In our conventions, 
equation (5.32) of \cite{EyFe} reads
\begin{equation}
\begin{aligned}
\left\langle \mathcal{G}_{\pi,\pi'}\right\rangle_{\mathrm{IZ}} =
\frac{\prod_{k=1}^{N-1}k!}{\Delta(x)\Delta(y)}
\sum_{\rho\in S_N}\operatorname{sgn}(\rho)
e^{\sum_{i=1}^{N}x_i y_{\rho(i)}} \times
\left[ \prod_{i=1}^{N} \mathcal{M}^{(R)}(x_i,y_{\rho(i)})
\right]_{\pi,\pi'}
\end{aligned}
\label{eynardgeneral}
\end{equation}
where $\mathcal{M}^{(R)}$ is an $R!\times R!$ matrix 
with entries
\begin{equation}
\mathcal{M}^{(R)}_{\pi,\pi'}(\xi,\eta) =
\prod_{a=1}^{R}
\left( \delta_{\pi(a),\pi'(a)}
-\frac{1}{(z_a-\xi)(w_{\pi(a)}-\eta)}
\right).
\end{equation}

For $R=0$, this formula reduces to the IZ integral.
For $R=1$, we introduce the mixed resolvent
\begin{equation}
g(z,w;U)=
\tr\left(
\frac{1}{zI_N-X}U
\frac{1}{wI_N-Y}U^\dagger
\right)
=
\sum_{i,j=1}^{N}
\frac{|U_{ij}|^2}{(z-x_i)(w-y_j)},
\label{eynard2}
\end{equation}
We recover Eynard's determinantal representation of
the pair correlator \cite{Eynard2004}:
\begin{equation}
\frac{\langle g(z,w;U)\rangle_{\mathrm{IZ}}}
{I_{\mathrm{IZ}}[X,Y]} = 1-\det\left(
I_N-\frac{1}{zI_N-X} E\frac{1}{wI_N-Y}E^{-1}
\right)
\label{eynardpair}
\end{equation}
where $E_{ij}=e^{x_i y_j}$. The individual unnormalized
pair correlator is obtained by taking the residues of
$\langle g(z,w;U)\rangle_{\mathrm{IZ}}$ at $z=x_i$
and $w=y_j$. Let us now illustrate the application of the general formula \eqref{eynardgeneral} for $R=2$ by calculating the following unnormalized four-point correlator for $N=3$:
\begin{equation}
    \left\langle U_{11}U_{11}^\dagger U_{33}U_{33}^\dagger
    \right\rangle_{\text{IZ}} =\int_{U(3)}dU\,
    |U_{11}|^2|U_{33}|^2 e^{\tr(XUYU^\dagger)}
    \label{eynard1}
\end{equation}
For two independent pairs of auxiliary variables, we set
$g_a=g(z_a,w_a;U)$, with $g$ defined in \eqref{eynard2},
and consider the generating function:
\begin{equation}
    W= \int_{U(3)}dU \ (1-g_1)(1-g_2)e^{\tr(XUYU^\dagger)}
    \label{eynard3}
\end{equation}
This is the identity-permutation component of the general
generating function introduced in \cite{EyFe}, written
in our convention for the IZ weight. For four-point correlators, the auxiliary matrices appearing in the Eynard--Prats Ferrer formula are of size $2\times2$. In our notation, they are given by
\begin{equation}
    M(\xi,\eta) =\begin{pmatrix} (1-u_1v_1)(1-u_2v_2) & u_1u_2v_1v_2\\ u_1u_2v_1v_2 & (1-u_1v_2)(1-u_2v_1) \end{pmatrix}, \qquad u_a=\frac{1}{z_a-\xi},
    \quad v_a=\frac{1}{w_a-\eta}
    \label{eynard4}
\end{equation}
The rows and columns are indexed by the two permutations
$e=(1)(2)$ and $s=(12)$. The minus signs in \eqref{eynard3} and \eqref{eynard4} arise from converting the negative-exponent convention of \cite{EyFe} to our positive-exponent convention by replacing $X\to-X$ and $z_a\to-z_a$. Substituting these matrices into \eqref{eynardgeneral},
we obtain
\begin{equation}
    W= \frac{2}{\Delta(x)\Delta(y)} \sum_{\rho\in S_3}
    \text{sgn}(\rho) e^{\sum_{i=1}^{3}x_i y_{\rho(i)}}  \left[
        M(x_1,y_{\rho(1)}) M(x_2,y_{\rho(2)}) M(x_3,y_{\rho(3)}) \right]_{e,e},
\label{eynard5}
\end{equation}
where
\begin{equation}
    \Delta(x)=X_{12}X_{13}X_{23}, \qquad \Delta(y)=Y_{12}Y_{13}Y_{23}
\end{equation}
The overall factor of $2$ corresponds to the normalization
$\int_{U(3)}dU=1$. To extract the correlator \eqref{eynard1}, we define the residue operation
\begin{equation}
    \mathcal{R}_{11;33} =\underset{z_1=x_1}{\text{Res}} \  \underset{w_1=y_1}{\text{Res}} \ \underset{z_2=x_3}{\text{Res}} \ \underset{w_2=y_3}{\text{Res}}
    \label{eynard6}
\end{equation}
From \eqref{eynard2}, we immediately obtain
\begin{equation}
    \mathcal{R}_{11;33}(g_1g_2)=|U_{11}|^2|U_{33}|^2
\end{equation}
The remaining terms in the expansion $(1-g_1)(1-g_2)=1-g_1-g_2+g_1g_2$ do not contribute, since they do not contain poles in
all four auxiliary variables. Consequently,
\begin{equation}
\begin{aligned}
    &\left\langle  U_{11}U_{11}^\dagger U_{33}U_{33}^\dagger
    \right\rangle_{\text{IZ}} =\mathcal{R}_{11;33}W \\
    &\quad= \frac{2}{\Delta(x)\Delta(y)} \sum_{\rho\in S_3}
    \text{sgn}(\rho) e^{\sum_{i=1}^{3}x_i y_{\rho(i)}}
    \mathcal{R}_{11;33}\left[\prod_{i=1}^{3}M(x_i,y_{\rho(i)})
    \right]_{e,e}
\end{aligned}
\label{eynard7}
\end{equation}
Thus, the original unitary matrix integral reduces to
the calculation of six rational residues. Evaluating
these residues and introducing the common denominator
\begin{equation}
    Q=X_{12}X_{23}X_{13}^{2} Y_{12}Y_{23}Y_{13}^{2},
    \label{eynard8}
\end{equation}
we arrive at
\begin{equation}
\boxed{
\left\langle U_{11}U_{11}^\dagger U_{33}U_{33}^\dagger \right\rangle_{\text{IZ}} = \frac{2\mathcal{N}_{11;33}(x,y)}
    {\Delta(x)\Delta(y)Q}}
\label{eynard9}
\end{equation}
The numerator is
\begin{equation}
\begin{aligned}
\mathcal N_{11;33}(x,y)={}&
e^{x_1y_1+x_2y_2+x_3y_3} \Bigl[(1-X_{13}Y_{13})^2
 (X_{12}Y_{12}-1)(X_{23}Y_{23}-1) +2(1-X_{13}Y_{13})+(1+X_{12}Y_{23})(1+X_{23}Y_{12})\Bigr]
\\[3pt] &-e^{x_1y_1+x_2y_3+x_3y_2}\Bigl[(1-X_{13}Y_{13})
 \bigl[(1-X_{12}Y_{13})(1-X_{13}Y_{12})+1\bigr]+2-X_{13}Y_{12}+X_{23}Y_{13} \Bigr]\\[3pt] &-e^{x_1y_2+x_2y_1+x_3y_3} \Bigl[
 (1-X_{13}Y_{13}) \bigl[(1-X_{13}Y_{23})(1-X_{23}Y_{13})+1\bigr] +2-X_{13}Y_{23}+X_{12}Y_{13}\Bigr]
\\[3pt]&+e^{x_1y_2+x_2y_3+x_3y_1}\Bigl[ (1-X_{13}Y_{23})(2-X_{12}Y_{13}) +2+X_{23}Y_{13}\Bigr]
\\[3pt]&+e^{x_1y_3+x_2y_1+x_3y_2}\Bigl[(2-X_{23}Y_{13})(1-X_{13}Y_{12})+2+X_{12}Y_{13}\Bigr]\\[3pt]
&-e^{x_1y_3+x_2y_2+x_3y_1}\Bigl[(X_{12}Y_{12}-1)(X_{23}Y_{23}-1)+(1+X_{12}Y_{23})(1+X_{23}Y_{12})+2
\Bigr]
\end{aligned}
\label{eynard10}
\end{equation}
This example illustrates how higher-order IZ correlators
can be evaluated without performing the angular integrations
explicitly. The same construction extends to $2n$-point
correlators, for which the auxiliary matrices are of
size $n!\times n!$.\\
\newline
The character expansion considered in the following
subsection provides a different representation of IZ correlators. While the Eynard--Prats Ferrer formula
expresses them through a finite sum of exponentials
with rational coefficients, our approach in \cite{MS2}
organizes the pair correlator as a sum over Young diagrams. Although the latter representation does not necessarily
simplify the numerical evaluation of the correlator,
it makes its representation-theoretic structure explicit. In particular, the appearance of removable corners and Cherednik projectors suggests a possible direction for extending the character expansion to higher-order correlators.

\subsection{Character expansion of the IZ pair correlator}
While the character expansion of the IZ partition function is well known, obtaining a similar representation for individual correlators is a less straightforward problem. In particular, differentiation of the partition function with respect to the external matrices generally produces combinations of correlators rather than the individual correlators themselves.\\
\newline
In our earlier work \cite{MS1}, we explored the character
expansion of the IZ pair correlator and proposed an ansatz
based on the structure observed in several explicit examples.
This ansatz was subsequently developed into a compact
expression in terms of derivatives of Schur polynomials
and Cherednik projectors in \cite{MS2}. In this section,
we describe the steps that led from our original ansatz
to this compact expression. In particular, we discuss the
structure of the Schur derivatives appearing in the expansion
and their relation to the removable corners of the
corresponding Young diagrams.

\subsubsection{From ansatz to a peculiar structure}
In \cite{MS1}, we investigated the character expansion of
the IZ pair correlator in terms of Schur polynomials. To understand the structure of this expansion, let us first examine its explicit expressions at several low orders for $N=2$ and $N=3$. We use the notation $\left.\langle U_{11}U^\dagger_{11}\rangle\right|^{(N)}_{\lambda}$, where $\lambda$ denotes the first partition in lexicographic order at a given degree, and $N$ is the matrix size. \\
\newline
\textbf{Pair correlator for N=2:}\\
\newline
\begin{equation}
    \braket{U_{11}U_{11}^\dagger}|_1^{(2)} = \frac{1}{2}
\end{equation}
\begin{equation}
     \braket{U_{11}U_{11}^\dagger}|_2^{(2)} = \frac{1}{6} \left(x_1 \left(2 y_1+y_2\right)+x_2 \left(y_1+2 y_2\right)\right)
     \label{n2c2}
\end{equation}
\begin{equation}
    \braket{U_{11}U_{11}^\dagger}|_3^{(2)} = \frac{1}{24} \left(x_1^2 \left(3 y_1^2+2 y_2 y_1+y_2^2\right)+2 x_2 x_1 \left(y_1^2+4 y_2 y_1+y_2^2\right)+x_2^2 \left(y_1^2+2 y_2 y_1+3 y_2^2\right)\right)
    \label{n2c3}
\end{equation}
\begin{equation}
    \begin{aligned}
        \braket{U_{11}U_{11}^\dagger}|_4^{(2)} =  \frac{1}{120} \Big[& x_1^3 \left(4 y_1^3+3 y_2 y_1^2+2 y_2^2 y_1+y_2^3\right)+x_2 x_1^2 \left(3 y_1^3+16 y_2 y_1^2+9 y_2^2 y_1+2 y_2^3\right)+ \\& + x_2^2 x_1 \left(2 y_1^3+9 y_2 y_1^2+16 y_2^2 y_1+3 y_2^3\right)+x_2^3 \left(y_1^3+2 y_2 y_1^2+3 y_2^2 y_1+4 y_2^3\right)\Big]
    \end{aligned}
    \label{tofasi}
\end{equation}
\begin{equation}
    \begin{aligned}
        \braket{U_{11}U_{11}^\dagger}|_5^{(2)}&= \frac{1}{720} \Big[ x_1^4 \left(5 y_1^4+4 y_2 y_1^3+3 y_2^2 y_1^2+2 y_2^3 y_1+y_2^4\right)+2 x_2 x_1^3 \left(2 y_1^4+13 y_2 y_1^3+9 y_2^2 y_1^2+5 y_2^3 y_1+y_2^4\right)+ \\&+3 x_2^2 x_1^2 \left(y_1^4+6 y_2 y_1^3+16 y_2^2 y_1^2+6 y_2^3 y_1+y_2^4\right)+2 x_2^3 x_1 \left(y_1^4+5 y_2 y_1^3+9
   y_2^2 y_1^2+13 y_2^3 y_1+2 y_2^4\right)+\\&+x_2^4 \left(y_1^4+2 y_2 y_1^3+3 y_2^2 y_1^2+4 y_2^3 y_1+5 y_2^4\right)\Big]
    \end{aligned}
    \label{tofasi2}
\end{equation}
\textbf{Pair correlator for N=3:}
\newline
\begin{equation}
    \braket{U_{11}U_{11}^\dagger}|_1^{(3)} = \frac{1}{6}
\end{equation}
\begin{equation}
    \braket{U_{11}U_{11}^\dagger}|_2^{(3)} = \frac{1}{48} \left(2 x_1 \left(2 y_1+y_2+y_3\right)+\left(x_2+x_3\right) \left(2 y_1+3 \left(y_2+y_3\right)\right)\right)
\end{equation}
\begin{equation}
    \begin{aligned}
\left.\langle U_{11}U^\dagger_{11}\rangle\right|_3
&=\frac1{120}\Big[
x_1^2\big(
6y_1^2+4y_1y_2+4y_1y_3
+2y_2^2+2y_2y_3+2y_3^2
\big)
\\
&+x_1(x_2+x_3)\big(
4y_1^2+11y_1y_2+11y_1y_3
+3y_2^2+8y_2y_3+3y_3^2
\big)
\\
&+(x_2^2+x_3^2)\big(
2y_1^2+3y_1y_2+3y_1y_3
+4y_2^2+4y_2y_3+4y_3^2
\big)
\\
&+x_2x_3\big(
2y_1^2+8y_1y_2+8y_1y_3
+4y_2^2+14y_2y_3+4y_3^2
\big)
\Big]
\end{aligned}
\label{n3c33}
\end{equation}
Let us first consider the expression in \eqref{n2c3}. As observed in \cite{MS1}, this is the first order at which the naive product of Schur derivatives fails to reproduce the correct pair correlator. To understand the origin of this discrepancy, we revisit the original ansatz and examine the structure of its coefficients.\\
\newline
\textbf{N=2, Partition 3}\\
\newline
The ansatz proposed in \cite{MS1} for the correlator
in \eqref{n2c3} reads
\begin{equation}
     \braket{U_{11}U_{11}^\dagger}|_3^{(2)} = t_{3, (3,0)}^2 (y) \frac{\partial S_{\ydiagram{3,0}}[X] }{\partial X_{11}} +  t_{3, (2,1)}^2 (y) \frac{\partial S_{\ydiagram{2,1}}[X] }{\partial X_{11}} +  \tilde{t}_{3, (2,1)}^2 (y) x_1 \frac{\partial^2 S_{\ydiagram{2,1}}[X] }{\partial X_{11}^2}
     \label{qq}
\end{equation}
The corresponding coefficients are given by
\begin{multline}
      t_{3,(3,0)}^{2}(Y) = \frac{1}{72} \left(3 y_1^2+2 y_2 y_1+y_2^2\right) =  \frac{1}{72} \frac{\partial S_{\ydiagram{3,0}}[Y]}{\partial y_1} ; \\   t_{3,(2,1)}^{2}(Y) = \frac{1}{18} \left(2 y_2^2+y_1 y_2\right) ; \ \ \tilde{t}_{3,(2,1)}^{2} (Y) = \frac{1}{12} \left(y_1 y_2-y_2^2\right)
\end{multline}
We first identify the contribution of the diagram ($\ydiagram{3}$). Since
\begin{equation}
\begin{aligned}
S_{\ydiagram{3}}(x)= x_1^3+x_1^2x_2+x_1x_2^2+x_2^3, \qquad
\frac{\partial S_{\ydiagram{3}}(x)}{\partial x_1}
 &=3x_1^2+2x_1x_2+x_2^2,
\end{aligned}
\end{equation}
Here, we see that it already has the correct coefficient. So the first term in (\ref{qq}) stays the same
\begin{equation}
    \frac{1}{72} \frac{\partial S_{\ydiagram{3,0}}[Y]}{\partial y_1}  \frac{\partial S_{\ydiagram{3,0}}[X] }{\partial x_1 }
    \label{qq4}
\end{equation}
For the second diagram ($\ydiagram{2,1}$), we have
\begin{equation}
S_{\ydiagram{2,1}}(x)=x_1^2x_2+x_1x_2^2,
\qquad
\frac{\partial S_{\ydiagram{2,1}}(x)}{\partial x_1}
 =2x_1x_2+x_2^2
\end{equation}
Its coefficient $t^{2}_{3,(2,1)}(y)$ is not proportional to this
complete derivative in $y$. To find a useful piece inside that
coefficient, multiply it by $9$ and define
\begin{equation}
B_{2,1}(y)=9t^{2}_{3,(2,1)}(y)
 =\frac12 y_1y_2+y_2^2
\end{equation}
This normalization makes the coefficient of $y_2^2$ equal to $1$, as in the complete derivative. The part that remains is
\begin{equation}
A_{2,1}(y)=\frac{\partial S_{\ydiagram{2,1} }(y)}{\partial y_1}-B(y)
 =\frac32y_1y_2
\end{equation}
Thus, in the $x$ variables,
\begin{equation}
A_{2,1}(x)=\frac32x_1x_2,\qquad
B_{2,1}(x)=\frac12x_1x_2+x_2^2,\qquad
\frac{\partial S_{\ydiagram{2,1}}(x)}{\partial x_1}=A_{2,1}(x)+B_{2,1}(x)
\label{qq2}
\end{equation}
We now examine how the second derivative acts on this decomposition.
Direct differentiation gives
\begin{equation}
x_1\frac{\partial^2 S_{\ydiagram{2,1}}(x)}{\partial x_1^2}
 =2x_1x_2=\frac43A_{2,1}(x)
\label{qq3}
\end{equation}
Substituting \eqref{qq2} and \eqref{qq3} into the last two terms of the ansatz
gives
\begin{equation}
\begin{aligned}
&t^{2}_{3,(2,1)}(y)
 \frac{\partial S_{\ydiagram{2,1}}(x)}{\partial x_1}
 +\widetilde t^{2}_{3,(2,1)}(y)\,x_1
 \frac{\partial^2 S_{\ydiagram{2,1}}(x)}{\partial x_1^2}
\\
&\qquad=
 \left[t^{2}_{3,(2,1)}(y)
       +\frac43\widetilde t^{2}_{3,(2,1)}(y)\right]A_{2,1}(x)
 +t^{2}_{3,(2,1)}(y)B_{2,1}(x)
\end{aligned}
\end{equation}
The coefficients in this expression simplify to
\begin{equation}
\begin{aligned}
t^{2}_{3,(2,1)}(y)
 +\frac43\widetilde t^{2}_{3,(2,1)}(y)
 &=\frac{y_1y_2+2y_2^2}{18}
   +\frac{y_1y_2-y_2^2}{9}
 =\frac{y_1y_2}{6}=\frac{A_{2,1}(y)}9,
\\ t^{2}_{3,(2,1)}(y)&=\frac{B_{2,1}(y)}9
\end{aligned}
\end{equation}
Combining this result with \eqref{qq4}, the original ansatz becomes
\begin{equation}
\begin{aligned}
\left.\left\langle U_{11}U^\dagger_{11}\right\rangle\right|^{(2)}_3
=\frac1{72}
 \frac{\partial S_{\ydiagram{3}}(x)}{\partial x_1}
 \frac{\partial S_{\ydiagram{3}}(y)}{\partial y_1} +\frac19\left( A_{2,1}(x)A_{2,1}(y)+B_{2,1}(x)B_{2,1}(y)\right)
\end{aligned}
\label{qq5}
\end{equation}
The cancellation behind this result can also be displayed directly:
\begin{equation}
\begin{aligned}
t^{2}_{3,(2,1)}(y)
 \frac{\partial S_{\ydiagram{2,1}}(x)}{\partial x_1}
 &=\frac19\bigl[A_{2,1}(x)B_{2,1}(y)+B_{2,1}(x)B_{2,1}(y)\bigr],
\\
\widetilde t^{2}_{3,(2,1)}(y)\,x_1
 \frac{\partial^2S_{\ydiagram{2,1}}(x)}{\partial x_1^2}
 &=\frac19\bigl[A_{2,1}(x)A_{2,1}(y)-A_{2,1}(x)B_{2,1}(y)\bigr]
\end{aligned}
\end{equation}
The mixed products $A_{2,1}(x)B_{2,1}(y)$ cancel when the two lines are added. The second derivative has thus been rewritten exactly: its contribution joins the $A_{2,1}(x)$ term and changes its coefficient from
$B_{2,1}(y)/9$ to $A_{2,1}(y)/9$. It cancels the mixed product $A_{2,1}(x)B_{2,1}(y)$ and leaves the two matching products $A_{2,1}(x)A_{2,1}(y)$ and $B_{2,1}(x)B_{2,1}(y)$. \\
\newline
We have noticed here something very useful:
\begin{equation}
    A_{2,1}(x)+B_{2,1}(x) = \frac{\partial S_{\ydiagram{2,1} (X)}}{\partial X_{11}}
\end{equation}
It says that the derivative that failed when used as one object can be split into two pieces. The second term of the expression (\ref{qq5}), which corresponds to the part in the correlator that is coming from the $\ydiagram{2,1}$ and we have to multiply the components separately before adding them. One can see the cross term vanishes here. The final (\ref{qq5}) term doesn't have any term like $A_{2,1}(x)B_{2,1}(y)$ or $A_{2,1}(y)B_{2,1}(x)$. \textbf{This is a very crucial observation.} Now let us look at the next order of partition 4.\\
\newline
\textbf{N=2, partition 4}\\
\newline
The ansatz proposed in \cite{MS1} for the correlator in \eqref{tofasi} reads
\begin{equation}
     \braket{U_{11}U_{11}^\dagger}|_4^{(2)}{} = t_{4, (4,0)}^2 (y) \frac{\partial S_{\ydiagram{4,0}}[X] }{\partial X_{11}} +  t_{4, (3,1)}^2 (y) \frac{\partial S_{\ydiagram{3,1}}[X] }{\partial X_{11}} +  t_{4, (2,2)}^2 (y) \frac{\partial S_{\ydiagram{2,2}}[X] }{\partial X_{11}} +   \tilde{t}_{4, (2,2)}^2 (y) x_1 \frac{\partial^2 S_{\ydiagram{2,2}}[X] }{\partial X_{11}^2}
     \label{ww2}
\end{equation}
The corresponding coefficients are given by
\begin{multline}
     t_{4,(4,0)}^{2}(Y) = \frac{1}{480} \left(4 y_1^3+3 y_2 y_1^2+2 y_2^2 y_1+y_2^3\right) =  \frac{1}{480} \frac{\partial S_{\ydiagram{4,0}}[Y]}{\partial y_1} ; \ \   t_{4,(3,1)}^{2}(Y) = \frac{1}{96} \left(3 y_2^3+2 y_1 y_2^2+y_2y_1^2\right) ; \\  t_{4,(2,2)}^{2}(Y) = \frac{1}{144} \left(-y_2^3+6 y_1
   y_2^2+y_1^2 y_2\right); \ \ \tilde{t}_{4,(3,1)}^{2} (Y) = \frac{1}{72} \left(y_1^2 y_2-y_2^3\right)
\end{multline}
The required derivatives of the Schur polynomials are
\begin{equation}
\begin{aligned}
\frac{\partial S_{\ydiagram{4}}(x)}{\partial x_1}
 &=4x_1^3+3x_1^2x_2+2x_1x_2^2+x_2^3,
\\ \frac{\partial S_{\ydiagram{3,1}}(x)}{\partial x_1}
 &=3x_1^2x_2+2x_1x_2^2+x_2^3, \\ \frac{\partial S_{\ydiagram{2,2}}(x)}{\partial x_1}
 &=2x_1x_2^2
\end{aligned}
\end{equation}
Same as before, the first term corresponding to the diagram ($\ydiagram{4}$) already have a complete derivative with the correct coefficient. So we have
\begin{equation}
     \frac{1}{480} \frac{\partial S_{\ydiagram{4,0}}[Y]}{\partial y_1}  \frac{\partial S_{\ydiagram{4,0}}[X] }{\partial x_1 }
    \label{ww1}
\end{equation}
Next, in the second term ($\ydiagram{3,1}$), the coefficient $t^{2}_{4,(3,1)}(y)$ is not proportional to this complete derivative in $y$. To find a useful piece inside that coefficient, multiply it by $32$ and define
\begin{equation}
B_{3,1}(y)=32t^{2}_{4,(3,1)}(y) =\frac13y_1^2y_2+\frac23y_1y_2^2+y_2^3
\end{equation}
Here the factor $32$ makes the coefficient of $y_2^3$ equal to $1$, as in the complete derivative. Subtracting $B_{3,1}(y)$ from that derivative gives
\begin{equation}
A_{3,1}(y)=\frac{\partial S_{\ydiagram{3,1}}(y)}{\partial y_1}-B_{3,1}(y) =\frac83y_1^2y_2+\frac43y_1y_2^2
\end{equation}
therefore, we find
\begin{equation}
\begin{aligned}
A_{3,1}(x)&=\frac83x_1^2x_2+\frac43x_1x_2^2,
\\
B_{3,1}(x)&=\frac13x_1^2x_2+\frac23x_1x_2^2+x_2^3,
\\
\frac{\partial S_{\ydiagram{3,1}}(x)}{\partial x_1}&=A_{3,1}(x)+B_{3,1}(x)
\end{aligned}
\label{ww4}
\end{equation}
Now we have to consider the contribution from ($\ydiagram{2,2}$) and from the second derivative. The second derivative polynomial is
\begin{equation}
x_1\frac{\partial^2S_{\ydiagram{3,1}}(x)}{\partial x_1^2}
 =6x_1^2x_2+2x_1x_2^2
\end{equation}
Since
\begin{equation}
\frac94A_{3,1}(x)=6x_1^2x_2+3x_1x_2^2,
\qquad
\frac12\frac{\partial S_{\ydiagram{2,2}}(x)}{\partial x_1}=x_1x_2^2
\end{equation}
we obtain the exact rewriting
\begin{equation}
x_1\frac{\partial^2S_{\ydiagram{3,1}}(x)}{\partial x_1^2}
 =\frac94A_{3,1}(x)
  -\frac12\frac{\partial S_{\ydiagram{2,2}}(x)}{\partial x_1}
\label{ww3}
\end{equation}
The second derivative therefore contributes both to the coefficient
of $A_{3,1}(x)$ and to that of the complete $(2,2)$ derivative. Substituting \eqref{ww4} and
\eqref{ww3} into
\eqref{ww2} and collecting terms gives
\begin{equation}
\begin{aligned}
\left.\left\langle U_{11}U^\dagger_{11}\right\rangle\right|^{(2)}_4
={}&t^{2}_{4,(4,0)}(y) \frac{\partial S_{\ydiagram{4}}(x)}{\partial x_1} +\left[t^{2}_{4,(3,1)}(y) +\frac94\widetilde t^{2}_{4,(3,1)}(y)\right]A_{3,1}(x)
\\ &+t^{2}_{4,(3,1)}(y)B_{3,1}(x) +\left[t^{2}_{4,(2,2)}(y) -\frac12\widetilde t^{2}_{4,(3,1)}(y)\right]
 \frac{\partial S_{\ydiagram{2,2}}(x)}{\partial x_1}
\end{aligned}
\end{equation}
The coefficient of $A_{3,1}(x)$ is
\begin{equation}
\begin{aligned}
t^{2}_{4,(3,1)}(y)+\frac94\widetilde t^{2}_{4,(3,1)}(y)
 &=\frac{y_1^2y_2+2y_1y_2^2+3y_2^3}{96} +\frac{y_1^2y_2-y_2^3}{32} =\frac{2y_1^2y_2+y_1y_2^2}{48}
 =\frac{A_{3,1}(y)}{64}
\end{aligned}
\end{equation}
where the coefficient of $B_{3,1}(x)$ is simply
\begin{equation}
t^{2}_{4,(3,1)}(y)=\frac{B_{3,1}(y)}{32}
\end{equation}
For the $(\ydiagram{2,2})$ derivative, the collected coefficient becomes
\begin{equation}
\begin{aligned}
t^{2}_{4,(2,2)}(y)
 -\frac12\widetilde t^{2}_{4,(3,1)}(y)
 =\frac{y_1^2y_2+6y_1y_2^2-y_2^3}{144}
   -\frac{y_1^2y_2-y_2^3}{144} =\frac{y_1y_2^2}{24}
 =\frac1{48}\frac{\partial S_{\ydiagram{2,2}}(y)}{\partial y_1}
\end{aligned}
\end{equation}
In particular, the final matching $(\ydiagram{2,2})$ product emerges from this combination of coefficients, rather than from $t^{2}_{4,(2,2)}(y)$ alone. Its derivative remains a single polynomial, $2x_1x_2^2$; it is separate from the two pieces $A$ and $B$ of the $(\ydiagram{3,1})$ derivative. The complete result is therefore
\begin{equation}
\begin{aligned}
\left.\left\langle U_{11}U^\dagger_{11}\right\rangle\right|^{(2)}_4
={}&\frac1{480}
 \frac{\partial S_{\ydiagram{4}}(x)}{\partial x_1}
 \frac{\partial S_{\ydiagram{4}}(y)}{\partial y_1} +\frac1{64}A_{3,1}(x)A_{3,1}(y)+\frac1{32}B_{3,1}(x)B_{3,1}(y)+ \frac1{48}
 \frac{\partial S_{\ydiagram{2,2}}(x)}{\partial x_1}
 \frac{\partial S_{\ydiagram{2,2}}(y)}{\partial y_1}
\end{aligned}
\end{equation}
Again, the second derivative has thus been rewritten exactly: one part joins the $A_{3,1}(x)$ contribution, and the other modifies the coefficient of the $(\ydiagram{2,2})$ derivative. The first part changes the coefficient of $A_{3,1}(x)$ from $B_{3,1}(y)/32$ to $A_{3,1}(y)/64$, producing a matching $A_{3,1}(x)A_{3,1}(y)$ product. The second part combines with $t^{2}_{4,(2,2)}(y)$ to produce the coefficient $\frac1{48}\partial_{y_1}S_{\ydiagram{2,2}}(y)$. After this regrouping, the
$(\ydiagram{2,2})$ term is a matching product of two complete Schur derivatives,
while the $(\ydiagram{3,1})$ derivative is represented by the two separate matching products $A_{3,1}(x)A_{3,1}(y)$ and $B_{3,1}(x)B_{3,1}(y)$.\\
\newline
\textbf{N=2, Partition 5:}\\
\newline
Young diagrams for the partitions of size $5$ for $N=2$ are $\ydiagram{5}$, $\ydiagram{4,1}$, and $\ydiagram{3,2}$. The ansatz proposed in \cite{MS1} for the correlator in \eqref{tofasi2} reads
\begin{equation}
\begin{aligned}
\left.\left\langle U_{11}U_{11}^{\dagger}\right\rangle\right|_5^{(2)}
={}&
t_{5,(5,0)}^2(y)
\frac{\partial S_{\ydiagram{5}}(x)}{\partial x_1}
+t_{5,(4,1)}^2(y)
\frac{\partial S_{\ydiagram{4,1}}(x)}{\partial x_1}
\\
&+t_{5,(3,2)}^2(y)
\frac{\partial S_{\ydiagram{3,2}}(x)}{\partial x_1} +\widetilde t_{5,(4,1)}^2(y)\,x_1
\frac{\partial^2 S_{\ydiagram{4,1}}(x)}{\partial x_1^2}
+\widetilde t_{5,(3,2)}^2(y)\,x_1
\frac{\partial^2 S_{\ydiagram{3,2}}(x)}{\partial x_1^2}
\end{aligned}
\label{yuyuyu2}
\end{equation}
The corresponding coefficients are given by
\begin{equation}
\begin{aligned}
t_{5,(5,0)}^2(y)
&=\frac{5y_1^4+4y_1^3y_2+3y_1^2y_2^2+2y_1y_2^3+y_2^4}{3600} =\frac{1}{3600}\frac{\partial S_{\ydiagram{5}}(y)}{\partial y_1}, \\ t_{5,(4,1)}^2(y)
&=\frac{y_2}{600}
\bigl(y_1^3+2y_1^2y_2+3y_1y_2^2+4y_2^3\bigr),
\\ t_{5,(3,2)}^2(y)
&=-\frac{y_2}{720}
\bigl(-2y_1^3+y_1^2y_2-16y_1y_2^2+2y_2^3\bigr),
\\ \widetilde t_{5,(4,1)}^2(y)
&=\frac{y_2}{1440} \bigl(3y_1^3+y_1^2y_2-y_1y_2^2-3y_2^3\bigr), \\ \widetilde t_{5,(3,2)}^2(y)
&=\frac{y_2}{1440}
\bigl(-y_1^3+13y_1^2y_2-13y_1y_2^2+y_2^3\bigr)
\end{aligned}
\end{equation}
The required first derivatives are
\begin{equation}
\begin{aligned}
\frac{\partial S_{\ydiagram{5}}(x)}{\partial x_1}
&=5x_1^4+4x_1^3x_2+3x_1^2x_2^2+2x_1x_2^3+x_2^4,
\\ \frac{\partial S_{\ydiagram{4,1}}(x)}{\partial x_1}
&=4x_1^3x_2+3x_1^2x_2^2+2x_1x_2^3+x_2^4,
\\ \frac{\partial S_{\ydiagram{3,2}}(x)}{\partial x_1}
&=3x_1^2x_2^2+2x_1x_2^3
\end{aligned}
\end{equation}
As in the four-box case, the coefficient for $\ydiagram{5}$ is
proportional to the complete derivative in $y$. The first term in
\eqref{yuyuyu2} is therefore
\begin{equation}
\frac{1}{3600}
\frac{\partial S_{\ydiagram{5}}(x)}{\partial x_1}
\frac{\partial S_{\ydiagram{5}}(y)}{\partial y_1}.
\end{equation}
For $\ydiagram{4,1}$, the coefficient of $y_2^4$ in
$t_{5,(4,1)}^2(y)$ is $1/150$, while its coefficient in the complete Schur derivative is $1$. We multiply $t_{5,(4,1)}^2(y)$ by $150$ to match this coefficient and define
\begin{equation}
B_{4,1}(y)=150t_{5,(4,1)}^2(y)
=\frac14y_1^3y_2+\frac12y_1^2y_2^2+\frac34y_1y_2^3+y_2^4
\end{equation}
Subtracting $B_{4,1}(y)$ from the complete derivative gives
\begin{equation}
A_{4,1}(y)
=\frac{\partial S_{\ydiagram{4,1}}(y)}{\partial y_1}-B_{4,1}(y)
=\frac{15}{4}y_1^3y_2+\frac52y_1^2y_2^2+\frac54y_1y_2^3.
\end{equation}
Replacing $y$ by $x$ in these polynomials gives
\begin{equation}
\frac{\partial S_{\ydiagram{4,1}}(x)}{\partial x_1}
=A_{4,1}(x)+B_{4,1}(x)
\label{lqmf3}
\end{equation}
The two second derivatives in the ansatz give
\begin{equation}
\begin{aligned}
x_1\frac{\partial^2S_{\ydiagram{4,1}}(x)}{\partial x_1^2}
&=12x_1^3x_2+6x_1^2x_2^2+2x_1x_2^3,
\\
x_1\frac{\partial^2S_{\ydiagram{3,2}}(x)}{\partial x_1^2}
&=6x_1^2x_2^2+2x_1x_2^3
\end{aligned}
\end{equation}
In the first expression, the $x_1^3x_2$ term is reproduced by
$\frac{16}{5}A_{4,1}(x)$, since $\frac{16}{5}\cdot\frac{15}{4}=12$.
Subtracting this multiple of $A_{4,1}(x)$ leaves
$-2x_1^2x_2^2-2x_1x_2^3$. The complete $\ydiagram{3,2}$ derivative
contains the same two monomials, with coefficients $3$ and $2$.
Comparing these coefficients gives the first rewriting below. For
the second rewriting, subtracting the complete $\ydiagram{3,2}$
derivative leaves $3x_1^2x_2^2$. Thus
\begin{equation}
\begin{aligned}
x_1\frac{\partial^2S_{\ydiagram{4,1}}(x)}{\partial x_1^2}
&=\frac{16}{5}A_{4,1}(x)
-\frac{\partial S_{\ydiagram{3,2}}(x)}{\partial x_1}
+x_1^2x_2^2,
\\
x_1\frac{\partial^2S_{\ydiagram{3,2}}(x)}{\partial x_1^2}
&=\frac{\partial S_{\ydiagram{3,2}}(x)}{\partial x_1}
+3x_1^2x_2^2
\end{aligned}
\label{lqmf345}
\end{equation}
Substituting \eqref{lqmf3} and
\eqref{lqmf345} into the ansatz and
collecting terms, we find
\begin{equation}
\begin{aligned}
\left.\left\langle U_{11}U_{11}^{\dagger}\right\rangle\right|_5^{(2)}
={}& \frac{1}{3600} \frac{\partial S_{\ydiagram{5}}(x)}{\partial x_1} \frac{\partial S_{\ydiagram{5}}(y)}{\partial y_1}
\\ &+\left[t_{5,(4,1)}^2(y)+\frac{16}{5}\widetilde t_{5,(4,1)}^2(y)\right]A_{4,1}(x) +t_{5,(4,1)}^2(y)B_{4,1}(x)
\\ &+\left[t_{5,(3,2)}^2(y)-\widetilde t_{5,(4,1)}^2(y) +\widetilde t_{5,(3,2)}^2(y)\right]
 \frac{\partial S_{\ydiagram{3,2}}(x)}{\partial x_1}
\\ &+\left[\widetilde t_{5,(4,1)}^2(y)+3\widetilde t_{5,(3,2)}^2(y)\right] x_1^2x_2^2
\end{aligned}
\label{regrp3}
\end{equation}
The coefficient of $A_{4,1}(x)$ is
\begin{equation}
\begin{aligned}
t_{5,(4,1)}^2(y)+\frac{16}{5}\widetilde t_{5,(4,1)}^2(y)
&=\frac{y_1^3y_2+2y_1^2y_2^2+3y_1y_2^3+4y_2^4}{600}+ \\ &\quad+\frac{3y_1^3y_2+y_1^2y_2^2-y_1y_2^3-3y_2^4}{450} =\frac{3y_1^3y_2+2y_1^2y_2^2+y_1y_2^3}{360} =\frac{A_{4,1}(y)}{450}
\end{aligned}
\end{equation}
The coefficient of $B_{4,1}(x)$ is $t_{5,(4,1)}^2(y)=B_{4,1}(y)/150$.\\
\newline
For $\ydiagram{3,2}$, we first combine the three coefficients of
the complete derivative in \eqref{regrp3}. This gives
\begin{equation}
\begin{aligned}
t_{5,(3,2)}^2(y)-\widetilde t_{5,(4,1)}^2(y)+\widetilde t_{5,(3,2)}^2(y)
=\frac{10y_1^2y_2^2+20y_1y_2^3}{1440} =\frac{y_1^2y_2^2+2y_1y_2^3}{144}
\end{aligned}
\end{equation}
The terms in $y_1^3y_2$ and $y_2^4$ have cancelled in this
combination. Multiplying the result by $144$ gives the coefficient
$2$ of $y_1y_2^3$ in the complete $\ydiagram{3,2}$ derivative.
This defines $B_{3,2}(y)$. Subtracting it from the derivative
gives $A_{3,2}(y)$.
\begin{equation}
\begin{aligned}
B_{3,2}(y)
&=144\left[t_{5,(3,2)}^2(y)-\widetilde t_{5,(4,1)}^2(y)
       +\widetilde t_{5,(3,2)}^2(y)\right]
\\
&=y_1^2y_2^2+2y_1y_2^3,
\\
A_{3,2}(y)
&=\frac{\partial S_{\ydiagram{3,2}}(y)}{\partial y_1}-B_{3,2}(y)
=2y_1^2y_2^2
\end{aligned}
\end{equation}
The corresponding polynomials in $x$ satisfy
\begin{equation}
\frac{\partial S_{\ydiagram{3,2}}(x)}{\partial x_1}
=A_{3,2}(x)+B_{3,2}(x),
\qquad
x_1^2x_2^2=\frac12 A_{3,2}(x)
\label{izza1}
\end{equation}
The coefficient multiplying the separate $x_1^2x_2^2$ term in
\eqref{regrp3} is
\begin{equation}
\widetilde t_{5,(4,1)}^2(y)+3\widetilde t_{5,(3,2)}^2(y)
=\frac{y_1^2y_2^2-y_1y_2^3}{36}
\end{equation} 
By \eqref{izza1}, this monomial contributes half of its coefficient to $A_{3,2}(x)$. The full coefficient of $A_{3,2}(x)$ is then
\begin{equation}
\begin{aligned}
&\frac{B_{3,2}(y)}{144}
+\frac12\left[\widetilde t_{5,(4,1)}^2(y)+3\widetilde t_{5,(3,2)}^2(y)\right] \\ &\quad=\frac{y_1^2y_2^2+2y_1y_2^3}{144}
+\frac{y_1^2y_2^2-y_1y_2^3}{72} =\frac{y_1^2y_2^2}{48} =\frac{A_{3,2}(y)}{96}
\end{aligned}
\end{equation}
The coefficient of $B_{3,2}(x)$ is $B_{3,2}(y)/144$. The full result is
\begin{equation}
\begin{aligned}
\left.\left\langle U_{11}U_{11}^{\dagger}\right\rangle\right|_5^{(2)}
={}&
\frac{1}{3600}
\frac{\partial S_{\ydiagram{5}}(x)}{\partial x_1}
\frac{\partial S_{\ydiagram{5}}(y)}{\partial y_1} +\frac{1}{450}A_{4,1}(x)A_{4,1}(y)
 +\frac{1}{150}B_{4,1}(x)B_{4,1}(y)+
\\
&+\frac{1}{96}A_{3,2}(x)A_{3,2}(y)
 +\frac{1}{144}B_{3,2}(x)B_{3,2}(y).
\end{aligned}
\end{equation}

In terms of the split polynomials, the second derivatives are
\begin{equation}
\begin{aligned}
x_1\frac{\partial^2S_{\ydiagram{4,1}}(x)}{\partial x_1^2}
&=\frac{16}{5}A_{4,1}(x)-\frac12 A_{3,2}(x)-B_{3,2}(x),
\\
x_1\frac{\partial^2S_{\ydiagram{3,2}}(x)}{\partial x_1^2}
&=\frac52 A_{3,2}(x)+B_{3,2}(x).
\end{aligned}
\end{equation}
The $(4,1)$ second derivative changes the coefficient of $A_{4,1}(x)$
from $B_{4,1}(y)/150$ to $A_{4,1}(y)/450$. It also contributes to both
coefficients for $(3,2)$, as does the $(3,2)$ second derivative.
Together, these corrections turn the common coefficient
$t^2_{5,(3,2)}(y)$ from the first derivative into the two matching
coefficients $A_{3,2}(y)/96$ and $B_{3,2}(y)/144$.\\
\newline
Now let us look at another example for N=3:\\
\newline
\textbf{N=3, Partition 3:}\\
\newline
The same algebraic steps apply when we pass from $N=2$ to $N=3$. The ansatz proposed in \cite{MS1} for the correlator in \eqref{n3c33} reads:
\begin{multline}
     \braket{U_{11}U_{11}^\dagger}|_3 = t_{3, (3,0)}^3 (y) \frac{\partial S_{\ydiagram{3,0}}[X] }{\partial X_{11}} +  t_{3, (2,1)}^3 (y) \frac{\partial S_{\ydiagram{2,1}}[X] }{\partial X_{11}} + t_{3, (1,1,1)}^3 (y) \frac{\partial S_{\ydiagram{1,1,1}}[X] }{\partial X_{11}} +  \\ \tilde{t}_{3, (2,1)}^3 (y) x_1 \frac{\partial^2 S_{\ydiagram{2,1}}[X] }{\partial X_{11}^2} +   \tilde{t}_{3, (1,1,1)}^3 (y) x_1 \frac{\partial^2 S_{\ydiagram{1,1,1}}[X] }{\partial X_{11}^2}
\end{multline}
The corresponding coefficients are given by
\begin{equation}
\begin{aligned}
t^{3}_{3,(3,0)}(y)
 &=\frac{3y_1^2+2y_1y_2+2y_1y_3+y_2^2+y_2y_3+y_3^2}{180}, \quad t^{3}_{3,(2,1)}(y) =\frac{y_1y_2+y_1y_3+2y_2^2+2y_2y_3+2y_3^2}{72},
\\[3pt]
t^{3}_{3,(1,1,1)}(y)
 &=\frac{y_1y_2+y_1y_3-y_2^2-y_3^2+2y_2y_3}{36}, \quad \widetilde t^{3}_{3,(2,1)}(y) =\frac{y_1y_2+y_1y_3-y_2^2-y_3^2}{48}.
\end{aligned}
\end{equation}
The required derivatives of the Schur polynomials are
\begin{equation}
\begin{aligned}
&\frac{\partial S_{\ydiagram{3}}(x)}{\partial x_1} =3x_1^2+2x_1(x_2+x_3)+x_2^2+x_2x_3+x_3^2\\&\frac{\partial S_{\ydiagram{2,1}}(x)}{\partial x_1}
 =2x_1(x_2+x_3)+x_2^2+2x_2x_3+x_3^2 \\&
\frac{\partial S_{\ydiagram{1,1,1}}(x)}{\partial x_1}=x_2x_3
\end{aligned}
\end{equation}
Same as in the previous cases for $N=2$, the first term corresponding to the diagram ($\ydiagram{3}$) already have a complete derivative with the correct coefficient. So we have
\begin{equation}
  \frac1{180}
\frac{\partial S_{\ydiagram{3}}(x)}{\partial x_1}
\frac{\partial S_{\ydiagram{3}}(y)}{\partial y_1}
    \label{vv1}
\end{equation}
Next, the coefficient $t^{3}_{3,(2,1)}(y)$ is not proportional to this
complete derivative in $y$. As in the $N=2$ examples, we look for
one piece inside that coefficient. Multiplying it by $36$ gives
\begin{equation}
B_{2,1}(y)=36t^{3}_{3,(2,1)}(y)
 =\frac12y_1(y_2+y_3)+y_2^2+y_2y_3+y_3^2
\end{equation}
This normalization makes the coefficients of $y_2^2$ and $y_3^2$
equal to $1$, as in the complete derivative. Subtracting $B_{2,1}(y)$
from that derivative gives
\begin{equation}
\begin{aligned}
A_{2,1}(y)
 &=\frac{\partial S_{\ydiagram{2,1}}(y)}{\partial y_1}-B_{2,1}(y)
\\
 &=\left(2-\frac12\right)y_1(y_2+y_3)
   +(1-1)y_2^2+(2-1)y_2y_3+(1-1)y_3^2
\\
 &=\frac32y_1(y_2+y_3)+y_2y_3
\end{aligned}
\end{equation}
Thus, in the $x$ variables, we define
\begin{equation}
\begin{aligned}
A_{2,1}(x)=\frac32x_1(x_2+x_3)+x_2x_3,& \quad B_{2,1}(x)=\frac12x_1(x_2+x_3)+x_2^2+x_2x_3+x_3^2,
\\
\frac{\partial S_{\ydiagram{2,1}}(x)}{\partial x_1}
 &=A_{2,1}(x)+B_{2,1}(x)
\end{aligned}
\label{vv4}
\end{equation}
The derivative has again separated into two pieces. The presence of
three eigenvalues changes these polynomials but does not introduce
a third piece for this particular diagram.\\
\newline
We now examine the second derivative. Direct differentiation gives
\begin{equation}
x_1\frac{\partial^2S_{\ydiagram{2,1}}(x)}{\partial x_1^2}
 =2x_1(x_2+x_3)
\end{equation}
On the other hand,
\begin{equation}
\frac43A_{2,1}(x)=2x_1(x_2+x_3)+\frac43x_2x_3.
\end{equation}
The extra term is proportional to the complete $(\ydiagram{1,1,1})$-diagram
derivative. Subtracting it therefore gives the exact identity
\begin{equation}
x_1\frac{\partial^2S_{\ydiagram{2,1}}(x)}{\partial x_1^2}
 =\frac43A_{2,1}(x)
  -\frac43\frac{\partial S_{\ydiagram{1,1,1}}(x)}{\partial x_1}
\label{vv2}
\end{equation}
Thus the second derivative contributes both to the coefficient of $A_{2,1}(x)$ and to that of the $(\ydiagram{1,1,1})$-diagram derivative. Now substituting \eqref{vv4} and \eqref{vv2} into the ansatz and collecting
terms gives
\begin{equation}
\begin{aligned}
\left.\left\langle U_{11}U^\dagger_{11}\right\rangle\right|^{(3)}_3
={}&t^{3}_{3,(3,0)}(y)
 \frac{\partial S_{\ydiagram{3}}(x)}{\partial x_1} +\left[t^{3}_{3,(2,1)}(y)
        +\frac43\widetilde t^{3}_{3,(2,1)}(y)\right]A_{2,1}(x)
\\[3pt]
&+t^{3}_{3,(2,1)}(y)B_{2,1}(x) +\left[t^{3}_{3,(1,1,1)}(y)
        -\frac43\widetilde t^{3}_{3,(2,1)}(y)\right]
 \frac{\partial S_{\ydiagram{1,1,1}}(x)}{\partial x_1}
\end{aligned}
\end{equation}
The coefficient of $A_{2,1}(x)$ simplifies to
\begin{equation}
\begin{aligned}
t^{3}_{3,(2,1)}(y)
 +\frac43\widetilde t^{3}_{3,(2,1)}(y)
 &=\frac{y_1(y_2+y_3)+2y_2^2+2y_2y_3+2y_3^2}{72} +\frac{y_1(y_2+y_3)-y_2^2-y_3^2}{36}
\\
 &=\frac{3y_1(y_2+y_3)+2y_2y_3}{72}
 =\frac{A_{2,1}(y)}{36}
\end{aligned}
\end{equation}
where the coefficient of $B_{2,1}(x)$ is already
\begin{equation}
t^{3}_{3,(2,1)}(y)=\frac{B_{2,1}(y)}{36}
\end{equation}
For the $(\ydiagram{1,1,1})$-diagram derivative, the collected coefficient is
\begin{equation}
\begin{aligned}
t^{3}_{3,(1,1,1)}(y)
 -\frac43\widetilde t^{3}_{3,(2,1)}(y)
 &=\frac{y_1(y_2+y_3)-y_2^2-y_3^2+2y_2y_3}{36} -\frac{y_1(y_2+y_3)-y_2^2-y_3^2}{36}
\\
 &=\frac{y_2y_3}{18}
 =\frac1{18}\frac{\partial S_{\ydiagram{1,1,1}}(y)}{\partial y_1}
\end{aligned}
\end{equation}
In particular, the matching $(\ydiagram{1,1,1})$-diagram product emerges from this combination of coefficients, rather than from $t^{3}_{3,(1,1,1)}(y)$ alone. Finally we can write the complete result is therefore
\begin{equation}
\begin{aligned}
\left.\left\langle U_{11}U^\dagger_{11}\right\rangle\right|^{(3)}_3
={}&\frac1{180}
 \frac{\partial S_{\ydiagram{3}}(x)}{\partial x_1}
 \frac{\partial S_{\ydiagram{3}}(y)}{\partial y_1} +\frac1{36}A_{2,1}(x)A_{2,1}(y)+\frac1{36}B_{2,1}(x)B_{2,1}(y) +\frac1{18}
 \frac{\partial S_{\ydiagram{1,1,1}}(x)}{\partial x_1}
 \frac{\partial S_{\ydiagram{1,1,1}}(y)}{\partial y_1}
\end{aligned}
\end{equation}
Same as in the $N=2$ case, the second derivative has thus been rewritten exactly: one part joins the $A_{2,1}(x)$ contribution, and the other modifies the coefficient of the $(\ydiagram{1,1,1})$-diagram derivative. The first part changes the coefficient of $A_{2,1}(x)$ from $B_{2,1}(y)/36$ to $A_{2,1}(y)/36$, cancelling the mixed product $A_{2,1}(x)B_{2,1}(y)$ and producing the matching product $A_{2,1}(x)A_{2,1}(y)$. The second part combines with $t^{3}_{3,(1,1,1)}(y)$ to produce the coefficient $\frac1{18}\partial_{y_1}S_{\ydiagram{1,1,1}}(y)$. After this regrouping, the $(\ydiagram{1,1,1})$-diagram term is a matching product of two complete Schur derivatives, while the derivative of $S_{\ydiagram{2,1}}$ is represented by the two separate matching products $A_{2,1}(x)A_{2,1}(y)$ and $B_{2,1}(x)B_2,1{}(y)$.\\
\newline
\textbf{Decomposition of Schur derivatives}\\
\newline
Let us now summarize the structure emerging from the above examples. Our initial ansatz for the IZ pair correlator at arbitrary $N$ was of the form
\begin{equation}
    \langle U_{11}U^\dagger_{11}\rangle = a  \frac{\partial S_{\ydiagram{1}}(x)}{\partial x_1}
 \frac{\partial S_{\ydiagram{1}}(y)} {\partial y_1} + b \frac{\partial S_{\ydiagram{1,1}}(x)}{\partial x_1}
 \frac{\partial S_{\ydiagram{1,1}}(y)} {\partial y_1} + c \frac{\partial S_{\ydiagram{2}}(x)}{\partial x_1}
 \frac{\partial S_{\ydiagram{2}}(y)} {\partial y_1}+ d \frac{\partial S_{\ydiagram{2,1}}(x)}{\partial x_1}
 \frac{\partial S_{\ydiagram{2,1}}(y)} {\partial y_1} + \cdots
 \label{colala}
\end{equation}
The above calculations for $N=2$ suggest that, for certain Young diagrams, the corresponding Schur derivative must be decomposed into two polynomials:
\begin{equation}
    \frac{\partial S_\lambda(x)}{\partial x_1}
    = A(x)+B(x).
\end{equation}
After regrouping the derivative terms in the correlator, we observe that these components enter through matching products of the form
\begin{equation}
    w_A A(x)A(y)+w_B B(x)B(y),
\end{equation}
where both the polynomials and their weights depend on the underlying Young diagram. Thus, the character expansion involves separate pairings of the individual components rather than the product of the complete Schur derivatives,
\begin{equation}
    [A(x)+B(x)][A(y)+B(y)],
\end{equation}
which would also introduce the mixed products $A(x)B(y)$ and
$B(x)A(y)$. An interesting observation is that the diagrams
associated with this two-component decomposition have exactly
two removable corners. For $N=2$, these are precisely the
two-row partitions with unequal, positive row lengths:
\begin{equation}
    \lambda=(p,q),\qquad p>q\geq1
\end{equation}
The first few diagrams of this type are
\begin{equation}
    \begin{gathered}
   \MarkedYoung[1.5ex]{2,1}{},\quad
   \MarkedYoung[1.5ex]{3,1}{},\quad
    \MarkedYoung[1.5ex]{4,1}{},\quad
    \MarkedYoung[1.5ex]{3,2}{},\quad
    \MarkedYoung[1.5ex]{5,1}{},\\[4pt]
    \MarkedYoung[1.5ex]{4,2}{},\quad
   \MarkedYoung[1.5ex]{6,1}{},\quad
    \MarkedYoung[1.5ex]{5,2}{},\quad
    \MarkedYoung[1.5ex]{4,3}{},\quad \ldots
    \end{gathered}
\end{equation}
Removing the end box of the first or the second row gives,
respectively, the partitions $(p-1,q)$ or $(p,q-1)$, where
a row of zero length is omitted. The two resulting diagrams
provide a natural way to label the two components of the
Schur derivative.\\
\newline
We may now ask whether there is a direct correspondence
between the removable corners of a Young diagram and the
polynomials $A(x)$ and $B(x)$ appearing in the decomposition
of its Schur derivative. From the examples considered above,
we observe that diagrams with a single removable corner,
such as
\begin{equation}
\begin{gathered}
    \MarkedYoung[2ex]{1}{1/1}, \quad \MarkedYoung[2ex]{2}{1/2}, \quad \MarkedYoung[2ex]{1,1}{2/1}, \quad \MarkedYoung[2ex]{3}{1/3}, \quad \MarkedYoung[2ex]{1,1,1}{3/1}, \cdots
    \end{gathered}
\end{equation}
contribute a single polynomial to the correlator, namely
the full Schur derivative associated with the corresponding
partition. In this case, no further decomposition of the
derivative is required. In contrast, for diagrams with two
removable corners, such as
\begin{equation}
    \begin{gathered}
   \MarkedYoung[2ex]{2,1}{1/2, 2/1},\quad
   \MarkedYoung[2ex]{3,1}{2/1,1/3},\quad
  \MarkedYoung[2ex]{4,2}{1/4,2/2},\quad
    \MarkedYoung[2ex]{5,2}{1/5,2/2},\quad
    \MarkedYoung[2ex]{4,3}{1/4,2/3},\quad \ldots
    \end{gathered}
\end{equation}
the examples suggest that the Schur derivative decomposes
into two polynomials, $A(x)$ and $B(x)$, each associated
with a different removable corner. As we consider larger
matrix sizes and more general partitions, the number of
such polynomial components may increase. Based on these
observations, we expect the number of induced polynomials
to be bounded by the number of removable corners of the
Young diagram, which in turn cannot exceed its number of rows:
\[
n_{\text{ind}}(\lambda)
\leq r(\lambda)
\leq \ell(\lambda)
\leq N.
\]
Here $r(\lambda)$ denotes the number of removable corners.
The following examples illustrate the distinction between
the number of removable corners and the number of rows.
The crosses mark the alternative positions at which a
single box can be removed, rather than the simultaneous
removal of all marked boxes.
\begin{equation}
\begin{aligned}
\lambda &= \MarkedYoung[2ex]{3,2,1}{1/3,2/2,3/1}, \quad r(\lambda)=3, \quad \ell(\lambda)=3, \qquad
\lambda = \MarkedYoung[2ex]{3,3,1}{2/3,3/1}, \quad r(\lambda)=2, \quad \ell(\lambda)=3,
\\[6pt]
\lambda &= \MarkedYoung[2ex]{2,2,2}{3/2},
\quad r(\lambda)=1, \quad \ell(\lambda)=3, \qquad \lambda= \MarkedYoung[2ex]{4,3,2,1}
   {1/4,2/3,3/2,4/1}, \quad r(\lambda)=4, \quad \ell(\lambda)=4,
\end{aligned}
\end{equation}
These observations suggest a general correspondence between
the removable corners of a Young diagram and the polynomial
components of its Schur derivative. Establishing this
correspondence for arbitrary partitions requires a general
representation-theoretic proof.\\
\newline
So far, we have identified the polynomials $A(x),B(x),\ldots$
by examining the coefficients $t$ and $\widetilde t$ from
\cite{MS1} and regrouping the corresponding derivative terms.
Although this procedure reveals the underlying structure
of the character expansion, it becomes increasingly
cumbersome for larger partitions. It is therefore natural
to ask whether these components can be constructed directly
from the Schur derivative, without prior knowledge of the
coefficients. One possible way to achieve this is to find
an operator for which the individual polynomial components
are eigenfunctions with distinct eigenvalues. The
decomposition of the Schur derivative could then be
understood as a decomposition with respect to
this operator.

\subsubsection{Action of Cherednik operator}
A natural candidate for such an operator comes from the
theory of nonsymmetric Jack polynomials. We consider the
first type-$A$ Cherednik operator at parameter $\alpha=1$
\cite{Che, Forrester1}\footnote{Here we use the differential 
version of the Cherednik operators, obtained as a 
degenerate limit of their finite-difference counterparts, 
which play an important role in the study of the 
Ding--Iohara--Miki (DIM) algebra; see \cite{2602.21120} 
and references therein.}:
\begin{equation}
    \mathcal J_1 = x_1\frac{\partial}{\partial x_1}
    +\sum_{j=2}^{N} \frac{x_j}{x_1-x_j}
    \left(1-\mathsf P_{1j}\right)
\label{cherednik}
\end{equation}
Here $\mathsf P_{1j}$ exchanges the variables $x_1$ and $x_j$.
In the convention of Forrester-McAnally-Nikoyalevsky
\cite{Forrester1},
$\mathcal J_1=\xi_1|_{\alpha=1}$, with no additional shift.
The first term singles out the variable $x_1$, while the
remaining terms account for its exchange with the other
eigenvalues. This operator provides a natural candidate
for resolving the non-symmetric polynomial components
contained in the Schur derivative.\\
\newline
Let us now examine whether the Cherednik operator indeed
distinguishes the polynomial components obtained in the
previous examples. Writing a Schur derivative as
$F(x)=A(x)+B(x)$ does not, by itself, determine the two
components uniquely. However, if $A(x)$ and $B(x)$ are
eigenfunctions of the Cherednik operator with distinct
eigenvalues, the operator provides a systematic way to
distinguish them. To investigate this possibility, we
consider the following examples.\\
\newline
\textbf{For $N=2$ and $\ydiagram{2,1}$:}\\
\newline
The coefficient-based calculation (\ref{qq2}) gives
the two polynomial components
\begin{equation}
A_{2,1}=\frac32x_1x_2,
\qquad
B_{2,1}=\frac12x_1x_2+x_2^2
\end{equation}
At $N=2$, the Cherednik operator takes the form
\begin{equation}
    \mathcal J_1F(x)
    =
    x_1\frac{\partial F(x)}{\partial x_1}
    +\frac{x_2}{x_1-x_2}
       \bigl[F(x)-\mathsf P_{12}F(x)\bigr]
       \label{ceren}
\end{equation}
where $\mathsf P_{12}$ exchanges the two variables:
\begin{equation}
    \mathsf P_{12}F(x_1,x_2)=F(x_2,x_1).
\end{equation}
Applying the operator to the monomials appearing in
the two components, we obtain
\begin{equation}
    \mathcal J_1(x_1x_2)=x_1x_2,
\qquad
\mathcal J_1(x_2^2)=-x_1x_2-x_2^2
\end{equation}
Consequently, its action on the first component gives
\begin{equation}
    \mathcal J_1A_{2,1}=\frac32x_1x_2=A_{2,1}
\end{equation}
while its action on the second component gives
\begin{equation}
\mathcal J_1B_{2,1}
=\frac12x_1x_2-x_1x_2-x_2^2 =-\frac12x_1x_2-x_2^2=-B_{2,1}
\end{equation}
Thus, both $A_{2,1}$ and $B_{2,1}$ are eigenfunctions
of the Cherednik operator, with eigenvalues $1$ and $-1$,
respectively. This confirms that the operator distinguishes
the two polynomial components in this example. Let us
examine whether the same property persists for a larger
Young diagram.\\
\newline
\textbf{For $N=2$ and $\ydiagram{3,1}$:}\\
\newline
The polynomial components previously obtained from the
coefficients are
\begin{equation}
    A_{3,1}=\frac83x_1^2x_2+\frac43x_1x_2^2,
\qquad
B_{3,1}=\frac13x_1^2x_2+\frac23x_1x_2^2+x_2^3
\end{equation}
The action of the Cherednik operator on the relevant
monomials gives
\begin{equation}
    \begin{aligned}
&\mathcal J_1(x_1^2x_2)=2x_1^2x_2+x_1x_2^2,\\&
\mathcal J_1(x_1x_2^2)=0,\\&
\mathcal J_1(x_2^3)=-x_1^2x_2-x_1x_2^2-x_2^3
\end{aligned}
\end{equation}
For the first component, we obtain
\begin{equation}
    \mathcal J_1A_{3,1}
=\frac83(2x_1^2x_2+x_1x_2^2)
=\frac{16}{3}x_1^2x_2+\frac83x_1x_2^2
=2A_{3,1}
\end{equation}
while for the second component,
\begin{equation}
\mathcal J_1B_{3,1} =\frac13(2x_1^2x_2+x_1x_2^2)
-x_1^2x_2-x_1x_2^2-x_2^3 =-\frac13x_1^2x_2-\frac23x_1x_2^2-x_2^3
=-B_{3,1}
\end{equation}
Once again, the two polynomial components are eigenfunctions
of the Cherednik operator, now with eigenvalues $2$ and
$-1$, respectively. The appearance of distinct eigenvalues
in both examples suggests that the decomposition observed
in the character expansion has an important interpretation.
To investigate this structure further, let us consider
the partitions of size five, where the Schur derivatives
associated with $\ydiagram{4,1}$ and $\ydiagram{3,2}$
both decompose into the components $A$ and $B$.\\
\newline
\textbf{For $N=2$ and $\ydiagram{4,1}$}:\\
\newline
For the first of these partitions, the Schur derivative decomposes as
\begin{equation}
\frac{\partial S_{\ydiagram{4,1}}(x)}{\partial x_1}
=4x_1^3x_2+3x_1^2x_2^2+2x_1x_2^3+x_2^4
=A_{4,1}(x)+B_{4,1}(x),
\end{equation}
where
\begin{equation}
\begin{aligned}
A_{4,1}(x)&=\frac{15}{4}x_1^3x_2+\frac52x_1^2x_2^2+\frac54x_1x_2^3,\\
B_{4,1}(x)&=\frac14x_1^3x_2+\frac12x_1^2x_2^2+\frac34x_1x_2^3+x_2^4
\end{aligned}
\end{equation}
Let us first examine the action of $\mathcal J_1$ on $A_{4,1}$.
Since $P_{12}$ exchanges $x_1$ and $x_2$, the symmetric monomial
$x_1^2x_2^2$ cancels in the difference, leaving
\begin{equation}
(1-P_{12})A_{4,1}(x)
=\frac52x_1x_2(x_1^2-x_2^2)
=\frac52x_1x_2(x_1-x_2)(x_1+x_2)
\end{equation}
Substituting this expression into the Cherednik operator and
cancelling the factor $x_1-x_2$ in the permutation term, we obtain
\begin{equation}
\begin{aligned}
\mathcal J_1 A_{4,1}(x)
&=x_1\frac{\partial A_{4,1}(x)}{\partial x_1}
  +\frac52x_1x_2^2(x_1+x_2)\\
&=\frac{45}{4}x_1^3x_2+\frac{15}{2}x_1^2x_2^2
  +\frac{15}{4}x_1x_2^3
=3A_{4,1}(x)
\end{aligned}
\end{equation}
Thus $A_{4,1}$ is an eigenfunction of $\mathcal J_1$ with eigenvalue $3$.\\
\newline
For the second component, $B_{4,1}$, the corresponding
difference is
\begin{equation}
\begin{aligned}
(1-P_{12})B_{4,1}(x)
&=-\frac12x_1x_2(x_1^2-x_2^2)-(x_1^4-x_2^4)\\
&=-(x_1-x_2)(x_1+x_2)
  \left(x_1^2+\frac12x_1x_2+x_2^2\right)
\end{aligned}
\end{equation}
Substituting this difference into $\mathcal J_1$ gives
\begin{equation}
\begin{aligned}
\mathcal J_1 B_{4,1}(x)
&=x_1\frac{\partial B_{4,1}(x)}{\partial x_1}
  -x_2(x_1+x_2)\left(x_1^2+\frac12x_1x_2+x_2^2\right)\\
&=-\frac14x_1^3x_2-\frac12x_1^2x_2^2-\frac34x_1x_2^3-x_2^4
=-B_{4,1}(x)
\end{aligned}
\end{equation}
The second component is also an eigenfunction of $\mathcal J_1$,
with eigenvalue $-1$. The two components are therefore distinguished
by their eigenvalues, as in the preceding examples.\\
\newline
\textbf{For $N=2$ and $\ydiagram{3,2}$:}\\
For the other two-row partition of size five with two removable
corners, the decomposition takes the form
\begin{equation}
\frac{\partial S_{\ydiagram{3,2}}(x)}{\partial x_1}
=3x_1^2x_2^2+2x_1x_2^3
=A_{3,2}(x)+B_{3,2}(x),
\end{equation}
where
\begin{equation}
A_{3,2}(x)=2x_1^2x_2^2,
\qquad
B_{3,2}(x)=x_1^2x_2^2+2x_1x_2^3.
\end{equation}
Since $A_{3,2}(x)$ is symmetric under the exchange of $x_1$
and $x_2$, the permutation term vanishes. We therefore obtain
\begin{equation}
\begin{aligned}
\mathcal J_1A_{3,2}(x)
&=
x_1\frac{\partial}{\partial x_1}
\bigl(2x_1^2x_2^2\bigr)
+\frac{x_2}{x_1-x_2}\bigl[A_{3,2}(x)-A_{3,2}(x)\bigr] =4x_1^2x_2^2
=2A_{3,2}(x)
\end{aligned}
\end{equation}
The first component has eigenvalue $2$.\\
\newline
For $B_{3,2}(x)=x_1^2x_2^2+2x_1x_2^3$, the symmetric monomial
$x_1^2x_2^2$ again cancels in the difference, giving
\begin{equation}
(1-P_{12})B_{3,2}(x)
=2x_1x_2(x_2^2-x_1^2)
=-2x_1x_2(x_1-x_2)(x_1+x_2)
\end{equation}
Substituting this difference into $\mathcal J_1$ gives
\begin{equation}
\begin{aligned}
\mathcal J_1 B_{3,2}(x)
=x_1\frac{\partial B_{3,2}(x)}{\partial x_1}
+\frac{x_2}{x_1-x_2}(1-P_{12})B_{3,2}(x) =2x_1x_2^2(x_1+x_2)-2x_1x_2^2(x_1+x_2)=0
\end{aligned}
\end{equation}
In this case, the differential and permutation contributions
cancel exactly. Hence the nonzero polynomial $B_{3,2}$ is an
eigenfunction of $\mathcal J_1$ with eigenvalue $0$.\\
\newline
The two eigenvalues are thus $2$ and $0$, respectively.
We next examine whether the eigenfunction property persists
when the same Young diagram is considered at a larger matrix size.\\
\newline
\textbf{For $N=3$ and $\ydiagram{2,1}$:}\\
\newline
For this diagram, the polynomial components obtained earlier at
$N=3$ are
\begin{equation}
\begin{aligned}
A(x)=\frac32x_1(x_2+x_3)+x_2x_3, \qquad  B(x)=\frac12x_1(x_2+x_3)+x_2^2+x_2x_3+x_3^2
\end{aligned}
\end{equation}
The Cherednik operator now contains two exchange terms:
\begin{equation}
\mathcal J_1 f
= x_1\frac{\partial f}{\partial x_1}
+\frac{x_2}{x_1-x_2}(f-\mathsf P_{12}f)
+\frac{x_3}{x_1-x_3}(f-\mathsf P_{13}f),
\end{equation}
To evaluate its action on $A(x)$, we first compute the polynomials
obtained by exchanging $x_1$ with $x_2$ and $x_3$, respectively:
\begin{equation}
\begin{aligned}
\mathsf P_{12}A(x)
&=\frac32x_2(x_1+x_3)+x_1x_3,\\
\mathsf P_{13}A(x)
&=\frac32x_3(x_1+x_2)+x_1x_2
\end{aligned}
\end{equation}
Consequently,
\begin{equation}
\begin{aligned}
\mathcal J_1A
&=\frac32x_1(x_2+x_3)
+\frac{x_2}{x_1-x_2}
 \left[\frac12x_3(x_1-x_2)\right]
+\frac{x_3}{x_1-x_3}
 \left[\frac12x_2(x_1-x_3)\right]\\
&=\frac32x_1(x_2+x_3)
+\frac12x_2x_3+\frac12x_2x_3 =\frac32x_1(x_2+x_3)+x_2x_3
=A
\end{aligned}
\end{equation}
Thus $A(x)$ remains an eigenfunction with eigenvalue $+1$.
For the second component, the corresponding exchanged polynomials are
\begin{equation}
\begin{aligned}
\mathsf P_{12}B(x)
&=\frac12x_2(x_1+x_3)+x_1^2+x_1x_3+x_3^2,\\
\mathsf P_{13}B(x)
&=\frac12x_3(x_1+x_2)+x_2^2+x_1x_2+x_1^2.
\end{aligned}
\end{equation}
Substituting these into the expression for $\mathcal J_1$, we obtain
\begin{equation}
\begin{aligned}
\mathcal J_1B
&=\frac12x_1(x_2+x_3)
-x_2\left(x_1+x_2+\frac12x_3\right)
-x_3\left(x_1+x_3+\frac12x_2\right)\\
&=-\frac12x_1(x_2+x_3)-x_2^2-x_2x_3-x_3^2 =-B
\end{aligned}
\end{equation}
The second component is an eigenfunction with eigenvalue $-1$.
Although the polynomial components now depend on three variables,
their Cherednik eigenvalues coincide with those obtained for the
same diagram at $N=2$. This suggests that the eigenvalues are
determined by the Young diagram rather than by the matrix size.\\
\newline
The examples considered above reveal a common structure: the two
polynomial components are eigenfunctions of the Cherednik operator
with distinct eigenvalues,
\begin{equation}
    \mathcal J_1 A(x)=c_A A(x),
    \qquad
    \mathcal J_1 B(x)=c_B B(x),
    \qquad c_A\neq c_B
    \label{ced90}
\end{equation}
This observation allows us to reverse the procedure and recover
the components directly from their sum. Denoting the full Schur
derivative by $F(x)$, we have
\begin{equation}
\begin{aligned}
    &F(x)=A(x)+B(x),\\&
    \mathcal J_1F(x)=c_AA(x)+c_BB(x)
    \end{aligned}
\end{equation}
Since $c_A\neq c_B$, these two equations determine the components
uniquely. Multiplying $F = A + B$ by $c_{B}$ and subtracting the
result from $\mathcal{J}_1 F = c_A A + c_B B$, we eliminate $B$
and obtain
\begin{equation}
    A=\frac{\mathcal J_1F-c_BF}{c_A-c_B}
    \label{oo3}
\end{equation}
Similarly, multiplying $F = A + B$ by $c_A$ and subtracting
$\mathcal{J}_1 F = c_A A + c_B B$, we eliminate $A$ and find
\begin{equation}
    B=\frac{c_AF-\mathcal J_1F}{c_A-c_B}
    \label{oo4}
\end{equation}
Equations \eqref{oo3} and \eqref{oo4} define projections
onto the two components of the Schur derivative. To illustrate
their use, let us recover the polynomials $A$ and $B$ in (\ref{ww4})
for the diagram $\ydiagram{3,1}$, using the previously determined
eigenvalues $c_A=2$ and $c_B=-1$. The Schur derivative is
\begin{equation}
    F(x)
    =\frac{\partial S_{\ydiagram{3,1}}(x)}{\partial x_1}
    =3x_1^2x_2+2x_1x_2^2+x_2^3
\end{equation}
With these eigenvalues, the projection formulas become
\begin{equation}
    A(x)=\frac{\mathcal J_1F(x)+F(x)}{3},
    \qquad
    B(x)=\frac{2F(x)-\mathcal J_1F(x)}{3}
\label{izza2}
\end{equation}
It remains to evaluate $\mathcal J_1F$ using (\ref{ceren}).
We first apply the exchange operator $\mathsf P_{12}$ to $F$:
\begin{equation}
\begin{aligned}
    \mathsf P_{12}F(x)
    &=3x_2^2x_1+2x_2x_1^2+x_1^3
\end{aligned}
\end{equation}
Consequently,
\begin{equation}
\begin{aligned}
    F(x)-\mathsf P_{12}F(x)
    &=
    \bigl(3x_1^2x_2+2x_1x_2^2+x_2^3\bigr)
    -\bigl(x_1^3+2x_1^2x_2+3x_1x_2^2\bigr)\\
    &=-x_1^3+x_1^2x_2-x_1x_2^2+x_2^3\\
    &=-(x_1-x_2)(x_1^2+x_2^2)
\end{aligned}
\end{equation}
The exchange term in the operator therefore simplifies to
\begin{equation}
\begin{aligned}
    \frac{x_2}{x_1-x_2}
    \bigl[F(x)-\mathsf P_{12}F(x)\bigr] =
    \frac{-x_2(x_1-x_2)(x_1^2+x_2^2)}{x_1-x_2} =-x_1^2x_2-x_2^3
\end{aligned}
\end{equation}
Adding the derivative and exchange terms gives
\begin{equation}
\begin{aligned}
    \mathcal J_1F(x)
    &=6x_1^2x_2+2x_1x_2^2-x_1^2x_2-x_2^3=5x_1^2x_2+2x_1x_2^2-x_2^3
\end{aligned}
\end{equation}
Substituting this result into \eqref{izza2}, we obtain the first
component,
\begin{equation}
\begin{aligned}
    A(x)
    &=\frac{\mathcal J_1F(x)+F(x)}{3} = \frac83x_1^2x_2+\frac43x_1x_2^2
\end{aligned}
\end{equation}
and, similarly, the second component,
\begin{equation}
\begin{aligned}
    B(x)
    &=\frac{2F(x)-\mathcal J_1F(x)}{3} = \frac13x_1^2x_2+\frac23x_1x_2^2+x_2^3
\end{aligned}
\end{equation}
Thus, without using the coefficients of the correlator, we recover
the same polynomials as in (\ref{ww4}):
\begin{equation}
\begin{aligned}
    A(x)&=\frac83x_1^2x_2+\frac43x_1x_2^2,\\
    B(x)&=\frac13x_1^2x_2+\frac23x_1x_2^2+x_2^3
\end{aligned}
\end{equation}
As a consistency check, their sum reproduces the full Schur derivative:
\begin{equation}
\begin{aligned}
    A(x)+B(x) =3x_1^2x_2+2x_1x_2^2+x_2^3 =\frac{\partial S_{\ydiagram{3,1}}(x)}{\partial x_1}
\end{aligned}
\end{equation}
The two components have therefore been recovered from a single
application of $\mathcal J_1$ to the Schur derivative, without
using the coefficient functions $t$ or $\widetilde t$ in the
extraction itself. The remaining question is how to determine
the eigenvalues $c_A$ and $c_B$ without knowing the components
in advance. So far, we have obtained these eigenvalues by
applying $\mathcal J_1$ directly to the known polynomials.
The results are collected in Table~\ref{example56}.\\
\newline
 \begin{table}[htbp]
    \centering
    \renewcommand{\arraystretch}{1.8} 
    \setlength{\tabcolsep}{16pt} 
    \begin{tabular}{|c|c|c|}
        \hline
        \textbf{$N, \ \lambda$} & \textbf{$c_A$} & \textbf{$c_B$} \\ \hline
        $2, \ \ydiagram{2,1}$ & 1     & $-1$     \\ \hline
        $2, \ \ydiagram{3,1}$      & $2$      & $-1$   \\ \hline
        $2, \ \ydiagram{4,1}$     & $3$      & $-1$     \\ \hline
        $2, \ \ydiagram{3,2}$     & $2$      & $0$     \\ \hline
       $3, \ \ydiagram{2,1}$      & $1$      & $-1$     \\ \hline
    \end{tabular}
    \caption{Eigenvalues of Cherednik operator on $A$ and $B$}
    \label{example56}
\end{table}
To determine the eigenvalues directly from a partition, let us
compare the results in Table~\ref{example56} with the positions
of the removable corners of the corresponding Young diagrams.
A simple pattern emerges: in every example, the eigenvalue
coincides with the content of a removable box, defined as its
column number minus its row number:
\begin{equation}
    \text{content}(r,s)=s-r,
\qquad r=\text{row},\quad s=\text{column}
\end{equation}
Table~\ref{cherednikcontents} makes this correspondence explicit.
The two marks in each diagram indicate the alternative positions
from which a single box may be removed. The removable corner in
the first row corresponds to $A$, while that in the second row
corresponds to $B$.
\begin{table}[htbp]
    \centering
    \renewcommand{\arraystretch}{1.8}
    \setlength{\tabcolsep}{16pt}
    \begin{tabular}{|c|c|c|}
        \hline
        \textbf{$N,\ \lambda$} & \textbf{$c_A$} & \textbf{$c_B$} \\ \hline
        $2,\ \MarkedYoung[2ex]{2,1}{1/2, 2/1}$
            & $2-1=1$ & $1-2=-1$ \\ \hline
        $2,\ \MarkedYoung[2ex]{3,1}{1/3, 2/1}$
            & $3-1=2$ & $1-2=-1$ \\ \hline
        $2,\ \MarkedYoung[2ex]{4,1}{1/4, 2/1}$
            & $4-1=3$ & $1-2=-1$ \\ \hline
        $2,\ \MarkedYoung[2ex]{3,2}{1/3, 2/2}$
            & $3-1=2$ & $2-2=0$ \\ \hline
        $3,\ \MarkedYoung[2ex]{2,1}{1/2, 2/1}$
            & $2-1=1$ & $1-2=-1$ \\ \hline
    \end{tabular}
    \caption{Cherednik eigenvalues written as column minus row
    for each removable corner.}
    \label{cherednikcontents}
\end{table}
For a two-row partition $\lambda=(p,q)$ with $p>q\geq 1$, the
removable corners are in row $1$, column $p$ and row $2$, column $q$.
The observed pattern in Table~\ref{cherednikcontents} therefore
suggests the general rule
\begin{equation}
    c_A=p-1,
\qquad
c_B=q-2
\end{equation}
This rule also explains why $\lambda=(2,1)$ gives the same pair
of eigenvalues for $N=2$ and $N=3$: the positions of its removable
corners are unchanged.\\
\newline
These observations suggest that the content rule extends to a
fixed Young diagram $\lambda$ for every $N\geq\ell(\lambda)$,
where $\ell(\lambda)$ is the number of rows of $\lambda$.
The proposed eigenvalue associated with a removable box in row
$r$ and column $s$ is $s-r$. Since these coordinates depend only
on $\lambda$, the eigenvalues are expected to be independent of
the matrix size, even though the corresponding polynomials
involve more variables as $N$ increases. In particular, we expect
the pair $(c_A,c_B)=(p-1,q-2)$ for $\lambda=(p,q)$ with
$p>q\geq 1$ to apply for all $N\geq 2$. Establishing this rule
for arbitrary partitions would allow the polynomial components
to be constructed directly from the Schur derivative and the
positions of the removable corners.\\
\newline
Let us write the pair correlator that we have found so far using the above observation.For the term containing the Cherednik operator, we use $\mathcal J_2^{(x)}$ acting on the first derivative and $\mathcal J_1^{(y)}$ acting on the second. So for $N=2:$
\begin{equation}
\begin{aligned}
&\left\langle U_{ij}U^\dagger_{kl}\right\rangle_{N=2} =\delta_{il}\delta_{jk}\Biggl\{
 \frac12
 \frac{\partial S_{\ydiagram{1}}(X)}{\partial X_{ii}}
 \frac{\partial S_{\ydiagram{1}}(Y)}{\partial Y_{jj}} +\frac1{12}
 \frac{\partial S_{\ydiagram{2}}(X)}{\partial X_{ii}}
 \frac{\partial S_{\ydiagram{2}}(Y)}{\partial Y_{jj}}
 +\frac14
 \frac{\partial S_{\ydiagram{1,1}}(X)}{\partial X_{ii}}
 \frac{\partial S_{\ydiagram{1,1}}(Y)}{\partial Y_{jj}} + \\
&\qquad +\frac1{72}
 \frac{\partial S_{\ydiagram{3}}(X)}{\partial X_{ii}}
 \frac{\partial S_{\ydiagram{3}}(Y)}{\partial Y_{jj}}
 +\left(
 \frac19\frac{\mathcal J_X+I}{2}\frac{\mathcal J_Y+I}{2}
 +\frac19\frac{I-\mathcal J_X}{2}\frac{I-\mathcal J_Y}{2}
 \right)
 \left(
 \frac{\partial S_{\ydiagram{2,1}}(X)}{\partial X_{ii}}
 \frac{\partial S_{\ydiagram{2,1}}(Y)}{\partial Y_{jj}}
 \right)
\\
&\qquad
 +\frac1{480}
 \frac{\partial S_{\ydiagram{4}}(X)}{\partial X_{ii}}
 \frac{\partial S_{\ydiagram{4}}(Y)}{\partial Y_{jj}}
 +\frac1{48}
 \frac{\partial S_{\ydiagram{2,2}}(X)}{\partial X_{ii}}
 \frac{\partial S_{\ydiagram{2,2}}(Y)}{\partial Y_{jj}}
\\
&\qquad
 +\left(
 \frac1{64}\frac{\mathcal J_X+I}{3}\frac{\mathcal J_Y+I}{3}
 +\frac1{32}\frac{2I-\mathcal J_X}{3}\frac{2I-\mathcal J_Y}{3}
 \right)
 \left(
 \frac{\partial S_{\ydiagram{3,1}}(X)}{\partial X_{ii}}
 \frac{\partial S_{\ydiagram{3,1}}(Y)}{\partial Y_{jj}}
 \right)
\\
&\qquad
 +\frac1{3600}
 \frac{\partial S_{\ydiagram{5}}(X)}{\partial X_{ii}}
 \frac{\partial S_{\ydiagram{5}}(Y)}{\partial Y_{jj}}
\\
&\qquad
 +\left(
 \frac1{450}\frac{\mathcal J_X+I}{4}\frac{\mathcal J_Y+I}{4}
 +\frac1{150}\frac{3I-\mathcal J_X}{4}\frac{3I-\mathcal J_Y}{4}
 \right)
 \left(
 \frac{\partial S_{\ydiagram{4,1}}(X)}{\partial X_{ii}}
 \frac{\partial S_{\ydiagram{4,1}}(Y)}{\partial Y_{jj}}
 \right)
\\
&\qquad
 +\left(
 \frac1{96}\frac{\mathcal J_X}{2}\frac{\mathcal J_Y}{2}
 +\frac1{144}\frac{2I-\mathcal J_X}{2}\frac{2I-\mathcal J_Y}{2}
 \right)
 \left(
 \frac{\partial S_{\ydiagram{3,2}}(X)}{\partial X_{ii}}
 \frac{\partial S_{\ydiagram{3,2}}(Y)}{\partial Y_{jj}}
 \right)
 +\cdots
 \Biggr\}
\end{aligned}
\label{oo1}
\end{equation}
For $N=3$:
\begin{equation}
\begin{aligned}
&\left\langle U_{ij}U^\dagger_{kl}\right\rangle_{N=3} =\delta_{il}\delta_{jk}\Biggl\{
 \frac13
 \frac{\partial S_{\ydiagram{1}}(X)}{\partial X_{ii}}
 \frac{\partial S_{\ydiagram{1}}(Y)}{\partial Y_{jj}} +\frac1{24}
 \frac{\partial S_{\ydiagram{2}}(X)}{\partial X_{ii}}
 \frac{\partial S_{\ydiagram{2}}(Y)}{\partial Y_{jj}}
 +\frac1{12}
 \frac{\partial S_{\ydiagram{1,1}}(X)}{\partial X_{ii}}
 \frac{\partial S_{\ydiagram{1,1}}(Y)}{\partial Y_{jj}}
 +\\
&\qquad + \frac1{180}
 \frac{\partial S_{\ydiagram{3}}(X)}{\partial X_{ii}}
 \frac{\partial S_{\ydiagram{3}}(Y)}{\partial Y_{jj}}
 +\frac1{18}
 \frac{\partial S_{\ydiagram{1,1,1}}(X)}{\partial X_{ii}}
 \frac{\partial S_{\ydiagram{1,1,1}}(Y)}{\partial Y_{jj}}
\\
&\qquad
 +\left(
 \frac1{36}\frac{\mathcal J_X+I}{2}\frac{\mathcal J_Y+I}{2}
 +\frac1{36}\frac{I-\mathcal J_X}{2}\frac{I-\mathcal J_Y}{2}
 \right)
 \left(
 \frac{\partial S_{\ydiagram{2,1}}(X)}{\partial X_{ii}}
 \frac{\partial S_{\ydiagram{2,1}}(Y)}{\partial Y_{jj}}
 \right)
 +\cdots
 \Biggr\}
\end{aligned}
\label{oo2}
\end{equation}
We see a very similar structure in both cases. The structure of the function with the Cherednik operator and the eigenvalues are the same in both cases, what changes are the coefficients.
\subsubsection{Coefficient of the pair correlator formula}
To determine the general form of the pair-correlator coefficients,
let us compare them with those in the character expansion of the IZ
integral.\\
\newline
The Schur polynomial expansion of the IZ integral reads
\begin{equation}
    Z_{IZ}(X,Y)
=\sum_{\lambda} \frac{S_\lambda\{ \delta_{k,1} \}}{S_\lambda[N]} S_\lambda[X] S_\lambda[Y]
\end{equation}
where the two Schur specializations are defined by
\begin{equation}
\begin{aligned}
&S_\rho\{\delta_{k,1}\}
=\left.S_\rho\{p_k\}\right|_{p_1=1,\;p_k=0\ (k\geq2)},
\\&
S_\rho[N]
=\left.S_\rho\{p_k\}\right|_{p_k=N\ (k\geq1)}
\end{aligned}
\label{oo6}
\end{equation}
The first specialization extracts the coefficient of $p_1^{|\lambda|}$
in the Schur polynomial, while the second gives its value at $p_k=N$
for all $k$. We now ask what additional factor appears in the
pair-correlator coefficient. For the partition $(2,1)$ at $N=2$, we have
\begin{equation}
    S_{\ydiagram{2,1}} \{\delta_{k,1}\} = \frac{1}{3} \qquad S_{\ydiagram{2,1}}[2] = 2 \qquad \frac{S_{\ydiagram{2,1}} \{\delta_{k,1}\}}{S_{\ydiagram{2,1}}[2]} = \frac{1}{6}
\end{equation}
The contribution of the same diagram to the pair correlator
in (\ref{oo1}) is
\begin{equation}
    \frac1{9}A_{2,1}(X)A_{2,1}(Y)
+\frac1{9}B_{2,1}(X)B_{2,1}(Y)
\end{equation}
Dividing the two coefficients by the corresponding IZ integral
coefficient gives
\begin{equation}
    \frac{\text{coefficient of }A_{2,1}(X)A_{2,1}(Y)}{1/6}
=\frac{1/9}{1/6}=\frac{2}{3}, \qquad \frac{\text{coefficient of }B_{2,1}(X)B_{2,1}(Y)}{1/6}
=\frac{1/9}{1/6}=\frac{2}{3}
\end{equation}
Thus, the contribution can be written as
\begin{equation}
    \frac1{6}
\left[
\frac23 A_{2,1}(X)A_{2,1}(Y)
+\frac23 B_{2,1}(X)B_{2,1}(Y)
\right]
\end{equation}
Let us repeat the calculation at $N=3$. The corresponding Schur
specializations are
\begin{equation}
    S_{\ydiagram{2,1}} \{\delta_{k,1}\} = \frac{1}{3} \qquad S_{\ydiagram{2,1}}[3] = 8 \qquad \frac{S_{\ydiagram{2,1}} \{\delta_{k,1}\}}{S_{\ydiagram{2,1}}[3]} = \frac{1}{24}
\end{equation}
From (\ref{oo2}), the contribution of this diagram at $N=3$ is
\begin{equation}
    \frac1{36}A_{2,1}(X)A_{2,1}(Y)
+\frac1{36}B_{2,1}(X)B_{2,1}(Y)
\label{zaga1}
\end{equation}
Dividing by the IZ integral coefficient $1/24$, we obtain
\begin{equation}
    \frac{1/36}{1/24} = \frac{2}{3} \qquad \text{and} \qquad \frac{1/36}{1/24} = \frac{2}{3}
\end{equation}
and hence the contribution takes the form
\begin{equation}
    \frac1{24}
\left[
\frac23 A_{2,1}(X)A_{2,1}(Y)
+\frac23 B_{2,1}(X)B_{2,1}(Y)
\right]
\end{equation}
After factoring out the IZ integral coefficient, the two remaining
factors are identical at $N=2$ and $N=3$. A similar pattern emerges
for other partitions. Consider, for example, the partition $(3,1)$.
At $N=2$, its contribution in (\ref{oo1}) is
\begin{equation}
\frac1{64}A_{3,1}(X)A_{3,1}(Y)
+\frac1{32}B_{3,1}(X)B_{3,1}(Y)
\label{zaga2}
\end{equation}
The corresponding IZ integral coefficient is
\begin{equation}
    \frac{S_{\ydiagram{3,1}} \{\delta_{k,1}\}}{S_{\ydiagram{3,1}}[2]} = \frac{1}{24}
\end{equation}
Factoring it out, we obtain
\begin{equation}
    \frac1{24}
\left[
\frac38 A_{3,1}(X)A_{3,1}(Y)
+\frac34 B_{3,1}(X)B_{3,1}(Y)
\right]
\end{equation}
To understand the factors $3/8$ and $3/4$, let us consider the
diagrams obtained by removing a corner box from $\ydiagram{3,1}$:
\begin{equation}
    \MarkedYoung[2ex]{3,1}{1/3, 2/1} \ \longrightarrow \MarkedYoung[2ex]{2,1}{} \ \ \text{and} \ \ \MarkedYoung[2ex]{3}{}
\end{equation}
The two polynomial components are associated with these diagrams as follows:
\begin{equation}
    A_{3,1}\longleftrightarrow\mu=(2,1),
\qquad
B_{3,1}\longleftrightarrow\mu=(3) 
\end{equation}
Multiplying each remaining factor by the corresponding specialization
$S_\mu\{\delta_{k,1}\}$ of the smaller diagram gives
\begin{equation}
    \frac{3}{8} \cdot S_{\ydiagram{2,1}} \{\delta_{k,1}\} = \frac{3}{8}\cdot \frac{1}{3} = \frac{1}{8} =  S_{\ydiagram{3,1}} \{\delta_{k,1}\} \ \Longrightarrow \ \frac{3}{8} = \frac{S_{\ydiagram{3,1}} \{\delta_{k,1}\}}{S_{\ydiagram{2,1}} \{\delta_{k,1}\}}
\end{equation}
\begin{equation}
    \frac{3}{4} \cdot S_{\ydiagram{3,0}} \{\delta_{k,1}\} = \frac{3}{4}\cdot \frac{1}{6} = \frac{1}{8} =  S_{\ydiagram{3,1}} \{\delta_{k,1}\} \ \Longrightarrow \ \frac{3}{4} = \frac{S_{\ydiagram{3,1}} \{\delta_{k,1}\}}{S_{\ydiagram{3,0}} \{\delta_{k,1}\}}
\end{equation}
We can therefore express the coefficients in (\ref{zaga2}) in terms
of Schur specializations:
\begin{equation}
        \underbrace{\frac{\left( S_{\ydiagram{3,1}} \{\delta_{k,1}\} \right)^2}{S_{\ydiagram{3,1}}[2] S_{\ydiagram{2,1}} \{\delta_{k,1}\}}}_{64}    A_{3,1}(X)A_{3,1}(Y)
+ \underbrace{\frac{\left( S_{\ydiagram{3,1}} \{\delta_{k,1}\} \right)^2}{S_{\ydiagram{3,1}}[2] S_{\ydiagram{3}} \{\delta_{k,1}\}}}_{32}   \frac1{36}B_{3,1}(X)B_{3,1}(Y)
\end{equation}
The additional factors are thus determined by the diagrams obtained
through box removal. These examples suggest that the coefficient
associated with a removal $\lambda\to\mu$ is the IZ integral coefficient
multiplied by the ratio $S_\lambda\{\delta_{k,1}\}/S_\mu\{\delta_{k,1}\}$.\\
\newline
Denoting this coefficient by $w_{\lambda,\mu}^{(N)}$, we arrive at
the conjecture:
\begin{equation}
\begin{aligned}
w_{\lambda,\mu}^{(N)} =\frac{S_\lambda\{\delta_{k,1}\}}{S_\lambda[N]}
  \frac{S_\lambda\{\delta_{k,1}\}}{S_\mu\{\delta_{k,1}\}} =\frac{\bigl(S_\lambda\{\delta_{k,1}\}\bigr)^2} {S_\lambda[N]\,S_\mu\{\delta_{k,1}\}}
\end{aligned}
\label{coffa}
\end{equation}
We first evaluate the conjectured coefficients \eqref{coffa} at $N=2$
for all partitions with at most two rows and up to five boxes.
For diagrams with two removable corners, the comma-separated entries
in the last two columns correspond to removing a box from the first
and second rows, respectively. For $\lambda=(1)$, the remaining diagram
is empty, and $S_{\varnothing}\{\delta_{k,1}\}=1$.
\begin{table}[htbp]
    \centering
    \renewcommand{\arraystretch}{1.8}
    \setlength{\tabcolsep}{10pt}
    \begin{tabular}{|c|c|c|c|c|}
        \hline
        $\lambda$
        & $S_\lambda\{\delta_{k,1}\}$
        & $S_\lambda[2]$
        & $S_\mu\{\delta_{k,1}\}$
        & $w_{\lambda,\mu}^{(2)}$
        \\ \hline
        $\ydiagram{1}$
        & $1$ & $2$ & $1$ & $1/2$
        \\ \hline
        $\ydiagram{2}$
        & $1/2$ & $3$ & $1$ & $1/12$
        \\ \hline
        $\ydiagram{1,1}$
        & $1/2$ & $1$ & $1$ & $1/4$
        \\ \hline
        $\ydiagram{3}$
        & $1/6$ & $4$ & $1/2$ & $1/72$
        \\ \hline
        $\ydiagram{2,1}$
        & $1/3$ & $2$ & $1/2,\;1/2$ & $1/9,\;1/9$
        \\ \hline
        $\ydiagram{4}$
        & $1/24$ & $5$ & $1/6$ & $1/480$
        \\ \hline
        $\ydiagram{3,1}$
        & $1/8$ & $3$ & $1/3,\;1/6$ & $1/64,\;1/32$
        \\ \hline
        $\ydiagram{2,2}$
        & $1/12$ & $1$ & $1/3$ & $1/48$
        \\ \hline
        $\ydiagram{5}$
        & $1/120$ & $6$ & $1/24$ & $1/3600$
        \\ \hline
        $\ydiagram{4,1}$
        & $1/30$ & $4$ & $1/8,\;1/24$ & $1/450,\;1/150$
        \\ \hline
        $\ydiagram{3,2}$
        & $1/24$ & $2$ & $1/12,\;1/8$ & $1/96,\;1/144$
        \\ \hline
    \end{tabular}
    \caption{The coefficients obtained from
    \eqref{coffa} for $N=2$}
    \label{n2coffigh}
\end{table}
\newline
We now consider $N=3$. The quantities $S_\lambda\{\delta_{k,1}\}$
and $S_\mu\{\delta_{k,1}\}$ depend only on the diagrams, so the
matrix-size dependence enters entirely through $S_\lambda[N]$.
Replacing $S_\lambda[2]$ by $S_\lambda[3]$ in \eqref{coffa} gives
\newpage
\begin{table}[htbp]
    \centering
    \renewcommand{\arraystretch}{1.8}
    \setlength{\tabcolsep}{10pt}
    \begin{tabular}{|c|c|c|c|c|}
        \hline
        $\lambda$
        & $S_\lambda\{\delta_{k,1}\}$
        & $S_\lambda[3]$
        & $S_\mu\{\delta_{k,1}\}$
        & $w_{\lambda,\mu}^{(3)}$
        \\ \hline
        $\ydiagram{1}$
        & $1$ & $3$ & $1$ & $1/3$
        \\ \hline
        $\ydiagram{2}$
        & $1/2$ & $6$ & $1$ & $1/24$
        \\ \hline
        $\ydiagram{1,1}$
        & $1/2$ & $3$ & $1$ & $1/12$
        \\ \hline
        $\ydiagram{3}$
        & $1/6$ & $10$ & $1/2$ & $1/180$
        \\ \hline
        $\ydiagram{2,1}$
        & $1/3$ & $8$ & $1/2,\;1/2$ & $1/36,\;1/36$
        \\ \hline
    \end{tabular}
    \caption{The coefficients obtained from
    \eqref{coffa} for $N=3$}
    \label{n3coffigh}
\end{table}
In all the cases considered here, the predicted coefficients agree
with the corresponding coefficients in \eqref{oo1} and \eqref{oo2}.
This agreement supports \eqref{coffa} as the general formula for the
coefficients of the IZ pair correlator, where $\mu$ is obtained from
$\lambda$ by removing a single corner box.

\subsubsection{A general formula for IZ pair correlator}

The expansions \eqref{oo1} and \eqref{oo2} exhibit a common
structure. For each Young diagram, the Schur derivative is
decomposed into components associated with its removable corners.
The components in $X$ and $Y$ corresponding to the same corner
are multiplied and weighted by the coefficient \eqref{coffa}.
We now formulate this prescription for arbitrary partitions and
matrix sizes. For a general pair correlator, we use the Cherednik
operators $\mathcal J_X=\mathcal J_i^{(x)}$ and
$\mathcal J_Y=\mathcal J_j^{(y)}$, where the choice of $i$ and $j$
is determined by the matrix element under consideration:
\begin{equation}
\begin{aligned}
\mathcal J_X &= X_{ii}\frac{\partial}{\partial X_{ii}}
+\sum_{\substack{a=1\\a\ne i}}^N
\frac{X_{aa}}{X_{ii}-X_{aa}}
\left(I-P_{ia}^{(X)}\right)
\\ \mathcal J_Y &=Y_{jj}\frac{\partial}{\partial Y_{jj}}
+\sum_{\substack{b=1\\b\ne j}}^N
\frac{Y_{bb}}{Y_{jj}-Y_{bb}}
\left(I-P_{jb}^{(Y)}\right)
\end{aligned}
\label{ced80}
\end{equation}
Here $P_{ia}^{(X)}$ exchanges $X_{ii}$ and $X_{aa}$, while
$P_{jb}^{(Y)}$ exchanges $Y_{jj}$ and $Y_{bb}$.
The apparent denominators cancel against the corresponding
polynomial differences.\\
\newline
We write $\mu\nearrow\lambda$ if removing one corner box
from $\lambda$ gives $\mu$. If this box lies in row $r$
and column $s$, its content is $c_{\lambda/\mu}=s-r$.
In the examples considered above, the polynomials $A$ and $B$
correspond to the two possible corner removals and are
eigenfunctions of the Cherednik operator, as in \eqref{ced90}.
Their eigenvalues are the contents of the corresponding removable
boxes. For diagrams with a single removable corner, no decomposition
of the Schur derivative is required.
These observations suggest that, for a general partition,
each removable corner labels one polynomial component.
We denote the component associated with $\mu\nearrow\lambda$
by $\mathcal{P}_{\lambda,\mu}^{(i)}(X)$.
Generalizing \eqref{ced90}, we expect the following relations
to hold:
\begin{equation}
\begin{aligned}
\frac{\partial S_\lambda(X)}{\partial X_{ii}}
&= \sum_{\mu\nearrow\lambda}
\mathcal{P}_{\lambda,\mu}^{(i)}(X), \qquad\mathcal J_X\mathcal{P}_{\lambda,\mu}^{(i)}(X) =
c_{\lambda/\mu}\mathcal{P}_{\lambda,\mu}^{(i)}(X)
\end{aligned}
\label{general8}
\end{equation}
The construction of these components follows from the same
principle as \eqref{oo3} and \eqref{oo4}, which can be rewritten as
\begin{equation}
A= \frac{\mathcal J_1-c_B}{c_A-c_B}\ F,
\qquad B= \frac{\mathcal J_1-c_A}{c_B-c_A} \ F
\label{c9010}
\end{equation}
Each factor eliminates one component while preserving the other.
For example,
\begin{equation}
\frac{\mathcal J_1-c_BI}{c_A-c_B}A=A, \qquad \frac{\mathcal J_1-c_BI}{c_A-c_B}B=0.
\end{equation}
Applying this factor to $F=A+B$ therefore extracts $A$.
For a diagram with three removable corners, such as
$\lambda=(3,2,1)$ at $N=3$, consider a decomposition
$F=A+B+C$ with distinct eigenvalues $c_A,c_B,c_C$.
The same factor eliminates $B$ but leaves a contribution from $C$:
\begin{equation}
\frac{\mathcal J_1-c_B}{c_A-c_B}F = A+\frac{c_C-c_B}{c_A-c_B}C
\end{equation}
To eliminate this contribution, we apply the additional factor
$(\mathcal J_1-c_CI)/(c_A-c_C)$, which preserves $A$ and eliminates
$C$:
\begin{equation}
A= \underbrace{\frac{\mathcal J_1-c_C}{c_A-c_C}}_{\text{eleminates} \ C}
\underbrace{\frac{\mathcal J_1-c_B}{c_A-c_B}}_{\text{eleminates} \ B}F
\label{vb1}
\end{equation}
Thus, each additional component introduces one further factor
into the projector.\\
\newline
For an arbitrary Young diagram, the component to be selected is
labeled by $\mu$, with eigenvalue $c_{\lambda/\mu}$. The remaining
components are labeled by $\nu\ne\mu$, with eigenvalues
$c_{\lambda/\nu}$. The generalization of \eqref{oo3} and
\eqref{oo4} is therefore
\begin{equation}
\mathcal{P}_{\lambda,\mu}^{(i)}(X)
= \left[ \prod_{\substack{\nu\nearrow\lambda\\\nu\ne\mu}}
\frac{\mathcal J_X-c_{\lambda/\nu}} {c_{\lambda/\mu}-c_{\lambda/\nu}} \right] \frac{\partial S_\lambda(X)}{\partial X_{ii}}
\label{general1}
\end{equation}
The product contains one factor for each removable corner other
than the one associated with $\mu$. For two components, it
reduces to \eqref{oo3} or \eqref{oo4}, and for three components
it takes the form illustrated in \eqref{vb1}. If the diagram
has only one removable corner, the empty product equals the
identity and the full Schur derivative is retained. The same
construction applies to the $Y$ derivative using $\mathcal J_Y$.\\
\newline
In \eqref{oo1} and \eqref{oo2}, the components in $X$ and $Y$
are paired according to the same remaining diagram. Combining
this prescription with the coefficient \eqref{coffa}, we arrive
at the general formula proposed in \cite{MS2}:
\begin{equation}
\boxed{
\begin{aligned}
\left\langle U_{ij}U^\dagger_{kl}\right\rangle_N
=\delta_{il}\delta_{jk} \sum_{\substack{\lambda\ne\varnothing\\\ell(\lambda)\le N}}
\sum_{\mu\nearrow\lambda}
\frac{\bigl(S_\lambda\{\delta_{r,1}\}\bigr)^2} {S_\lambda[N]\,S_\mu\{\delta_{r,1}\}} \mathcal{P}_{\lambda,\mu}^{(i)}(X) \mathcal{P}_{\lambda,\mu}^{(i)}(Y)
\end{aligned}}
\label{master201}
\end{equation}
where the polynomial components are obtained using the projectors
\begin{equation}
\boxed{
\mathcal{P}_{\lambda,\mu}^{(i)}(X)
= \left[ \left( \prod_{\substack{\nu\nearrow\lambda\\\nu\ne\mu}}
\frac{\mathcal J_X-c_{\lambda/\nu}I} {c_{\lambda/\mu}-c_{\lambda/\nu}} \right) \frac{\partial S_\lambda(X)}{\partial X_{ii}}
\right] , \qquad \mathcal{P}_{\lambda,\mu}^{(i)}(Y) =  \left[ \left( \prod_{\substack{\nu\nearrow\lambda\\\nu\ne\mu}}
\frac{\mathcal J_Y-c_{\lambda/\nu}I}{c_{\lambda/\mu}-c_{\lambda/\nu}}
\right) \frac{\partial S_\lambda(Y)}{\partial Y_{jj}}
\right]}
\label{master301}
\end{equation}
The projectors act separately on the Schur derivatives in $X$ and $Y$. Only components associated with the same removable corner are multiplied in \eqref{master201}. The proposed formula reproduces the coefficients and polynomial structure observed in \eqref{oo1} and \eqref{oo2}, and extends this prescription to arbitrary partitions and matrix sizes. The interest in this representation lies in the possibility
of developing a character calculus for individual IZ
correlators, similar to that available for the partition
function.

\section{Conclusion and future directions}
An important aspect of the present work is the comparison of different approaches to the calculation of IZ correlators developed over the past few decades. Although the IZ integral itself had been known since the works of Harish-Chandra and Itzykson--Zuber \cite{Harish1,Harish2,Itzykson3,Zuber1}, the problem of calculating individual matrix-element correlators attracted particular attention in the early 1990s in connection with the Kazakov--Migdal model of induced QCD \cite{Kazakov1,WeissStatus1995,Migdal1,KM1}. In \cite{Kogan1992}, these correlators were studied in relation to Wilson-loop observables, and explicit expressions for the pair correlators at $N=2$ were obtained. A general formula for the pair correlator in terms of the eigenvalues of the external matrices at arbitrary $N$ was subsequently proposed in \cite{9209074}. Around the same time, Shatashvili \cite{Sha} developed an approach based on Gelfand--Tsetlin coordinates, reducing arbitrary-order correlators to integrals over these variables and explicitly evaluating all pair correlators and certain higher-order correlators. However, the remaining integrations become increasingly complicated at higher orders. In 2003, Bertola and Eynard \cite{BertolaEynard2003} established the validity of the formula \cite{9209074} for arbitrary matrix size. Eynard subsequently reformulated this result in terms of a single determinant \cite{Eynard2004}, considerably simplifying its practical application. A further development was made by Eynard and Prats Ferrer \cite{EyFe}, who reduced the unitary integrals to Gaussian integrals over triangular matrices and obtained explicit finite-sum representations of higher-order IZ correlators. Thus, from the point of view of explicit evaluation, a general answer to the problem of calculating IZ correlators was obtained in \cite{EyFe}.\\
\newline
In the present work, we revisit these results from several
perspectives. The determinantal representation of the IZ pair correlator \eqref{eynardpair}, obtained by Eynard \cite{Eynard2004}, and its generalization to higher-order correlators \eqref{eynardgeneral} by Eynard and Prats Ferrer
\cite{EyFe} provide explicit generating functions from
which individual IZ correlators can be extracted.
For the pair correlator, we pay particular attention
to an alternative representation of the answer in
terms of characters. The main formula in this direction
is \eqref{master201}, together with the Cherednik
projectors \eqref{master301}, previously proposed
in \cite{MS2}. While Eynard's formula gives the answer in a determinantal form, this proposed formula expresses the individual pair correlator as a sum over Young diagrams. We explain in detail the steps leading to this formula, particularly how the decomposition of Schur derivatives is related to the removable corners of Young diagrams and how the corresponding non-symmetric polynomials arise through Cherednik projectors\\
\newline
Alongside these explicit calculations, we derive the differential equations satisfied by IZ correlators. The main result in this direction is the general closed Ward identity \eqref{dod7}, which generates a coupled
system of differential equations for IZ correlators at any given order. We verify these identities through explicit calculations and Monte Carlo integration. This opens up the possibility of determining the correlators by solving the corresponding differential equations with suitable initial conditions, without involving correlators of higher order. In addition to the Ward identities, we develop a diagrammatic approach to organizing the contributions arising from mixed
derivatives of the IZ integral. Using three basic diagrammatic generators and the combinatorial structure of partial matchings, we obtain the nonrecursive formula
\eqref{bigarva}, which expresses mixed derivatives of arbitrary order in terms of IZ correlators. Another result is the relation \eqref{rotte23} between IZ and BGW correlators, established through Gaussian integration over the external sources of the BGW model. This relation holds at arbitrary correlator order and provides a way of constructing IZ correlators from the corresponding BGW correlators.\\
\newline
The results presented in this paper suggest several
directions for further investigation. Among the most
important open problems are:

\begin{itemize}
    \item  It would be interesting to establish a direct connection between Eynard's determinantal representation \eqref{eynardpair} and the proposed character expansion \eqref{master201}. In particular, one may ask how the decomposition of Schur derivatives associated with the removable corners of Young diagrams can be recovered from the determinantal formula. Such a connection could also provide a route towards proving \eqref{master201} for arbitrary matrix size.
    \item Finding a simpler representation of the character
    expansion of the IZ pair correlator proposed in \cite{MS2},
    particularly the expressions \eqref{master201} and
    \eqref{master301} involving Schur derivatives and
    Cherednik projectors.
    \item Establishing a general representation-theoretic proof of \eqref{master201} and \eqref{master301}, explaining the matching of removable corners and the structure of the corresponding coefficients. In this regard, the methods developed in \cite{OV,AzheevTselousov2025} may be useful.
     \item Extending the character expansion to higher-order IZ correlators by investigating successive removals of boxes from Young diagrams and generalizations of the Cherednik projectors, with particular attention to the structure of skew characters and their decomposition \cite{Cauchy}.
    \item Finding a more compact representation of the closed Ward identities, particularly \eqref{dod7}, using suitable differential or permutation operators, and investigating their relation to the identities for generating functions developed in \cite{Drachov}.
    \item Developing methods for solving the closed differential
    equations by combining the identities arising from left
    and right invariance of the Haar measure with appropriate
    initial conditions and unitarity constraints.
    \item Establishing a direct connection between the closed Ward identities and the character expansion of IZ correlators, and investigating the possible manifestations of superintegrability \cite{MironovMorozovOneMatrix2017, MironovMorozovSuperintegrability2022,
MironovMorozovZakirova2022}.
    \item Extending the diagrammatic technique to simplify
    the Ward identities and extract individual correlators
    from mixed derivatives of the IZ integral, along the
    lines of the diagrammatic and combinatorial approaches
    developed for tensor models \cite{MMsi}.
    \item Performing Gaussian integration of the character
    expansion of BGW correlators to obtain explicit
    expressions for higher-order IZ correlators, making
    use of the character calculus developed for unitary
    matrix models
    \cite{0906.3518,MironovMorozovZakirova2022}.
\item Constructing a character expansion of the full
IZ generating function reproducing arbitrary matrix-element
correlators and investigating its integrability and possible
superintegrability properties \cite{MS1,MironovMorozovSuperintegrability2022,
MironovMorozovZakirova2022}.
\end{itemize}

\section*{Acknowledgements}
We are very thankful to Yaroslav Drachov, Aleksandr Popolitov, Anastasia Oreshina, Pavel Suprun, Nikita Tselousov, Victor Mishnyakov, and Maxim Reva for many illuminating discussions about this study over the past $2.5$ years. The ideas underlying the various approaches presented in this paper originated in numerous fruitful discussions at the weekly literature seminar of the Laboratory of Mathematical and Theoretical Physics at MIPT.\\
\newline
The work was supported by the state assignment of the Institute for Information Transmission Problems of RAS. HS was also supported by the scholarship from the Theoretical Physics and Mathematics Advancement Foundation «BASIS». \\
\newline
We acknowledge ChatGPT Sol and Astra for generating \LaTeX \ code for these tensor diagrams, assisting with the Monte Carlo and Wolfram Mathematica code used to check several things, some language editing, minor computations, and cross-checking some of our analytic expressions. All results were verified by the authors, who take full responsibility for the content.

\end{document}